\documentclass[10pt,a4paper,twocolumn]{article}
\usepackage{placeins}
\usepackage[british]{babel}
\usepackage[T1]{fontenc}
\usepackage{lmodern}
\usepackage{amsmath,amssymb}
\usepackage{longtable}
\usepackage{graphicx}
\usepackage{booktabs}
\usepackage{siunitx}
\usepackage[margin=18mm,columnsep=7mm]{geometry}
\usepackage[numbers,sort&compress]{natbib}
\usepackage{xcolor}
\usepackage{caption}
\usepackage{xurl}
\usepackage[colorlinks=true,linkcolor=blue!50!black,citecolor=blue!50!black]{hyperref}
\usepackage{cleveref}
\newcommand{\Rone}{\ensuremath{R_1}}
\newcommand{\Bone}{\ensuremath{B_1^+}}
\newcommand{\TR}{\ensuremath{T_\mathrm{R}}}
\newcommand{\TI}[1][]{\ensuremath{T_{\mathrm{I}\if\relax\detokenize{#1}\relax\else,#1\fi}}}
\newcommand{\TE}{\ensuremath{T_\mathrm{E}}}
\newcommand{\TES}{\ensuremath{T_\mathrm{ES}}}
\newcommand{\TACQ}{\ensuremath{T_\mathrm{ACQ}}}
\newcommand{\runin}[1]{\textbf{\textit{#1}}}   %

\newcommand{\Bnom}{\ensuremath{B^+_{1,\mathrm{nom}}}}
\newcommand{\Bcorr}{\ensuremath{B^+_{1,\mathrm{corr}}}}
\newcommand{\etaN}[1]{\ensuremath{\eta_{#1}}}
\newcommand{\etaT}{\ensuremath{\eta_{\mathrm{tissue}}}}
\newcommand{\etaR}{\ensuremath{\eta_{R_1}}}
\newcommand{\model}[2]{(#1,\,#2)}
\newcommand{\prot}[2]{#1\textsubscript{#2}}     %
\graphicspath{{figs/}}
\crefname{table}{Table}{Tables}
\crefname{figure}{Fig.}{Figs.}\Crefname{figure}{Fig.}{Figs.}
\crefname{equation}{Eq.}{Eqs.}\Crefname{equation}{Eq.}{Eqs.}\creflabelformat{equation}{(#2#1#3)}
\usepackage{tikz}
\usetikzlibrary{positioning,arrows.meta}

\makeatletter
\newcommand{\atrset}[2]{\in@{--}{#2}%
  \ifin@\expandafter\gdef\csname atrkey@#1\endcsname{\ifmmode\mbox{#2}\else#2\fi}%
  \else\expandafter\gdef\csname atrkey@#1\endcsname{#2}\fi}
\makeatother
\newcommand{\atr}[1]{\ifcsname atrkey@#1\endcsname\csname atrkey@#1\endcsname\else\atrmissing{#1}\fi}
\newcommand{\atrmissing}[1]{\textcolor{red}{??\detokenize{#1}??}\PackageWarning{atr}{Undefined key #1}}
\atrset{acq/ses-1/fov}{230\times215.6\times172.8}
\atrset{acq/ses-1/grappa}{2}
\atrset{acq/ses-1/pf}{6/8}
\atrset{acq/ses-1/scantime}{11\,min 20\,s}
\atrset{acq/fatnav}{4}
\atrset{acq/channels}{32}
\atrset{acq/ses-2/fov}{230\times215.6\times153.6}
\atrset{acq/ses-2/grappa}{2}
\atrset{acq/ses-2/pf}{6/8}
\atrset{acq/ses-2/scantime}{20\,min 5\,s}
\atrset{boundary/count}{3}
\atrset{boundary/countword}{three}
\atrset{boundary/mixed/min}{31}
\atrset{boundary/mixed/max}{58}
\atrset{boundary/GM/min}{8}
\atrset{boundary/GM/max}{57}
\atrset{boundary/CSF/min}{6}
\atrset{boundary/CSF/max}{52}
\atrset{boundary/WM/max}{0.0}
\atrset{const/eta}{0.96}
\atrset{const/B1Variation/1}{0.9}
\atrset{const/B1Variation/2}{1.1}
\atrset{const/tissueThreshold}{0.9}
\atrset{const/csfStrictThreshold}{0.99}
\atrset{const/tissueRange/percentiles/1}{5}
\atrset{const/tissueRange/percentiles/2}{10}
\atrset{const/tissueRange/percentiles/3}{90}
\atrset{const/tissueRange/percentiles/4}{95}
\atrset{const/tissueRange/lower}{10}
\atrset{const/tissueRange/upper}{90}
\atrset{const/tissueRange/samplesPerSeries}{200000}
\atrset{const/uniBranchR1}{1}
\atrset{const/brainThreshold}{0.5}
\atrset{const/foldRange/1}{0.15}
\atrset{const/foldRange/2}{1.5}
\atrset{const/modelR1Range/1}{0.02}
\atrset{const/modelR1Range/2}{2}
\atrset{const/lutR1Range/1}{0.02}
\atrset{const/lutR1Range/2}{5}
\atrset{const/lutR1Step}{0.0001}
\atrset{const/headMask/factor}{4}
\atrset{const/headMask/percentile}{30}
\atrset{const/correctedLutR1Step}{0.0005}
\atrset{const/nlmWMCoreThreshold}{0.95}
\atrset{const/modelR1Step}{0.0001}
\atrset{const/nulling/binWidth}{0.001}
\atrset{const/nulling/histRange/1}{0}
\atrset{const/nulling/histRange/2}{2}
\atrset{const/nulling/window}{0.005}
\atrset{const/nulling/neighbourhood/1}{0.02}
\atrset{const/nulling/neighbourhood/2}{0.05}
\atrset{const/b1Sensitivity/R1GM}{0.7}
\atrset{const/b1Sensitivity/R1WM}{1.2}
\atrset{const/r1DiffThreshold}{0.05}
\atrset{const/recon/fatNavRes_mm}{4}
\atrset{const/sa2rage/B1Grid/1}{0.005}
\atrset{const/sa2rage/B1Grid/2}{0.005}
\atrset{const/sa2rage/B1Grid/3}{2.5}
\atrset{const/sa2rage/T1average}{1}
\atrset{const/b1Correction/R1Range/1}{0.02}
\atrset{const/b1Correction/R1Range/2}{5}
\atrset{const/b1Correction/R1Step}{0.0005}
\atrset{const/b1Correction/B1Grid/1}{0.4}
\atrset{const/b1Correction/B1Grid/2}{0.02}
\atrset{const/b1Correction/B1Grid/3}{1.6}
\atrset{const/b1Correction/validThreshold}{0.99}
\atrset{const/b1Correction/coregSep/1}{8}
\atrset{const/b1Correction/coregSep/2}{4}
\atrset{const/b1Correction/coregSep/3}{2}
\atrset{const/b1Correction/coregTol/1}{0.01}
\atrset{const/b1Correction/coregTol/2}{0.01}
\atrset{const/b1Correction/coregTol/3}{0.01}
\atrset{const/b1Correction/coregTol/4}{0.001}
\atrset{const/b1Correction/coregTol/5}{0.001}
\atrset{const/b1Correction/coregTol/6}{0.001}
\atrset{const/b1Correction/weightsUNIw2D/1}{100}
\atrset{const/b1Correction/weightsUNIw2D/2}{1}
\atrset{const/b1Correction/weightsDSRw2D/1}{1}
\atrset{const/b1Correction/weightsDSRw2D/2}{100}
\atrset{const/segmentation/clip/1}{0}
\atrset{const/segmentation/clip/2}{3}
\atrset{const/segmentation/biasReg}{10}
\atrset{const/segmentation/biasFwhm}{150}
\atrset{const/segmentation/nGauss/1}{1}
\atrset{const/segmentation/nGauss/2}{1}
\atrset{const/segmentation/nGauss/3}{2}
\atrset{const/segmentation/nGauss/4}{3}
\atrset{const/segmentation/nGauss/5}{4}
\atrset{const/segmentation/nGauss/6}{2}
\atrset{const/etaR1/R1Range/1}{0.02}
\atrset{const/etaR1/R1Range/2}{5}
\atrset{const/etaR1/R1Step}{0.0005}
\atrset{const/etaR1/etaGrid/1}{0.7}
\atrset{const/etaR1/etaGrid/2}{0.025}
\atrset{const/etaR1/etaGrid/3}{1}
\atrset{const/etaR1/B1Grid/1}{0.4}
\atrset{const/etaR1/B1Grid/2}{0.02}
\atrset{const/etaR1/B1Grid/3}{1.6}
\atrset{const/etaR1/weightsUNIw2D/1}{100}
\atrset{const/etaR1/weightsUNIw2D/2}{1}
\atrset{const/etaR1/weightsDSRw2D/1}{1}
\atrset{const/etaR1/weightsDSRw2D/2}{100}
\atrset{const/nlm/h}{0.15}
\atrset{const/nlm/searchRadius}{2}
\atrset{const/nlm/coreThreshold}{0.95}
\atrset{const/nlm/kappas/1}{0}
\atrset{const/nlm/kappas/2}{0.3}
\atrset{const/nlm/kappas/3}{0.4}
\atrset{const/nlm/kappas/4}{0.5}
\atrset{const/nlm/kappas/5}{0.6}
\atrset{const/nlm/kappas/6}{0.7}
\atrset{const/nlm/kappas/7}{0.8}
\atrset{const/nlm/kappas/8}{0.9}
\atrset{const/nlm/kappas/9}{1}
\atrset{const/pdFit/sigmaMm}{10}
\atrset{const/pdFit/iterations}{6}
\atrset{const/pdFit/minB1}{0.4}
\atrset{const/pdFit/minR1}{0.02}
\atrset{const/motion/sphereRadius}{80}
\atrset{const/boundary/halfWidth}{0.03}
\atrset{const/boundary/mixThreshold}{0.1}
\atrset{const/boundary/wmThreshold}{0.5}
\atrset{const/etaHist/binWidth}{0.005}
\atrset{const/etaHist/range/1}{0}
\atrset{const/etaHist/range/2}{2}
\atrset{const/etaRegions/etaGrid/1}{0.7}
\atrset{const/etaRegions/etaGrid/2}{0.001}
\atrset{const/etaRegions/etaGrid/3}{1}
\atrset{const/etaRegions/nMin/1}{300}
\atrset{const/etaRegions/nMin/2}{900}
\atrset{const/etaRegions/sdMargin}{0.002}
\atrset{const/etaB1Bins/range/1}{0.7}
\atrset{const/etaB1Bins/range/2}{1.2}
\atrset{const/etaB1Bins/width}{0.05}
\atrset{const/etaB1Bins/nMin}{2000}
\atrset{const/readoutMT/range/1}{0.74}
\atrset{const/readoutMT/range/2}{1.22}
\atrset{const/readoutMT/width}{0.04}
\atrset{const/readoutMT/nMin}{3000}
\atrset{const/etaScan/kGrid/1}{0.85}
\atrset{const/etaScan/kGrid/2}{0.025}
\atrset{const/etaScan/kGrid/3}{1.15}
\atrset{const/etaScan/etaGrid/1}{0.7}
\atrset{const/etaScan/etaGrid/2}{0.025}
\atrset{const/etaScan/etaGrid/3}{1}
\atrset{const/etaScan/B1Grid/1}{0.3}
\atrset{const/etaScan/B1Grid/2}{0.02}
\atrset{const/etaScan/B1Grid/3}{1.8}
\atrset{const/etaScan/R1Range/1}{0.02}
\atrset{const/etaScan/R1Range/2}{5}
\atrset{const/etaScan/R1Step}{0.0005}
\atrset{const/etaScan/nSample}{30000}
\atrset{const/etaScan/seed}{3}
\atrset{const/etaScan/csfThreshold}{0.95}
\atrset{const/etaScan/csfMaxR1}{0.4}
\atrset{const/etaTissue/B1Grid/1}{0.4}
\atrset{const/etaTissue/B1Grid/2}{0.02}
\atrset{const/etaTissue/B1Grid/3}{1.6}
\atrset{const/etaTissue/etaGrid/1}{0.7}
\atrset{const/etaTissue/etaGrid/2}{0.025}
\atrset{const/etaTissue/etaGrid/3}{1}
\atrset{const/etaTissue/R1Range/1}{0.02}
\atrset{const/etaTissue/R1Range/2}{5}
\atrset{const/etaTissue/R1Step}{0.0005}
\atrset{const/etaSweep/etaGrid/1}{0.7}
\atrset{const/etaSweep/etaGrid/2}{0.02}
\atrset{const/etaSweep/etaGrid/3}{1}
\atrset{const/etaSweep/B1Grid/1}{0.4}
\atrset{const/etaSweep/B1Grid/2}{0.02}
\atrset{const/etaSweep/B1Grid/3}{1.6}
\atrset{const/etaSweep/R1Range/1}{0.02}
\atrset{const/etaSweep/R1Range/2}{5}
\atrset{const/etaSweep/R1Step}{0.0005}
\atrset{const/etaVsB1/etaGrid/1}{0.7}
\atrset{const/etaVsB1/etaGrid/2}{0.0125}
\atrset{const/etaVsB1/etaGrid/3}{1}
\atrset{const/etaVsB1/B1Grid/1}{0.4}
\atrset{const/etaVsB1/B1Grid/2}{0.02}
\atrset{const/etaVsB1/B1Grid/3}{1.6}
\atrset{const/etaVsB1/binEdges/1}{0.7}
\atrset{const/etaVsB1/binEdges/2}{0.04}
\atrset{const/etaVsB1/binEdges/3}{1.26}
\atrset{const/etaVsB1/R1Range/1}{0.02}
\atrset{const/etaVsB1/R1Range/2}{5}
\atrset{const/etaVsB1/R1Step}{0.0005}
\atrset{const/etaVsB1/nSample}{15000}
\atrset{const/etaVsB1/nMin}{500}
\atrset{const/etaVsB1/seed}{3}
\atrset{const/etaRegionScan/etaGrid/1}{0.7}
\atrset{const/etaRegionScan/etaGrid/2}{0.02}
\atrset{const/etaRegionScan/etaGrid/3}{1}
\atrset{const/etaRegionScan/B1Grid/1}{0.4}
\atrset{const/etaRegionScan/B1Grid/2}{0.02}
\atrset{const/etaRegionScan/B1Grid/3}{1.6}
\atrset{const/etaRegionScan/R1Range/1}{0.02}
\atrset{const/etaRegionScan/R1Range/2}{5}
\atrset{const/etaRegionScan/R1Step}{0.0005}
\atrset{const/etaRegionScan/coregSep/1}{4}
\atrset{const/etaRegionScan/coregSep/2}{2}
\atrset{const/etaMap/etaGrid/1}{0.7}
\atrset{const/etaMap/etaGrid/2}{0.025}
\atrset{const/etaMap/etaGrid/3}{1}
\atrset{const/etaMap/B1Grid/1}{0.4}
\atrset{const/etaMap/B1Grid/2}{0.04}
\atrset{const/etaMap/B1Grid/3}{1.6}
\atrset{const/etaMap/R1Range/1}{0.02}
\atrset{const/etaMap/R1Range/2}{5}
\atrset{const/etaMap/R1Step}{0.0005}
\atrset{const/etaMap/coregSep/1}{4}
\atrset{const/etaMap/coregSep/2}{2}
\atrset{const/etaNucleiScan/kGrid/1}{0.85}
\atrset{const/etaNucleiScan/kGrid/2}{0.025}
\atrset{const/etaNucleiScan/kGrid/3}{1.15}
\atrset{const/etaNucleiScan/etaGrid/1}{0.7}
\atrset{const/etaNucleiScan/etaGrid/2}{0.01}
\atrset{const/etaNucleiScan/etaGrid/3}{1}
\atrset{const/etaNucleiScan/B1Grid/1}{0.3}
\atrset{const/etaNucleiScan/B1Grid/2}{0.02}
\atrset{const/etaNucleiScan/B1Grid/3}{1.8}
\atrset{const/etaNucleiScan/R1Range/1}{0.02}
\atrset{const/etaNucleiScan/R1Range/2}{5}
\atrset{const/etaNucleiScan/R1Step}{0.0005}
\atrset{const/etaNucleiScan/nSample}{20000}
\atrset{const/etaNucleiScan/seed}{5}
\atrset{const/slabProfile/kGrid/1}{0.5}
\atrset{const/slabProfile/kGrid/2}{0.01}
\atrset{const/slabProfile/kGrid/3}{1.25}
\atrset{const/slabProfile/uEdges/1}{-0.5}
\atrset{const/slabProfile/uEdges/2}{0.05}
\atrset{const/slabProfile/uEdges/3}{0.5}
\atrset{const/slabProfile/B1Grid/1}{0.3}
\atrset{const/slabProfile/B1Grid/2}{0.02}
\atrset{const/slabProfile/B1Grid/3}{1.8}
\atrset{const/slabProfile/R1Range/1}{0.02}
\atrset{const/slabProfile/R1Range/2}{5}
\atrset{const/slabProfile/R1Step}{0.0005}
\atrset{const/slabProfile/nSample}{15000}
\atrset{const/slabProfile/nMin}{500}
\atrset{const/slabProfile/seed}{4}
\atrset{const/slabProfile/uLimit}{0.2}
\atrset{const/lutWeights/uniWeighted/1}{100}
\atrset{const/lutWeights/uniWeighted/2}{1}
\atrset{const/lutWeights/dsrWeighted/1}{1}
\atrset{const/lutWeights/dsrWeighted/2}{100}
\atrset{eta/span/WM/M0/min}{0.114}
\atrset{eta/span/WM/M0/max}{0.123}
\atrset{eta/span/WM/M0/range}{0.114--0.123}
\atrset{eta/span/WM/M0/max2}{0.12}
\atrset{eta/span/WM/MB/min}{0.133}
\atrset{eta/span/WM/MB/max}{0.140}
\atrset{eta/span/WM/MB/range}{0.133--0.140}
\atrset{eta/span/WM/MB/max2}{0.14}
\atrset{eta/sd/ses1_0p9/GM/M0/min}{0.020}
\atrset{eta/sd/ses1_0p9/GM/M0/max}{0.022}
\atrset{eta/sd/ses1_0p9/GM/M0/range}{0.020--0.022}
\atrset{eta/sd/ses1_0p9/GM/M0/mean}{0.021}
\atrset{eta/sd/ses1_0p9/WM/M0/min}{0.045}
\atrset{eta/sd/ses1_0p9/WM/M0/max}{0.047}
\atrset{eta/sd/ses1_0p9/WM/M0/range}{0.045--0.047}
\atrset{eta/sd/ses1_0p9/WM/M0/mean}{0.046}
\atrset{eta/sd/ses1_0p9/CSF/M0/min}{0.012}
\atrset{eta/sd/ses1_0p9/CSF/M0/max}{0.015}
\atrset{eta/sd/ses1_0p9/CSF/M0/range}{0.012--0.015}
\atrset{eta/sd/ses1_0p9/CSF/M0/mean}{0.014}
\atrset{eta/sd/ses1_0p9/GM/MB/min}{0.026}
\atrset{eta/sd/ses1_0p9/GM/MB/max}{0.028}
\atrset{eta/sd/ses1_0p9/GM/MB/range}{0.026--0.028}
\atrset{eta/sd/ses1_0p9/GM/MB/mean}{0.027}
\atrset{eta/sd/ses1_0p9/WM/MB/min}{0.048}
\atrset{eta/sd/ses1_0p9/WM/MB/max}{0.052}
\atrset{eta/sd/ses1_0p9/WM/MB/range}{0.048--0.052}
\atrset{eta/sd/ses1_0p9/WM/MB/mean}{0.050}
\atrset{eta/sd/ses1_0p9/CSF/MB/min}{0.005}
\atrset{eta/sd/ses1_0p9/CSF/MB/max}{0.012}
\atrset{eta/sd/ses1_0p9/CSF/MB/range}{0.005--0.012}
\atrset{eta/sd/ses1_0p9/CSF/MB/mean}{0.009}
\atrset{eta/sd/ses1_0p9/GM/MT/min}{0.003}
\atrset{eta/sd/ses1_0p9/GM/MT/max}{0.007}
\atrset{eta/sd/ses1_0p9/GM/MT/range}{0.003--0.007}
\atrset{eta/sd/ses1_0p9/GM/MT/mean}{0.005}
\atrset{eta/sd/ses1_0p9/WM/MT/min}{0.006}
\atrset{eta/sd/ses1_0p9/WM/MT/max}{0.007}
\atrset{eta/sd/ses1_0p9/WM/MT/range}{0.006--0.007}
\atrset{eta/sd/ses1_0p9/WM/MT/mean}{0.006}
\atrset{eta/sd/ses1_0p9/CSF/MT/min}{0.003}
\atrset{eta/sd/ses1_0p9/CSF/MT/max}{0.012}
\atrset{eta/sd/ses1_0p9/CSF/MT/range}{0.003--0.012}
\atrset{eta/sd/ses1_0p9/CSF/MT/mean}{0.008}
\atrset{eta/sd/ses1_0p9/GM/ME/min}{0.002}
\atrset{eta/sd/ses1_0p9/GM/ME/max}{0.006}
\atrset{eta/sd/ses1_0p9/GM/ME/range}{0.002--0.006}
\atrset{eta/sd/ses1_0p9/GM/ME/mean}{0.005}
\atrset{eta/sd/ses1_0p9/WM/ME/min}{0.005}
\atrset{eta/sd/ses1_0p9/WM/ME/max}{0.006}
\atrset{eta/sd/ses1_0p9/WM/ME/range}{0.005--0.006}
\atrset{eta/sd/ses1_0p9/WM/ME/mean}{0.005}
\atrset{eta/sd/ses1_0p9/CSF/ME/min}{0.004}
\atrset{eta/sd/ses1_0p9/CSF/ME/max}{0.011}
\atrset{eta/sd/ses1_0p9/CSF/ME/range}{0.004--0.011}
\atrset{eta/sd/ses1_0p9/CSF/ME/mean}{0.008}
\atrset{eta/sd/ses2_0p6/GM/M0/min}{0.008}
\atrset{eta/sd/ses2_0p6/GM/M0/max}{0.013}
\atrset{eta/sd/ses2_0p6/GM/M0/range}{0.008--0.013}
\atrset{eta/sd/ses2_0p6/GM/M0/mean}{0.011}
\atrset{eta/sd/ses2_0p6/WM/M0/min}{0.037}
\atrset{eta/sd/ses2_0p6/WM/M0/max}{0.038}
\atrset{eta/sd/ses2_0p6/WM/M0/range}{0.037--0.038}
\atrset{eta/sd/ses2_0p6/WM/M0/mean}{0.038}
\atrset{eta/sd/ses2_0p6/CSF/M0/min}{0.010}
\atrset{eta/sd/ses2_0p6/CSF/M0/max}{0.017}
\atrset{eta/sd/ses2_0p6/CSF/M0/range}{0.010--0.017}
\atrset{eta/sd/ses2_0p6/CSF/M0/mean}{0.013}
\atrset{eta/sd/ses2_0p6/GM/MB/min}{0.027}
\atrset{eta/sd/ses2_0p6/GM/MB/max}{0.029}
\atrset{eta/sd/ses2_0p6/GM/MB/range}{0.027--0.029}
\atrset{eta/sd/ses2_0p6/GM/MB/mean}{0.028}
\atrset{eta/sd/ses2_0p6/WM/MB/min}{0.049}
\atrset{eta/sd/ses2_0p6/WM/MB/max}{0.054}
\atrset{eta/sd/ses2_0p6/WM/MB/range}{0.049--0.054}
\atrset{eta/sd/ses2_0p6/WM/MB/mean}{0.052}
\atrset{eta/sd/ses2_0p6/CSF/MB/min}{0.010}
\atrset{eta/sd/ses2_0p6/CSF/MB/max}{0.028}
\atrset{eta/sd/ses2_0p6/CSF/MB/range}{0.010--0.028}
\atrset{eta/sd/ses2_0p6/CSF/MB/mean}{0.019}
\atrset{eta/sd/ses2_0p6/GM/ME/min}{0.012}
\atrset{eta/sd/ses2_0p6/GM/ME/max}{0.016}
\atrset{eta/sd/ses2_0p6/GM/ME/range}{0.012--0.016}
\atrset{eta/sd/ses2_0p6/GM/ME/mean}{0.015}
\atrset{eta/sd/ses2_0p6/WM/ME/min}{0.013}
\atrset{eta/sd/ses2_0p6/WM/ME/max}{0.015}
\atrset{eta/sd/ses2_0p6/WM/ME/range}{0.013--0.015}
\atrset{eta/sd/ses2_0p6/WM/ME/mean}{0.014}
\atrset{eta/sd/ses2_0p6/CSF/ME/min}{0.010}
\atrset{eta/sd/ses2_0p6/CSF/ME/max}{0.024}
\atrset{eta/sd/ses2_0p6/CSF/ME/range}{0.010--0.024}
\atrset{eta/sd/ses2_0p6/CSF/ME/mean}{0.018}
\atrset{eta/sd/ses2_0p6/GM/M0_NLM/min}{0.008}
\atrset{eta/sd/ses2_0p6/GM/M0_NLM/max}{0.013}
\atrset{eta/sd/ses2_0p6/GM/M0_NLM/range}{0.008--0.013}
\atrset{eta/sd/ses2_0p6/GM/M0_NLM/mean}{0.011}
\atrset{eta/sd/ses2_0p6/WM/M0_NLM/min}{0.037}
\atrset{eta/sd/ses2_0p6/WM/M0_NLM/max}{0.039}
\atrset{eta/sd/ses2_0p6/WM/M0_NLM/range}{0.037--0.039}
\atrset{eta/sd/ses2_0p6/WM/M0_NLM/mean}{0.038}
\atrset{eta/sd/ses2_0p6/CSF/M0_NLM/min}{0.009}
\atrset{eta/sd/ses2_0p6/CSF/M0_NLM/max}{0.017}
\atrset{eta/sd/ses2_0p6/CSF/M0_NLM/range}{0.009--0.017}
\atrset{eta/sd/ses2_0p6/CSF/M0_NLM/mean}{0.012}
\atrset{eta/sd/ses2_0p6/GM/MB_NLM/min}{0.025}
\atrset{eta/sd/ses2_0p6/GM/MB_NLM/max}{0.026}
\atrset{eta/sd/ses2_0p6/GM/MB_NLM/range}{0.025--0.026}
\atrset{eta/sd/ses2_0p6/GM/MB_NLM/mean}{0.026}
\atrset{eta/sd/ses2_0p6/WM/MB_NLM/min}{0.049}
\atrset{eta/sd/ses2_0p6/WM/MB_NLM/max}{0.054}
\atrset{eta/sd/ses2_0p6/WM/MB_NLM/range}{0.049--0.054}
\atrset{eta/sd/ses2_0p6/WM/MB_NLM/mean}{0.051}
\atrset{eta/sd/ses2_0p6/CSF/MB_NLM/min}{0.012}
\atrset{eta/sd/ses2_0p6/CSF/MB_NLM/max}{0.028}
\atrset{eta/sd/ses2_0p6/CSF/MB_NLM/range}{0.012--0.028}
\atrset{eta/sd/ses2_0p6/CSF/MB_NLM/mean}{0.020}
\atrset{eta/sd/ses2_0p6/GM/ME_NLM/min}{0.010}
\atrset{eta/sd/ses2_0p6/GM/ME_NLM/max}{0.014}
\atrset{eta/sd/ses2_0p6/GM/ME_NLM/range}{0.010--0.014}
\atrset{eta/sd/ses2_0p6/GM/ME_NLM/mean}{0.012}
\atrset{eta/sd/ses2_0p6/WM/ME_NLM/min}{0.009}
\atrset{eta/sd/ses2_0p6/WM/ME_NLM/max}{0.011}
\atrset{eta/sd/ses2_0p6/WM/ME_NLM/range}{0.009--0.011}
\atrset{eta/sd/ses2_0p6/WM/ME_NLM/mean}{0.011}
\atrset{eta/sd/ses2_0p6/CSF/ME_NLM/min}{0.011}
\atrset{eta/sd/ses2_0p6/CSF/ME_NLM/max}{0.025}
\atrset{eta/sd/ses2_0p6/CSF/ME_NLM/range}{0.011--0.025}
\atrset{eta/sd/ses2_0p6/CSF/ME_NLM/mean}{0.018}
\atrset{eta/sd/ses2_all/GM/M0/min}{0.012}
\atrset{eta/sd/ses2_all/GM/M0/max}{0.016}
\atrset{eta/sd/ses2_all/GM/M0/range}{0.012--0.016}
\atrset{eta/sd/ses2_all/GM/M0/mean}{0.014}
\atrset{eta/sd/ses2_all/WM/M0/min}{0.043}
\atrset{eta/sd/ses2_all/WM/M0/max}{0.050}
\atrset{eta/sd/ses2_all/WM/M0/range}{0.043--0.050}
\atrset{eta/sd/ses2_all/WM/M0/mean}{0.047}
\atrset{eta/sd/ses2_all/CSF/M0/min}{0.008}
\atrset{eta/sd/ses2_all/CSF/M0/max}{0.018}
\atrset{eta/sd/ses2_all/CSF/M0/range}{0.008--0.018}
\atrset{eta/sd/ses2_all/CSF/M0/mean}{0.013}
\atrset{eta/sd/ses2_all/GM/MB/min}{0.023}
\atrset{eta/sd/ses2_all/GM/MB/max}{0.024}
\atrset{eta/sd/ses2_all/GM/MB/range}{0.023--0.024}
\atrset{eta/sd/ses2_all/GM/MB/mean}{0.023}
\atrset{eta/sd/ses2_all/WM/MB/min}{0.047}
\atrset{eta/sd/ses2_all/WM/MB/max}{0.055}
\atrset{eta/sd/ses2_all/WM/MB/range}{0.047--0.055}
\atrset{eta/sd/ses2_all/WM/MB/mean}{0.052}
\atrset{eta/sd/ses2_all/CSF/MB/min}{0.009}
\atrset{eta/sd/ses2_all/CSF/MB/max}{0.026}
\atrset{eta/sd/ses2_all/CSF/MB/range}{0.009--0.026}
\atrset{eta/sd/ses2_all/CSF/MB/mean}{0.020}
\atrset{eta/sd/ses2_all/GM/ME/min}{0.010}
\atrset{eta/sd/ses2_all/GM/ME/max}{0.014}
\atrset{eta/sd/ses2_all/GM/ME/range}{0.010--0.014}
\atrset{eta/sd/ses2_all/GM/ME/mean}{0.012}
\atrset{eta/sd/ses2_all/WM/ME/min}{0.011}
\atrset{eta/sd/ses2_all/WM/ME/max}{0.013}
\atrset{eta/sd/ses2_all/WM/ME/range}{0.011--0.013}
\atrset{eta/sd/ses2_all/WM/ME/mean}{0.012}
\atrset{eta/sd/ses2_all/CSF/ME/min}{0.009}
\atrset{eta/sd/ses2_all/CSF/ME/max}{0.023}
\atrset{eta/sd/ses2_all/CSF/ME/range}{0.009--0.023}
\atrset{eta/sd/ses2_all/CSF/ME/mean}{0.018}
\atrset{eta/fold/MB_ME/WM/min}{8.5}
\atrset{eta/fold/MB_ME/WM/max}{11.4}
\atrset{eta/fold/MB_ME/WM/range}{8.5--11.4}
\atrset{eta/fold/MB_ME/GM/min}{4.2}
\atrset{eta/fold/MB_ME/GM/max}{11.6}
\atrset{eta/fold/MB_ME/GM/range}{4.2--11.6}
\atrset{eta/fold/M0_ME/WM/min}{8}
\atrset{eta/fold/M0_ME/WM/max}{10}
\atrset{eta/fold/M0_ME/WM/range}{8--10}
\atrset{eta/tissue/GM/min}{0.88}
\atrset{eta/tissue/GM/max}{0.88}
\atrset{eta/tissue/GM/range}{0.88}
\atrset{eta/tissue/GM/mean}{0.88}
\atrset{eta/tissue/GM/s1}{0.883}
\atrset{eta/tissue/GM/s2}{0.876}
\atrset{eta/tissue/GM/s3}{0.877}
\atrset{eta/tissue/GM/R1/min}{0.64}
\atrset{eta/tissue/GM/R1/max}{0.70}
\atrset{eta/tissue/GM/R1/range}{0.64--0.70}
\atrset{eta/tissue/WM/min}{0.81}
\atrset{eta/tissue/WM/max}{0.81}
\atrset{eta/tissue/WM/range}{0.81}
\atrset{eta/tissue/WM/mean}{0.81}
\atrset{eta/tissue/WM/s1}{0.814}
\atrset{eta/tissue/WM/s2}{0.805}
\atrset{eta/tissue/WM/s3}{0.810}
\atrset{eta/tissue/WM/R1/min}{1.02}
\atrset{eta/tissue/WM/R1/max}{1.09}
\atrset{eta/tissue/WM/R1/range}{1.02--1.09}
\atrset{eta/tissue/CSF/min}{0.96}
\atrset{eta/tissue/CSF/max}{0.98}
\atrset{eta/tissue/CSF/range}{0.96--0.98}
\atrset{eta/tissue/CSF/mean}{0.97}
\atrset{eta/tissue/CSF/s1}{0.958}
\atrset{eta/tissue/CSF/s2}{0.980}
\atrset{eta/tissue/CSF/s3}{0.983}
\atrset{eta/tissue/CSF/R1/min}{0.25}
\atrset{eta/tissue/CSF/R1/max}{0.25}
\atrset{eta/tissue/CSF/R1/range}{0.25}
\atrset{eta/line/a}{1.020}
\atrset{eta/line/negb}{0.202}
\atrset{eta/line/rms}{0.009}
\atrset{eta/line/maxres/CSF}{0.013}
\atrset{eta/line/own/s1}{-0.188}
\atrset{eta/line/loso/s1/a}{1.029}
\atrset{eta/line/loso/s1/negb}{0.209}
\atrset{eta/line/own/s2}{-0.212}
\atrset{eta/line/loso/s2/a}{1.017}
\atrset{eta/line/loso/s2/negb}{0.197}
\atrset{eta/line/own/s3}{-0.207}
\atrset{eta/line/loso/s3/a}{1.016}
\atrset{eta/line/loso/s3/negb}{0.200}
\atrset{eta/line/loso/da}{0.008}
\atrset{eta/line/loso/db}{0.007}
\atrset{eta/line/seg/CSFGM}{-0.229}
\atrset{eta/line/seg/GMWM}{-0.174}
\atrset{eta/line/atb0}{0.966}
\atrset{eta/kscan/ses1/sdgain/max}{0.004}
\atrset{eta/kscan/ses1/k/min}{1.000}
\atrset{eta/kscan/ses1/k/max}{1.050}
\atrset{eta/kscan/ses1/k/range}{1.000--1.050}
\atrset{eta/kscan/ses1/k2/min}{1.00}
\atrset{eta/kscan/ses1/k2/max}{1.05}
\atrset{eta/kscan/ses1/k2/range}{1.00--1.05}
\atrset{eta/kscan/ses1/kdevmax}{5}
\atrset{eta/kscan/ses1/etaGM/min}{0.875}
\atrset{eta/kscan/ses1/etaGM/max}{0.900}
\atrset{eta/kscan/ses1/etaGM/range}{0.875--0.900}
\atrset{eta/kscan/ses1/etaWM/min}{0.800}
\atrset{eta/kscan/ses1/etaWM/max}{0.825}
\atrset{eta/kscan/ses1/etaWM/range}{0.800--0.825}
\atrset{eta/kscan/ses1/sdGM/min}{0.003}
\atrset{eta/kscan/ses1/sdGM/max}{0.003}
\atrset{eta/kscan/ses1/sdGM/range}{0.003}
\atrset{eta/kscan/ses1/sdWM/min}{0.004}
\atrset{eta/kscan/ses1/sdWM/max}{0.007}
\atrset{eta/kscan/ses1/sdWM/range}{0.004--0.007}
\atrset{eta/kscan/ses2/sdgain/max}{0.014}
\atrset{eta/kscan/ses2/k/min}{1.050}
\atrset{eta/kscan/ses2/k/max}{1.075}
\atrset{eta/kscan/ses2/k/range}{1.050--1.075}
\atrset{eta/kscan/ses2/k2/min}{1.05}
\atrset{eta/kscan/ses2/k2/max}{1.08}
\atrset{eta/kscan/ses2/k2/range}{1.05--1.08}
\atrset{eta/kscan/ses2/kdevmax}{7}
\atrset{eta/kscan/ses2/etaGM/min}{0.875}
\atrset{eta/kscan/ses2/etaGM/max}{0.900}
\atrset{eta/kscan/ses2/etaGM/range}{0.875--0.900}
\atrset{eta/kscan/ses2/etaWM/min}{0.800}
\atrset{eta/kscan/ses2/etaWM/max}{0.825}
\atrset{eta/kscan/ses2/etaWM/range}{0.800--0.825}
\atrset{eta/kscan/ses2/sdGM/min}{0.003}
\atrset{eta/kscan/ses2/sdGM/max}{0.005}
\atrset{eta/kscan/ses2/sdGM/range}{0.003--0.005}
\atrset{eta/kscan/ses2/sdWM/min}{0.002}
\atrset{eta/kscan/ses2/sdWM/max}{0.005}
\atrset{eta/kscan/ses2/sdWM/range}{0.002--0.005}
\atrset{eta/kscan/ses2/fixed/k100/GM/min}{0.015}
\atrset{eta/kscan/ses2/fixed/k100/GM/max}{0.019}
\atrset{eta/kscan/ses2/fixed/k100/GM/range}{0.015--0.019}
\atrset{eta/kscan/ses2/fixed/k100/WM/min}{0.015}
\atrset{eta/kscan/ses2/fixed/k100/WM/max}{0.016}
\atrset{eta/kscan/ses2/fixed/k100/WM/range}{0.015--0.016}
\atrset{eta/kscan/ses2/fixed/k105/GM/min}{0.003}
\atrset{eta/kscan/ses2/fixed/k105/GM/max}{0.008}
\atrset{eta/kscan/ses2/fixed/k105/GM/range}{0.003--0.008}
\atrset{eta/kscan/ses2/fixed/k105/WM/min}{0.004}
\atrset{eta/kscan/ses2/fixed/k105/WM/max}{0.007}
\atrset{eta/kscan/ses2/fixed/k105/WM/range}{0.004--0.007}
\atrset{eta/vsb1/GM/eta/min}{0.861}
\atrset{eta/vsb1/GM/eta/max}{0.891}
\atrset{eta/vsb1/GM/eta/range}{0.861--0.891}
\atrset{eta/vsb1/GM/b1/min}{0.74}
\atrset{eta/vsb1/GM/b1/max}{1.16}
\atrset{eta/vsb1/GM/b1/range}{0.74--1.16}
\atrset{eta/vsb1/WM/eta/min}{0.800}
\atrset{eta/vsb1/WM/eta/max}{0.822}
\atrset{eta/vsb1/WM/eta/range}{0.800--0.822}
\atrset{eta/vsb1/WM/b1/min}{0.78}
\atrset{eta/vsb1/WM/b1/max}{1.13}
\atrset{eta/vsb1/WM/b1/range}{0.78--1.13}
\atrset{eta/vsb1/CSF/eta/min}{0.934}
\atrset{eta/vsb1/CSF/eta/max}{0.994}
\atrset{eta/vsb1/CSF/eta/range}{0.934--0.994}
\atrset{eta/vsb1/CSF/b1/min}{0.76}
\atrset{eta/vsb1/CSF/b1/max}{1.17}
\atrset{eta/vsb1/CSF/b1/range}{0.76--1.17}
\atrset{eta/vsb1/b1span}{42}
\atrset{eta/pulse/diff/min}{-0.001}
\atrset{eta/pulse/diff/max}{+0.002}
\atrset{eta/pulse/diff/range}{-0.001--+0.002}
\atrset{eta/pulse/csflower/min}{0.002}
\atrset{eta/pulse/csflower/max}{0.007}
\atrset{eta/pulse/csflower/range}{0.002--0.007}
\atrset{eta/sweep/GM/eta}{0.880}
\atrset{eta/sweep/GM/sd}{0.006}
\atrset{eta/sweep/WM/eta}{0.800}
\atrset{eta/sweep/WM/sd}{0.006}
\atrset{eta/sweep/GM/etafit}{0.875}
\atrset{eta/sweep/GM/sdfit}{0.006}
\atrset{eta/sweep/WM/etafit}{0.804}
\atrset{eta/sweep/WM/sdfit}{0.006}
\atrset{eta/sweep/all/GM/etafit/min}{0.87}
\atrset{eta/sweep/all/GM/etafit/max}{0.88}
\atrset{eta/sweep/all/GM/etafit/range}{0.87--0.88}
\atrset{eta/sweep/all/WM/etafit/min}{0.80}
\atrset{eta/sweep/all/WM/etafit/max}{0.81}
\atrset{eta/sweep/all/WM/etafit/range}{0.80--0.81}
\atrset{eta/sweep/cross/eta}{0.84}
\atrset{eta/sweep/cross/sd}{0.013}
\atrset{eta/sweep/cross/fold/min}{2.2}
\atrset{eta/sweep/cross/fold/max}{2.2}
\atrset{eta/sweep/cross/fold/range}{2.2}
\atrset{eta/sweep/at096/GM}{0.028}
\atrset{eta/sweep/at096/WM}{0.052}
\atrset{eta/deta/A900/GM}{0.63}
\atrset{eta/deta/A900/WM}{0.62}
\atrset{eta/deta/B900/GM}{0.85}
\atrset{eta/deta/B900/WM}{1.09}
\atrset{eta/deta/C900/GM}{0.90}
\atrset{eta/deta/C900/WM}{1.25}
\atrset{eta/deta/D900/GM}{0.87}
\atrset{eta/deta/D900/WM}{0.95}
\atrset{eta/deta/E900/GM}{1.49}
\atrset{eta/deta/E900/WM}{1.52}
\atrset{eta/deta/C600/GM}{0.79}
\atrset{eta/deta/C600/WM}{1.00}
\atrset{eta/deta/A600/GM}{0.53}
\atrset{eta/deta/A600/WM}{0.49}
\atrset{eta/deta/B600/GM}{0.95}
\atrset{eta/deta/B600/WM}{0.93}
\atrset{eta/deta/ratio/WM}{2.4}
\atrset{eta/map/csf/low/min}{0.87}
\atrset{eta/map/csf/low/max}{0.87}
\atrset{eta/map/csf/low/range}{0.87}
\atrset{eta/map/csf/high/min}{0.90}
\atrset{eta/map/csf/high/max}{0.93}
\atrset{eta/map/csf/high/range}{0.90--0.93}
\atrset{eta/map/median/GM/min}{0.871}
\atrset{eta/map/median/GM/max}{0.880}
\atrset{eta/map/median/GM/range}{0.871--0.880}
\atrset{eta/map/median/WM/min}{0.831}
\atrset{eta/map/median/WM/max}{0.841}
\atrset{eta/map/median/WM/range}{0.831--0.841}
\atrset{eta/loo/rms/GM/m0}{0.030}
\atrset{eta/loo/rms/GM/m1}{0.015}
\atrset{eta/loo/rms/GM/m2}{0.008}
\atrset{eta/loo/rms/WM/m0}{0.056}
\atrset{eta/loo/rms/WM/m1}{0.014}
\atrset{eta/loo/rms/WM/m2}{0.011}
\atrset{eta/loo/rms/CSF/m0}{0.007}
\atrset{eta/loo/rms/CSF/m1}{0.037}
\atrset{eta/loo/rms/CSF/m2}{0.016}
\atrset{eta/loo/A900/WM/m0}{-0.08}
\atrset{eta/loo/A900/WM/m2/min}{+0.007}
\atrset{eta/loo/A900/WM/m2/max}{+0.012}
\atrset{eta/loo/A900/WM/m2/range}{+0.007--+0.012}
\atrset{eta/loo/E900/WM/m0}{+0.09}
\atrset{eta/loo/E900/WM/m2/min}{+0.017}
\atrset{eta/loo/E900/WM/m2/max}{+0.021}
\atrset{eta/loo/E900/WM/m2/range}{+0.017--+0.021}
\atrset{eta/loo/E900/WM/m2abs/min}{0.017}
\atrset{eta/loo/E900/WM/m2abs/max}{0.021}
\atrset{eta/loo/E900/WM/m2abs/range}{0.017--0.021}
\atrset{eta/loo/E900/WM/m0abs}{0.09}
\atrset{eta/loo/E900/CSF/m1/min}{-0.08}
\atrset{eta/loo/E900/CSF/m1/max}{-0.06}
\atrset{eta/loo/E900/CSF/m1/range}{-0.08---0.06}
\atrset{eta/loo/s1/E900/CSF/eta}{0.86}
\atrset{eta/loso/GM/own/min}{0.0028}
\atrset{eta/loso/GM/own/max}{0.0069}
\atrset{eta/loso/GM/own/range}{0.0028--0.0069}
\atrset{eta/loso/GM/others/min}{0.0029}
\atrset{eta/loso/GM/others/max}{0.0072}
\atrset{eta/loso/GM/others/range}{0.0029--0.0072}
\atrset{eta/loso/GM/increase/min}{0.000}
\atrset{eta/loso/GM/increase/max}{0.000}
\atrset{eta/loso/GM/increase/range}{0.000}
\atrset{eta/loso/GM/increase/max4}{0.0003}
\atrset{eta/loso/WM/own/min}{0.0058}
\atrset{eta/loso/WM/own/max}{0.0072}
\atrset{eta/loso/WM/own/range}{0.0058--0.0072}
\atrset{eta/loso/WM/others/min}{0.0059}
\atrset{eta/loso/WM/others/max}{0.0077}
\atrset{eta/loso/WM/others/range}{0.0059--0.0077}
\atrset{eta/loso/WM/increase/min}{0.000}
\atrset{eta/loso/WM/increase/max}{0.001}
\atrset{eta/loso/WM/increase/range}{0.000--0.001}
\atrset{eta/loso/WM/increase/max4}{0.0005}
\atrset{eta/loso/CSF/own/min}{0.0020}
\atrset{eta/loso/CSF/own/max}{0.0063}
\atrset{eta/loso/CSF/own/range}{0.0020--0.0063}
\atrset{eta/loso/CSF/others/min}{0.0035}
\atrset{eta/loso/CSF/others/max}{0.0089}
\atrset{eta/loso/CSF/others/range}{0.0035--0.0089}
\atrset{eta/loso/CSF/increase/min}{0.001}
\atrset{eta/loso/CSF/increase/max}{0.003}
\atrset{eta/loso/CSF/increase/range}{0.001--0.003}
\atrset{eta/loso/CSF/increase/max4}{0.0026}
\atrset{eta/loso/GMWM/increase/max}{0.0005}
\atrset{eta/ses2/CA/WM/s1}{0.002}
\atrset{eta/ses2/CA/WM/s2}{0.008}
\atrset{eta/ses2/CA/WM/s3}{0.003}
\atrset{eta/ses2/CA/WM/max}{0.008}
\atrset{eta/ses2/C900vsCA/max}{0.005}
\atrset{eta/ses2/B600offset/min}{0.021}
\atrset{eta/ses2/B600offset/max}{0.025}
\atrset{eta/ses2/B600offset/range}{0.021--0.025}
\atrset{eta/ses2/AminusC/GM/min}{0.007}
\atrset{eta/ses2/AminusC/GM/max}{0.014}
\atrset{eta/ses2/AminusC/GM/range}{0.007--0.014}
\atrset{eta/ses2/C900sessions/GM/min}{0.001}
\atrset{eta/ses2/C900sessions/GM/max}{0.007}
\atrset{eta/ses2/C900sessions/GM/range}{0.001--0.007}
\atrset{eta/ses2/C900sessions/WM/min}{0.001}
\atrset{eta/ses2/C900sessions/WM/max}{0.010}
\atrset{eta/ses2/C900sessions/WM/range}{0.001--0.010}
\atrset{eta/ses2/C900sessions/max}{0.010}
\atrset{eta/ses2/B600vsC600/M0/max}{0.016}
\atrset{eta/ses2/B600offset/M0E/max}{0.012}
\atrset{eta/ses2/B600offset/b1err/min}{5}
\atrset{eta/ses2/B600offset/b1err/max}{7}
\atrset{eta/ses2/B600offset/b1err/range}{5--7}
\atrset{eta/b1/ses1/GM/min}{0.93}
\atrset{eta/b1/ses1/GM/max}{0.96}
\atrset{eta/b1/ses1/GM/range}{0.93--0.96}
\atrset{eta/b1/ses2/GM/min}{0.91}
\atrset{eta/b1/ses2/GM/max}{0.93}
\atrset{eta/b1/ses2/GM/range}{0.91--0.93}
\atrset{eta/b1res/B600/min}{+0.013}
\atrset{eta/b1res/B600/max}{+0.027}
\atrset{eta/b1res/B600/range}{+0.013--+0.027}
\atrset{eta/b1res/others/var}{0.021}
\atrset{eta/b1res/others/max}{0.02}
\atrset{eta/sa2rage/lower/min}{0.8}
\atrset{eta/sa2rage/lower/max}{2.9}
\atrset{eta/sa2rage/lower/range}{0.8--2.9}
\atrset{eta/regions/ses1/n}{392}
\atrset{eta/regions/ses1/a}{1.015}
\atrset{eta/regions/ses1/negb}{0.189}
\atrset{eta/regions/ses1/r}{-0.64}
\atrset{eta/regions/ses1/noBG/a}{1.017}
\atrset{eta/regions/ses1/noBG/negb}{0.193}
\atrset{eta/regions/ses1/precision}{0.016}
\atrset{eta/regions/ses1/cortex/resid}{+0.009}
\atrset{eta/regions/ses1/cortex/b1/min}{0.75}
\atrset{eta/regions/ses1/cortex/b1/max}{1.11}
\atrset{eta/regions/ses1/cortex/b1/range}{0.75--1.11}
\atrset{eta/regions/ses1/cortex/b1corr}{+0.01}
\atrset{eta/regions/ses1/nuclei/resid/min}{0.018}
\atrset{eta/regions/ses1/nuclei/resid/max}{0.024}
\atrset{eta/regions/ses1/nuclei/resid/range}{0.018--0.024}
\atrset{eta/regions/ses1/nuclei/resid/approx}{0.02}
\atrset{eta/regions/ses1/pallidum/resid}{+0.020}
\atrset{eta/regions/ses1/thalamus/resid}{+0.022}
\atrset{eta/regions/ses1/ventralDC/resid}{-0.004}
\atrset{eta/regions/ses1/nuclei/dR1/min}{0.005}
\atrset{eta/regions/ses1/nuclei/dR1/max}{0.023}
\atrset{eta/regions/ses1/nuclei/dR1/range}{0.005--0.023}
\atrset{eta/regions/ses1/nuclei/dR1pct/min}{2}
\atrset{eta/regions/ses1/nuclei/dR1pct/max}{3}
\atrset{eta/regions/ses1/nuclei/dR1pct/range}{2--3}
\atrset{eta/regions/ses1/nuclei/sdME/min}{0.007}
\atrset{eta/regions/ses1/nuclei/sdME/max}{0.009}
\atrset{eta/regions/ses1/nuclei/sdME/range}{0.007--0.009}
\atrset{eta/regions/ses1/nuclei/sdmin/min}{0.005}
\atrset{eta/regions/ses1/nuclei/sdmin/max}{0.007}
\atrset{eta/regions/ses1/nuclei/sdmin/range}{0.005--0.007}
\atrset{eta/regions/ses1/nuclei/sdM0/min}{0.030}
\atrset{eta/regions/ses1/nuclei/sdM0/max}{0.051}
\atrset{eta/regions/ses1/nuclei/sdM0/range}{0.030--0.051}
\atrset{eta/regions/ses1/nuclei/b1/min}{1.06}
\atrset{eta/regions/ses1/nuclei/b1/max}{1.11}
\atrset{eta/regions/ses1/nuclei/b1/range}{1.06--1.11}
\atrset{eta/regions/ses1/cerebellum/below/min}{0.021}
\atrset{eta/regions/ses1/cerebellum/below/max}{0.035}
\atrset{eta/regions/ses1/cerebellum/below/range}{0.021--0.035}
\atrset{eta/regions/ses1/cerebellum/sdmin/min}{0.015}
\atrset{eta/regions/ses1/cerebellum/sdmin/max}{0.022}
\atrset{eta/regions/ses1/cerebellum/sdmin/range}{0.015--0.022}
\atrset{eta/regions/ses2/n}{374}
\atrset{eta/regions/ses2/a}{0.990}
\atrset{eta/regions/ses2/negb}{0.164}
\atrset{eta/regions/ses2/r}{-0.59}
\atrset{eta/regions/ses2/noBG/a}{1.003}
\atrset{eta/regions/ses2/noBG/negb}{0.183}
\atrset{eta/regions/ses2/precision}{0.035}
\atrset{eta/regions/ses2/cortex/resid}{-0.002}
\atrset{eta/regions/ses2/cortex/b1/min}{0.71}
\atrset{eta/regions/ses2/cortex/b1/max}{1.09}
\atrset{eta/regions/ses2/cortex/b1/range}{0.71--1.09}
\atrset{eta/regions/ses2/cortex/b1corr}{+0.24}
\atrset{eta/regions/ses2/nuclei/resid/min}{0.007}
\atrset{eta/regions/ses2/nuclei/resid/max}{0.021}
\atrset{eta/regions/ses2/nuclei/resid/range}{0.007--0.021}
\atrset{eta/regions/ses2/nuclei/resid/approx}{0.02}
\atrset{eta/regions/ses2/pallidum/resid}{+0.021}
\atrset{eta/regions/ses2/thalamus/resid}{+0.021}
\atrset{eta/regions/ses2/ventralDC/resid}{+0.008}
\atrset{eta/regions/ses2/offset}{-0.008}
\atrset{eta/nucleik/kbest/min}{0.975}
\atrset{eta/nucleik/kbest/max}{1.050}
\atrset{eta/nucleik/kbest/range}{0.975--1.050}
\atrset{eta/nucleik/lower/min}{3}
\atrset{eta/nucleik/lower/max}{9}
\atrset{eta/nucleik/lower/range}{3--9}
\atrset{eta/nucleik/sdratio/min}{1.2}
\atrset{eta/nucleik/sdratio/max}{3.8}
\atrset{eta/nucleik/sdratio/range}{1.2--3.8}
\atrset{eta/pd/ses1/M0/WM/sd}{0.009}
\atrset{eta/pd/ses1/M0/WM/loo}{0.6}
\atrset{eta/pd/ses1/M0/WM/ratio/min}{0.81}
\atrset{eta/pd/ses1/M0/WM/ratio/max}{0.85}
\atrset{eta/pd/ses1/M0/WM/ratio/range}{0.81--0.85}
\atrset{eta/pd/ses1/M0/CSF/sd}{0.046}
\atrset{eta/pd/ses1/M0/CSF/loo}{3.9}
\atrset{eta/pd/ses1/M0/CSF/ratio/min}{1.19}
\atrset{eta/pd/ses1/M0/CSF/ratio/max}{1.41}
\atrset{eta/pd/ses1/M0/CSF/ratio/range}{1.19--1.41}
\atrset{eta/pd/ses1/MB/WM/sd}{0.009}
\atrset{eta/pd/ses1/MB/WM/loo}{0.8}
\atrset{eta/pd/ses1/MB/WM/ratio/min}{0.81}
\atrset{eta/pd/ses1/MB/WM/ratio/max}{0.85}
\atrset{eta/pd/ses1/MB/WM/ratio/range}{0.81--0.85}
\atrset{eta/pd/ses1/MB/CSF/sd}{0.033}
\atrset{eta/pd/ses1/MB/CSF/loo}{3.1}
\atrset{eta/pd/ses1/MB/CSF/ratio/min}{1.20}
\atrset{eta/pd/ses1/MB/CSF/ratio/max}{1.37}
\atrset{eta/pd/ses1/MB/CSF/ratio/range}{1.20--1.37}
\atrset{eta/pd/ses1/ME/WM/sd}{0.004}
\atrset{eta/pd/ses1/ME/WM/loo}{0.4}
\atrset{eta/pd/ses1/ME/WM/ratio/min}{0.82}
\atrset{eta/pd/ses1/ME/WM/ratio/max}{0.85}
\atrset{eta/pd/ses1/ME/WM/ratio/range}{0.82--0.85}
\atrset{eta/pd/ses1/ME/CSF/sd}{0.015}
\atrset{eta/pd/ses1/ME/CSF/loo}{0.7}
\atrset{eta/pd/ses1/ME/CSF/ratio/min}{1.13}
\atrset{eta/pd/ses1/ME/CSF/ratio/max}{1.27}
\atrset{eta/pd/ses1/ME/CSF/ratio/range}{1.13--1.27}
\atrset{eta/pd/ses2/M0/WM/sd}{0.008}
\atrset{eta/pd/ses2/M0/WM/loo}{1.1}
\atrset{eta/pd/ses2/M0/WM/ratio/min}{0.81}
\atrset{eta/pd/ses2/M0/WM/ratio/max}{0.85}
\atrset{eta/pd/ses2/M0/WM/ratio/range}{0.81--0.85}
\atrset{eta/pd/ses2/M0/CSF/sd}{0.029}
\atrset{eta/pd/ses2/M0/CSF/loo}{3.3}
\atrset{eta/pd/ses2/M0/CSF/ratio/min}{1.18}
\atrset{eta/pd/ses2/M0/CSF/ratio/max}{1.32}
\atrset{eta/pd/ses2/M0/CSF/ratio/range}{1.18--1.32}
\atrset{eta/pd/ses2/MB/WM/sd}{0.009}
\atrset{eta/pd/ses2/MB/WM/loo}{1.6}
\atrset{eta/pd/ses2/MB/WM/ratio/min}{0.82}
\atrset{eta/pd/ses2/MB/WM/ratio/max}{0.85}
\atrset{eta/pd/ses2/MB/WM/ratio/range}{0.82--0.85}
\atrset{eta/pd/ses2/MB/CSF/sd}{0.049}
\atrset{eta/pd/ses2/MB/CSF/loo}{5.0}
\atrset{eta/pd/ses2/MB/CSF/ratio/min}{1.14}
\atrset{eta/pd/ses2/MB/CSF/ratio/max}{1.32}
\atrset{eta/pd/ses2/MB/CSF/ratio/range}{1.14--1.32}
\atrset{eta/pd/ses2/ME/WM/sd}{0.007}
\atrset{eta/pd/ses2/ME/WM/loo}{1.2}
\atrset{eta/pd/ses2/ME/WM/ratio/min}{0.81}
\atrset{eta/pd/ses2/ME/WM/ratio/max}{0.85}
\atrset{eta/pd/ses2/ME/WM/ratio/range}{0.81--0.85}
\atrset{eta/pd/ses2/ME/CSF/sd}{0.023}
\atrset{eta/pd/ses2/ME/CSF/loo}{2.4}
\atrset{eta/pd/ses2/ME/CSF/ratio/min}{1.13}
\atrset{eta/pd/ses2/ME/CSF/ratio/max}{1.24}
\atrset{eta/pd/ses2/ME/CSF/ratio/range}{1.13--1.24}
\atrset{eta/mtv/n}{377}
\atrset{eta/mtv/R1/r}{-0.64}
\atrset{eta/mtv/R1/rms}{0.021}
\atrset{eta/mtv/MTV/r}{-0.46}
\atrset{eta/mtv/MTV/rms}{0.024}
\atrset{eta/readoutmt/corr/min}{-0.83}
\atrset{eta/readoutmt/corr/max}{+0.92}
\atrset{eta/readoutmt/corr/range}{-0.83--+0.92}
\atrset{eta/noise/A900/min}{1.7}
\atrset{eta/noise/A900/max}{1.8}
\atrset{eta/noise/A900/range}{1.7--1.8}
\atrset{eta/nlm09/rise/min}{0.001}
\atrset{eta/nlm09/rise/max}{0.011}
\atrset{eta/nlm09/sd/before/min}{0.005}
\atrset{eta/nlm09/sd/before/max}{0.006}
\atrset{eta/nlm09/sd/before/range}{0.005--0.006}
\atrset{eta/nlm09/sd/after/min}{0.006}
\atrset{eta/nlm09/sd/after/max}{0.007}
\atrset{eta/nlm09/sd/after/range}{0.006--0.007}
\atrset{eta/nlm06/rise/B600/min}{0.003}
\atrset{eta/nlm06/rise/B600/max}{0.004}
\atrset{eta/nlm06/rise/B600/range}{0.003--0.004}
\atrset{eta/nlm06/rise/CA/min}{0.008}
\atrset{eta/nlm06/rise/CA/max}{0.013}
\atrset{eta/nlm06/rise/CA/range}{0.008--0.013}
\atrset{eta/nlm06/GM/max}{0.003}
\atrset{eta/nlm06/fraction}{29}
\atrset{eta/bias/WM/min}{0.07}
\atrset{eta/bias/WM/max}{0.24}
\atrset{eta/bias/WM/range}{0.07--0.24}
\atrset{eta/bias/WM/pct/min}{7}
\atrset{eta/bias/WM/pct/max}{22}
\atrset{eta/bias/WM/pct/range}{7--22}
\atrset{eta/bias/GM/min}{0.04}
\atrset{eta/bias/GM/max}{0.12}
\atrset{eta/bias/GM/range}{0.04--0.12}
\atrset{eta/bias/GM/pct/min}{6}
\atrset{eta/bias/GM/pct/max}{17}
\atrset{eta/bias/GM/pct/range}{6--17}
\atrset{eta/bias/CSF/pctmax}{3}
\atrset{eta/pool/eta0}{0.97}
\atrset{eta/pool/s00/WM}{0.17}
\atrset{eta/pool/s00/GM}{0.10}
\atrset{eta/pool/s03/WM}{0.13}
\atrset{eta/pool/s03/GM}{0.07}
\atrset{eta/pool/deta/WM}{0.164}
\atrset{eta/pool/sMT/WM}{0.3}
\atrset{eta/pool/deta/GM}{0.095}
\atrset{eta/pool/sMT/GM}{0.4}
\atrset{eta/pool/deta/ratio}{1.7}
\atrset{eta/pool/mpf/ratio}{1.9}
\atrset{eta/pool/wShort/GM/min}{4}
\atrset{eta/pool/wShort/GM/max}{6}
\atrset{eta/pool/wShort/GM/range}{4--6}
\atrset{eta/iron/dR1/min}{0.05}
\atrset{eta/iron/dR1/max}{0.09}
\atrset{eta/iron/dR1/range}{0.05--0.09}
\atrset{eta/iron/deta/min}{0.011}
\atrset{eta/iron/deta/max}{0.018}
\atrset{eta/iron/deta/range}{0.011--0.018}
\atrset{eta/slab/edge/min}{0.81}
\atrset{eta/slab/edge/max}{0.84}
\atrset{eta/slab/edge/range}{0.81--0.84}
\atrset{eta/slab/edgeloss/min}{16}
\atrset{eta/slab/edgeloss/max}{19}
\atrset{eta/slab/edgeloss/range}{16--19}
\atrset{eta/slab/centre/min}{0.99}
\atrset{eta/slab/centre/max}{1.04}
\atrset{eta/slab/centre/range}{0.99--1.04}
\atrset{eta/slab/nonsel/min}{0.98}
\atrset{eta/slab/nonsel/max}{1.06}
\atrset{eta/slab/nonsel/range}{0.98--1.06}
\atrset{eta/acq/matrix/900}{256 \times 240 \times 192}
\atrset{eta/acq/matrix/600}{384 \times 360 \times 256}
\atrset{eta/acq/matrix/sa2rage}{64 \times 60 \times 48}
\atrset{eta/acq/fov/900}{230 \times 215.6 \times 172.8}
\atrset{eta/acq/fov/600}{230 \times 215.6 \times 153.6}
\atrset{eta/acq/grappa}{2}
\atrset{eta/acq/pf}{6/8}
\atrset{eta/acq/ses0/ES}{7.18}
\atrset{eta/acq/ses0/TE}{2.87}
\atrset{eta/acq/ses0/TI1}{366}
\atrset{eta/kspace/TI1}{370}
\atrset{eta/kspace/nexcLate}{9}
\atrset{eta/kspace/kfrac}{10}
\atrset{eta/acq/channels}{32}
\atrset{eta/acq/fatnav}{4}
\atrset{eta/b1src/top}{2}
\atrset{eta/b1src/shareB/sa2/min}{55}
\atrset{eta/b1src/shareB/sa2/max}{60}
\atrset{eta/b1src/shareB/sa2/range}{55--60}
\atrset{eta/b1src/shareB/mp2/min}{42}
\atrset{eta/b1src/shareB/mp2/max}{46}
\atrset{eta/b1src/shareB/mp2/range}{42--46}
\atrset{eta/b1src/BA/sa2/min}{0.064}
\atrset{eta/b1src/BA/sa2/max}{0.078}
\atrset{eta/b1src/BA/sa2/range}{0.064--0.078}
\atrset{eta/b1src/BA/mp2/min}{0.012}
\atrset{eta/b1src/BA/mp2/max}{0.015}
\atrset{eta/b1src/BA/mp2/range}{0.012--0.015}
\atrset{eta/b1src/AC/sa2/min}{0.022}
\atrset{eta/b1src/AC/sa2/max}{0.050}
\atrset{eta/b1src/AC/sa2/range}{0.022--0.050}
\atrset{eta/b1src/AC/mp2/min}{0.009}
\atrset{eta/b1src/AC/mp2/max}{0.039}
\atrset{eta/b1src/AC/mp2/range}{0.009--0.039}
\atrset{eta/b1src/sdTop/sa2/min}{0.043}
\atrset{eta/b1src/sdTop/sa2/max}{0.065}
\atrset{eta/b1src/sdTop/sa2/range}{0.043--0.065}
\atrset{eta/b1src/sdTop/mp2/min}{0.014}
\atrset{eta/b1src/sdTop/mp2/max}{0.028}
\atrset{eta/b1src/sdTop/mp2/range}{0.014--0.028}
\atrset{eta/b1src/stillTop/min}{3}
\atrset{eta/b1src/stillTop/max}{18}
\atrset{eta/b1src/stillTop/range}{3--18}
\atrset{eta/b1src/sdAll/sa2/min}{0.0060}
\atrset{eta/b1src/sdAll/sa2/max}{0.0080}
\atrset{eta/b1src/sdAll/sa2/range}{0.0060--0.0080}
\atrset{eta/b1src/sdAll/mp2/min}{0.0053}
\atrset{eta/b1src/sdAll/mp2/max}{0.0078}
\atrset{eta/b1src/sdAll/mp2/range}{0.0053--0.0078}
\atrset{eta/b1src/sdAll/sub03/sa2}{0.0060}
\atrset{eta/b1src/sdAll/sub03/mp2}{0.0078}
\atrset{eta/b1src/b1Top/min}{0.83}
\atrset{eta/b1src/b1Top/max}{0.90}
\atrset{eta/b1src/b1Top/range}{0.83--0.90}
\atrset{eta/b1src/b1All/min}{0.91}
\atrset{eta/b1src/b1All/max}{0.93}
\atrset{eta/b1src/b1All/range}{0.91--0.93}
\atrset{eta/b1src/sens/A600}{+0.03}
\atrset{eta/b1src/sens/B600}{-0.32}
\atrset{eta/b1src/sens/C600}{-0.05}
\atrset{eta/b1src/dip/radius}{10}
\atrset{eta/b1src/dip/pct}{10}
\atrset{eta/b1src/dip/sa2s6/fracTop/min}{41}
\atrset{eta/b1src/dip/sa2s6/fracTop/max}{71}
\atrset{eta/b1src/dip/sa2s6/fracTop/range}{41--71}
\atrset{eta/b1src/dip/sa2s6/fracRest/min}{10}
\atrset{eta/b1src/dip/sa2s6/fracRest/max}{14}
\atrset{eta/b1src/dip/sa2s6/fracRest/range}{10--14}
\atrset{eta/b1src/dip/mp2/fracTop/min}{31}
\atrset{eta/b1src/dip/mp2/fracTop/max}{46}
\atrset{eta/b1src/dip/mp2/fracTop/range}{31--46}
\atrset{eta/b1src/dip/mp2/fracRest/min}{19}
\atrset{eta/b1src/dip/mp2/fracRest/max}{27}
\atrset{eta/b1src/dip/mp2/fracRest/range}{19--27}
\atrset{eta/wmspread/900/min}{1.1}
\atrset{eta/wmspread/900/max}{1.4}
\atrset{eta/wmspread/900/range}{1.1--1.4}
\atrset{eta/cortex/dB1/robust/max}{0.003}
\atrset{eta/cortex/dB1/DE900/min}{0.006}
\atrset{eta/cortex/dB1/DE900/max}{0.019}
\atrset{eta/cortex/dB1/DE900/range}{0.006--0.019}
\atrset{eta/cortex/dB1/A600/min}{0.006}
\atrset{eta/cortex/dB1/A600/max}{0.010}
\atrset{eta/cortex/dB1/A600/range}{0.006--0.010}
\atrset{eta/cortex/dB1/B600/min}{0.022}
\atrset{eta/cortex/dB1/B600/max}{0.038}
\atrset{eta/cortex/dB1/B600/range}{0.022--0.038}
\atrset{eta/cortex/sd/M0/min}{0.025}
\atrset{eta/cortex/sd/M0/max}{0.030}
\atrset{eta/cortex/sd/M0/range}{0.025--0.030}
\atrset{eta/cortex/sd/MB/min}{0.023}
\atrset{eta/cortex/sd/MB/max}{0.024}
\atrset{eta/cortex/sd/MB/range}{0.023--0.024}
\atrset{eta/cortex/sd/MBcM0E/min}{0.017}
\atrset{eta/cortex/sd/MBcM0E/max}{0.021}
\atrset{eta/cortex/sd/MBcM0E/range}{0.017--0.021}
\atrset{eta/cortex/sd/ME/min}{0.010}
\atrset{eta/cortex/sd/ME/max}{0.012}
\atrset{eta/cortex/sd/ME/range}{0.010--0.012}
\atrset{eta/volume/sd/M0/min}{0.029}
\atrset{eta/volume/sd/M0/max}{0.032}
\atrset{eta/volume/sd/M0/range}{0.029--0.032}
\atrset{eta/volume/sd/ME/min}{0.009}
\atrset{eta/volume/sd/ME/max}{0.009}
\atrset{eta/volume/sd/ME/range}{0.009}
\atrset{eta/wmT1/ME/min}{920}
\atrset{eta/wmT1/ME/max}{990}
\atrset{eta/thickness/d096_080/min}{0.009}
\atrset{eta/thickness/d096_080/max}{0.015}
\atrset{eta/thickness/d096_080/range}{0.009--0.015}
\atrset{eta/sa2rage/t1bias/CSF/max}{2.5}
\atrset{motion/leastSubject}{3}
\atrset{motion/sphereRadius}{80}
\atrset{motion/sub-01/meanRMS}{0.46}
\atrset{motion/sub-02/meanRMS}{0.48}
\atrset{motion/sub-03/meanRMS}{0.32}
\atrset{fig1/fold}{0.42}
\atrset{fig1/kink}{1.31}
\atrset{fig1/wrap}{0.11}
\atrset{fig1/offset}{0.08}
\atrset{fig1/uniw/lo}{0.29}
\atrset{fig1/uniw/hi}{0.59}
\atrset{fig1/dsrw/lo}{1.11}
\atrset{fig1/dsrw/hi}{1.56}
\atrset{fig1/R1max}{5}
\atrset{fig1/R1min}{0.02}
\atrset{fig3/main/subject}{2}
\atrset{fig3/si1/subject}{1}
\atrset{fig3/si2/subject}{3}
\atrset{fig4/subject}{3}
\atrset{fig4/csf/UNI1D}{0.42}
\atrset{fig4/csf/ATR1D}{0.26}
\atrset{fig4/wm/UNI1D}{1.07}
\atrset{fig4/wm/ATR1D}{1.18}
\atrset{fig4/uniw2d/wm_frac_gt005}{20}
\atrset{fig4/region1/position}{3.7}
\atrset{fig4/region2/position}{27}
\atrset{fig4/region1/grey/lo}{0}
\atrset{fig4/region1/grey/hi}{1.0}
\atrset{fig4/region2/grey/lo}{0.1}
\atrset{fig4/region2/grey/hi}{1.4}
\atrset{lit/vendorEta}{0.96}
\atrset{lit/callaghan2015/beta0}{0.268}
\atrset{lit/callaghan2015/beta2}{0.0025}
\atrset{lit/pallidumR2star/excess/1}{22}
\atrset{lit/pallidumR2star/excess/2}{35}
\atrset{lit/pallidumR2star/excess/range}{22--35}
\atrset{lit/barbosa2015/R2star/GP}{50.0}
\atrset{lit/weiskopf2013/R2star/GM}{15.2}
\atrset{lit/yarnykh/T2B/WM}{9.7}
\atrset{lit/yarnykh/T2B/CN}{9.3}
\atrset{lit/vangelderen2016/satMP}{87}
\atrset{lit/vangelderen2016/fastT1}{83}
\atrset{lit/vangelderen2016/minTI/1}{176}
\atrset{lit/vangelderen2016/minTI/2}{299}
\atrset{lit/vangelderen2016/minTI/range}{176--299}
\atrset{lit/rioux2016/shortT1}{48}
\atrset{lit/rioux2016/shortWeight}{9}
\atrset{lit/rioux2016/longT1}{939}
\atrset{lit/rioux2016/field}{3.0}
\atrset{lit/rioux2016/mp2rageUnder}{90}
\atrset{lit/yarnykh/mpf/WM}{12.8}
\atrset{lit/yarnykh/mpf/GM}{6.7}
\atrset{lit/yarnykh/field}{3}
\atrset{lit/sabati2013/water/WM}{0.70}
\atrset{lit/sabati2013/water/GM}{0.80}
\atrset{lit/sabati2013/water/CSF}{1.00}
\atrset{lit/sabati2013/ratio/WM}{0.87}
\atrset{lit/sabati2013/ratio/CSF}{1.25}
\atrset{lit/eta0/1}{0.96}
\atrset{lit/eta0/2}{1.00}
\atrset{lit/eta0/range}{0.96--1.00}
\atrset{lit/rioux2016/eta/1}{0.78}
\atrset{lit/rioux2016/eta/2}{0.82}
\atrset{lit/rioux2016/eta/range}{0.78--0.82}
\atrset{lit/fastT1/1}{48}
\atrset{lit/fastT1/2}{92}
\atrset{lit/fastT1/range}{48--92}
\atrset{lit/boundRemain/1}{0.13}
\atrset{lit/boundRemain/2}{0.31}
\atrset{lit/boundRemain/range}{0.13--0.31}
\atrset{lit/olsson2025/HS/a}{1.044}
\atrset{lit/olsson2025/HS/negb}{0.448}
\atrset{lit/olsson2025/TRFOCI/a}{1.021}
\atrset{lit/olsson2025/TRFOCI/negb}{0.399}
\atrset{lit/olsson2025/finv/WM}{0.73}
\atrset{lit/olsson2025/finv/GM}{0.84}
\atrset{lit/olsson2025/field}{7}
\atrset{lit/olsson2025/wmBias/fixed}{21}
\atrset{lit/olsson2025/wmBias/model}{4}
\atrset{lit/olsson2025/multiprot/spread}{1.4}
\atrset{lit/olsson2025/vendorOver}{11}
\atrset{lit/asslander2025/wmT1/1}{0.6}
\atrset{lit/asslander2025/wmT1/2}{1.1}
\atrset{lit/asslander2025/wmT1/range}{0.6--1.1}
\atrset{lit/asslander2025/explainedLit}{62}
\atrset{lit/asslander2025/explainedVivo}{70}
\atrset{lit/reynolds2023/aL}{1.784}
\atrset{lit/reynolds2023/eta}{0.78}
\atrset{lit/reynolds2023/T1L}{0.996}
\atrset{lit/reynolds2023/T1S}{92}
\atrset{lit/reynolds2023/T1sat}{1.013}
\atrset{lit/reynolds2023/field}{3}
\atrset{nulling/count}{11}
\atrset{nulling/countword}{eleven}
\atrset{nulling/foldkink/min}{7}
\atrset{nulling/foldkink/max}{13}
\atrset{nulling/dsrkink/min}{7}
\atrset{nulling/dsrkink/max}{8}
\atrset{nulling/atr/min}{94}
\atrset{nulling/atr/max}{105}
\atrset{med/A900/WM/UNI1D/min}{1.05}
\atrset{med/A900/WM/UNI1D/max}{1.07}
\atrset{med/A900/WM/ATR/min}{1.11}
\atrset{med/A900/WM/ATR/max}{1.18}
\atrset{med/A600/WM/UNI1D/min}{1.06}
\atrset{med/A600/WM/UNI1D/max}{1.12}
\atrset{med/A600/WM/ATR/min}{1.09}
\atrset{med/A600/WM/ATR/max}{1.15}
\atrset{med/uni_vs_atr/maxdiff}{0.01}
\atrset{sd/GM/ATR/min}{0.007}
\atrset{sd/GM/ATR/max}{0.014}
\atrset{sd/GM/ATRcorr/ses-1/min}{0.003}
\atrset{sd/GM/ATRcorr/ses-1/max}{0.004}
\atrset{sd/GM/ATRcorr/ses-2/min}{0.012}
\atrset{sd/GM/ATRcorr/ses-2/max}{0.016}
\atrset{sd/WM/ATR/min}{0.037}
\atrset{sd/WM/ATR/max}{0.045}
\atrset{sd/WM/ATRcorr/ses-1/min}{0.005}
\atrset{sd/WM/ATRcorr/ses-1/max}{0.008}
\atrset{sd/WM/ATRcorr/ses-2/min}{0.013}
\atrset{sd/WM/ATRcorr/ses-2/max}{0.015}
\atrset{med/WM/ATR/maxrange}{0.09}
\atrset{fold/A900/uni1}{0.32}
\atrset{fold/A900/uni2}{1.15}
\atrset{fold/A900/dsr1}{0.55}
\atrset{fold/B900/uni1}{0.42}
\atrset{fold/B900/dsr1}{0.11}
\atrset{fold/B900/dsr2}{1.31}
\atrset{fold/B900/wrap1}{0.11}
\atrset{fold/C900/uni1}{0.53}
\atrset{fold/C900/dsr1}{0.13}
\atrset{fold/C900/dsr2}{1.73}
\atrset{fold/C900/wrap1}{0.13}
\atrset{fold/A600/uni1}{0.07}
\atrset{fold/A600/uni2}{1.30}
\atrset{fold/A600/dsr1}{0.47}
\atrset{fold/B600/dsr1}{0.95}
\atrset{fold/C600/uni1}{0.37}
\atrset{fold/C600/dsr1}{0.08}
\atrset{fold/C600/dsr2}{1.17}
\atrset{fold/C600/wrap1}{0.08}
\atrset{folds/count}{11}
\atrset{folds/inCSF}{3}
\atrset{folds/inGM}{0}
\atrset{folds/inWM}{4}
\atrset{folds/CSFGM}{3}
\atrset{folds/GMWM}{1}
\atrset{wrap/max}{0.13}
\atrset{b1sens/B600/GM}{9}
\atrset{b1sens/B600/WM}{4}
\atrset{b1sens/others/max}{2}
\atrset{folds/countword}{eleven}
\atrset{folds/inCSFword}{three}
\atrset{folds/inWMword}{four}
\atrset{folds/CSFGMword}{three}
\atrset{folds/GMWMword}{one}
\atrset{range/CSF/p10}{0.14}
\atrset{range/CSF/p90}{0.43}
\atrset{range/GM/p10}{0.58}
\atrset{range/GM/p90}{0.87}
\atrset{range/WM/p10}{1.03}
\atrset{range/WM/p90}{1.34}
\atrset{prot/ses-1/TR}{5}
\atrset{prot/ses-1/ES}{7.26}
\atrset{prot/ses-1/matrix}{256\times240\times192}
\atrset{prot/ses-1/partitions}{144}
\atrset{prot/ses-1/beforeCentre}{48}
\atrset{prot/ses-2/TR}{6}
\atrset{prot/ses-2/ES}{8.3}
\atrset{prot/ses-2/matrix}{384\times360\times256}
\atrset{prot/ses-2/partitions}{192}
\atrset{prot/ses-2/beforeCentre}{64}
\atrset{eta/region/nlm/ctrl/1}{28}
\atrset{eta/region/nlm/ctrl/2}{30}
\atrset{eta/region/nlm/sys/1}{0}
\atrset{eta/region/nlm/sys/2}{8}
\atrset{eta/region/besteta/resid900}{-0.05}
\atrset{eta/region/besteta/sd900/1}{0.010}
\atrset{eta/region/besteta/sd900/2}{0.030}
\atrset{eta/region/besteta/sdctrl900}{0.005}
\atrset{eta/region/besteta/ratio900/1}{2}
\atrset{eta/region/besteta/ratio900/2}{6}
\atrset{eta/region/besteta/resid600}{-0.01}
\atrset{eta/region/besteta/sd600/1}{0.028}
\atrset{eta/region/besteta/sd600/2}{0.052}
\atrset{eta/region/besteta/sdctrl600}{0.010}
\atrset{eta/region/besteta/ratio600/1}{3}
\atrset{eta/region/besteta/ratio600/2}{5}
\atrset{eta/region/jointdeta/max}{0.02}
\atrset{eta/region/jointdeta/maxfossa}{0.02}
\atrset{eta/region/pv/pure900}{0.0174}
\atrset{eta/region/pv/mixed900}{0.0170}
\atrset{eta/region/pv/pure600}{0.0227}
\atrset{eta/region/pv/mixed600}{0.0230}
\atrset{eta/region/pv/ratio/1}{0.83}
\atrset{eta/region/pv/ratio/2}{1.01}
\atrset{eta/region/ofc/df/1}{44}
\atrset{eta/region/ofc/df/2}{94}
\atrset{eta/region/ofc/grad/1}{5.7}
\atrset{eta/region/ofc/grad/2}{9.2}
\atrset{eta/region/ofc/rhograd/1}{0.34}
\atrset{eta/region/ofc/rhograd/2}{0.60}
\atrset{eta/region/ofc/dfratio/1}{1.2}
\atrset{eta/region/ofc/dfratio/2}{3.1}
\atrset{eta/region/ofc/gradratio/1}{2.3}
\atrset{eta/region/ofc/gradratio/2}{4.5}
\atrset{eta/region/ctx/df/1}{24}
\atrset{eta/region/ctx/df/2}{36}
\atrset{eta/region/ctx/grad/1}{1.9}
\atrset{eta/region/ctx/grad/2}{2.6}
\atrset{eta/region/cereb/df/1}{7}
\atrset{eta/region/cereb/df/2}{20}
\atrset{eta/region/cereb/grad/1}{1.3}
\atrset{eta/region/cereb/grad/2}{1.8}
\atrset{eta/region/cereb/rhogradmax}{0.33}
\atrset{eta/region/ctrl/r2b1/1}{18}
\atrset{eta/region/ctrl/r2b1/2}{84}
\atrset{eta/region/fossa/rhoz/1}{-0.9}
\atrset{eta/region/fossa/rhoz/2}{-0.6}
\atrset{eta/region/fossa/r2b1/1}{72}
\atrset{eta/region/fossa/r2b1/2}{95}
\atrset{eta/region/fossa/r2eta/1}{9}
\atrset{eta/region/fossa/r2eta/2}{34}
\atrset{eta/region/ofc/r2b1/1}{60}
\atrset{eta/region/ofc/r2b1/2}{92}
\atrset{eta/region/ofc/r2eta/1}{26}
\atrset{eta/region/ofc/r2eta/2}{64}
\atrset{eta/region/hg/cereb/pg/1}{-0.30}
\atrset{eta/region/hg/cereb/pg/2}{0.11}
\atrset{eta/region/hg/cereb/pz/1}{-0.74}
\atrset{eta/region/hg/cereb/pz/2}{-0.53}
\atrset{eta/region/hg/fossa/pg/1}{-0.21}
\atrset{eta/region/hg/fossa/pg/2}{0.28}
\atrset{eta/region/hg/fossa/pz/1}{-0.65}
\atrset{eta/region/hg/fossa/pz/2}{-0.43}
\atrset{eta/region/hg/bs1/pg/1}{0.59}
\atrset{eta/region/hg/bs1/pg/2}{0.61}
\atrset{eta/region/hg/bs1/pgdb/1}{-0.10}
\atrset{eta/region/hg/bs1/pgdb/2}{0.10}
\atrset{eta/region/hg/bsother/pg/1}{-0.13}
\atrset{eta/region/hg/bsother/pg/2}{-0.01}
\atrset{eta/region/hg/bs/pz/1}{-0.94}
\atrset{eta/region/hg/bs/pz/2}{-0.66}
\atrset{eta/region/cereb/dBhigh/1}{1}
\atrset{eta/region/cereb/dBhigh/2}{9}
\atrset{eta/region/cereb/dBlow/1}{14}
\atrset{eta/region/cereb/dBlow/2}{21}
\atrset{eta/region/cereb/B1low/1}{0.84}
\atrset{eta/region/cereb/B1low/2}{0.89}
\atrset{eta/region/cereb/B1high/1}{0.97}
\atrset{eta/region/cereb/B1high/2}{1.01}
\atrset{eta/region/fossa/dev/A900}{$-5.4$/$-2.4$/$+3.4$}
\atrset{eta/region/fossa/dev/B900}{$-14.4$/$-11.0$/$-6.8$}
\atrset{eta/region/fossa/dev/C900}{$-21.9$/$-17.9$/$-15.9$}
\atrset{eta/region/fossa/dev/D900}{$+17.9$/$+14.5$/$+8.4$}
\atrset{eta/region/fossa/dev/E900}{$+24.9$/$+17.1$/$+10.6$}
\atrset{eta/region/fossa/dev/A600}{$-7.2$/$-8.5$/$-7.0$}
\atrset{eta/region/fossa/dev/B600}{$+31.9$/$+26.1$/$+23.6$}
\atrset{eta/region/fossa/dev/C600}{$-21.3$/$-17.2$/$-14.8$}
\atrset{range/pct1}{5}
\atrset{range/pct2}{10}
\atrset{range/pct3}{90}
\atrset{range/pct4}{95}
\atrset{range/lowerpct}{10th}
\atrset{range/upperpct}{90th}          %

\title{Lumping magnetisation transfer into the MP2RAGE inversion efficiency yields consistent \Rone{} across
protocols and resolutions}
\author{Torben Ellegaard Lund, Ryan Sangill and Mads Sloth Vinding\\[6pt]
\small Center of Functionally Integrative Neuroscience, Department of Clinical Medicine,\\
\small Aarhus University, Aarhus, Denmark}
\date{Preprint, \today. Companion manuscript: The arctan-ratio contrast: MP2RAGE \Rone{} mapping
without \Rone-nulling, arXiv:2612.24515 [physics.med-ph].}

\begin{document}
\makeatletter
\twocolumn[\begin{@twocolumnfalse}
\maketitle

\begin{abstract}
\noindent\textbf{Purpose:} MP2RAGE \Rone{} maps are free of proton-density, $T_2^*$ and receive-field inhomogeneity effects and,
with a suitable protocol, robust to inhomogeneity of the transmit field (\Bone). Yet the \Rone{} estimates differ between protocols even
after \Bone{} correction. A likely mechanism is magnetisation transfer (MT): the inversion pulse saturates rather than inverts
the macromolecular pool, which exchanges magnetisation with free water, so the effective inversion efficiency $\eta$ is
below its nominal value (0.96) and tissue-dependent. This biases each protocol according
to its $\eta$ sensitivity. We aimed to calibrate $\eta$ at \SI{3}{\tesla} from the agreement between MP2RAGE protocols alone, without an additional reference
measurement, so that \Rone{} estimates are consistent across MP2RAGE protocols.

\noindent\textbf{Methods:} Three volunteers were scanned at \SI{3}{\tesla} with Sa2RAGE \Bone{} mapping and five \SI{0.9}{\milli\metre}
and three \SI{0.6}{\milli\metre} MP2RAGE protocols, differing \atr{eta/deta/ratio/WM}-fold in $\eta$ sensitivity. The effective $\eta$ was
calibrated as a linear function of \Rone{} on the \SI{0.9}{\milli\metre} protocols and tested on the \SI{0.6}{\milli\metre} protocols.

\noindent\textbf{Results:} After \Bone{} correction with $\eta = 0.96$, the cross-protocol standard deviation (SD) of the white-matter (WM)
and grey-matter (GM) medians was \atr{eta/sd/ses1_0p9/WM/MB/min}--\atr{eta/sd/ses1_0p9/WM/MB/max} and
\atr{eta/sd/ses1_0p9/GM/MB/min}--\SI{\atr{eta/sd/ses1_0p9/GM/MB/max}}{\per\second}, and no single $\eta$ fitted both. The effective $\eta$ was
independent of \Bone{} and inversion-pulse amplitude but decreased linearly with \Rone{},
$\eta(\Rone) = \atr{eta/line/a} - \SI{\atr{eta/line/negb}}{\second}\,\Rone$; with this line in the look-up, the WM and GM SDs fell to \atr{eta/sd/ses1_0p9/WM/ME/min}--\atr{eta/sd/ses1_0p9/WM/ME/max} and
\atr{eta/sd/ses1_0p9/GM/ME/min}--\SI{\atr{eta/sd/ses1_0p9/GM/ME/max}}{\per\second}, and the line predicted left-out protocols and subjects and
transferred to \SI{0.6}{\milli\metre} without refitting.

\noindent\textbf{Conclusion:} Modelling the presumed MT effect as a linear effective $\eta(\Rone)$ makes MP2RAGE \Rone{}
estimates consistent across protocols, at no extra scan time.
\end{abstract}

\noindent\textbf{Keywords:} MP2RAGE, \Rone{} mapping, inversion efficiency, magnetisation transfer, \Bone{}
correction, quantitative MRI
\bigskip
\end{@twocolumnfalse}]
\makeatother

\section{Introduction}

The longitudinal relaxation rate \Rone{} of brain tissue reflects its macromolecular, largely myelin, content and, to a
lesser extent, its iron content~\cite{stuber2014,callaghan2015}. \Rone{} maps are therefore used as an in vivo index of
myeloarchitecture, to delineate cortical areas~\cite{lutti2014,sereno2013,turner2019} and to follow development, ageing
and disease~\cite{yeatman2014,natu2019,callaghan2014,kober2012}.
These uses require \Rone{} that is accurate in absolute terms, not only in contrast, so that maps from different
protocols, sites and studies can be compared.

MP2RAGE~\cite{marques2010} is widely used for \Rone{} (or $T_1$) mapping of the brain. \Rone{} is looked up from a
combination of two inversion images in which proton density, $T_2^*$ decay and the receive field cancel. With a
suitable protocol, \Rone{} is also robust to \Bone{} inhomogeneity (\Bone{}-robust): it changes little when the relative
transmit field \Bone{} (actual/nominal flip angle, 1 when nominal) deviates from 1. Protocols whose \Rone{} changes more
are called non-robust below. For these, the effect of \Bone{} is usually corrected with a
separate \Bone{} map~\cite{marques2013}. Yet, as we show here, the \Rone{} estimates differ substantially between protocols, even
after \Bone{} correction. The look-up rests on a signal model that assumes a single, mono-exponentially relaxing water
pool and a fixed inversion efficiency $\eta$, \atr{lit/vendorEta} for the vendor's adiabatic pulse~\cite{mp2ragescripts}. In tissue,
however, the water protons exchange magnetisation with macromolecular protons (magnetisation transfer, MT), which an
inversion pulse saturates rather than inverts, so that inversion recovery in brain tissue is not
mono-exponential~\cite{vangelderen2016,rioux2016}; Rioux et al.~\cite{rioux2016} concluded that MP2RAGE, unlike
inversion recovery with suitable inversion times, cannot recover the long $T_1$ component of white matter (WM) in its current
implementation. A look-up that ignores this exchange can mimic its effect only with a lower inversion efficiency,
increasingly so with macromolecular content. This tissue-dependent effective $\eta$ has been observed directly. In vivo at
\SI{\atr{lit/reynolds2023/field}}{\tesla}, the long component of inversion recovery in WM after an adiabatic pulse corresponds to an effective $\eta$ of
\atr{lit/reynolds2023/eta}~\cite{reynolds2023}. At \SI{\atr{lit/olsson2025/field}}{\tesla}, Olsson et al.~\cite{olsson2025} mapped this apparent inversion efficiency with a
phase-sensitive sequence of four readout trains, found it lower in WM than in grey matter (GM; about \atr{lit/olsson2025/finv/WM} against
\atr{lit/olsson2025/finv/GM}) and linear in \Rone{}, and with this calibration in the look-up reduced the underestimation of $T_1$ in frontal WM from
about \atr{lit/olsson2025/wmBias/fixed}\,\% to \atr{lit/olsson2025/wmBias/model}\,\% relative to their reference. More generally, mono-exponential $T_1$ of WM at
\SI{3}{\tesla} ranges from \SIrange{\atr{lit/asslander2025/wmT1/1}}{\atr{lit/asslander2025/wmT1/2}}{\second} in the literature, and MT accounts for most of this spread,
with MP2RAGE among the largest deviations~\cite{asslander2025}. Protocols that differ in their sensitivity to $\eta$ should therefore disagree.

We sought a model that returns consistent \Rone{} estimates from every protocol and used the agreement between protocols
as the test: because protocols weight \Bone{} and $\eta$ differently, a wrong value of either shows up as disagreement. This test has been hard to carry out with MP2RAGE,
because a protocol is only usable if the fold of its unified image (UNI) lies outside the tissue range, which
restricts the protocols to a narrow family with similar sensitivities. The fold-free arctan-ratio (ATR) contrast of a companion
paper~\cite{companion} lifts this restriction, so protocols can be chosen for their \emph{differences} in sensitivity to $\eta$.

We calibrated $\eta$ with five \SI{0.9}{\milli\metre} protocols with a \atr{eta/deta/ratio/WM}-fold range of $\eta$ sensitivity in WM and
tested it on three \SI{0.6}{\milli\metre} protocols. No single value made the protocols agree in GM and
WM. We show that, at \SI{3}{\tesla}, the tissue-dependent effective inversion efficiency can be calibrated from the MP2RAGE protocols
themselves, without a reference sequence: it is independent of \Bone{} and of the
inversion-pulse amplitude, and linear in \Rone{} in the same way in all subjects, so that one calibration of
$\eta(\Rone)$ transfers between protocols, subjects and resolutions. Like Olsson et al.~\cite{olsson2025}, we attribute this tissue dependence to MT: saturation of the
macromolecular pool by the inversion pulse~\cite{vangelderen2016,rioux2016}, absorbed into one effective
parameter, and show that the effective $\eta$ is quantitatively consistent with published biexponential inversion
recovery~\cite{rioux2016,reynolds2023} and macromolecular proton fractions~\cite{yarnykh2016} in WM and GM. In effect, it lets MP2RAGE estimate the long component $R_{1,\mathrm{L}} =
1/T_{1,\mathrm{L}}$ of the biexponential recovery, free from the short component. Combined with ATR and a \Bone{}-robust protocol, it gives \Rone{} consistent across MP2RAGE protocols
even where the \Bone{} map is unreliable.

\section{Theory}

\subsection{Magnetisation transfer and the effective inversion efficiency}
In the MP2RAGE signal model~\cite{marques2010}, the longitudinal magnetisation directly after the inversion pulse is
$-\eta M_0$. In tissue, the water protons exchange magnetisation with a pool of macromolecular protons (magnetisation
transfer) whose $T_2$ is about \SI{10}{\micro\second} in vivo at \SI{3}{\tesla}~\cite{yarnykh2012}. An adiabatic inversion pulse of several milliseconds
inverts the free pool but, because of its broad line, saturates rather than inverts the bound pool (by about \atr{lit/vangelderen2016/satMP}\,\% in WM at \SI{3}{\tesla}~\cite{vangelderen2016}).
Exchange equalises the two pools within about \SIrange{\atr{lit/fastT1/1}}{\atr{lit/fastT1/2}}{\milli\second}~\cite{rioux2016,vangelderen2016,reynolds2023}, and the apparent $T_1$ is within 5\,\% of its final value after \SIrange{\atr{lit/vangelderen2016/minTI/1}}{\atr{lit/vangelderen2016/minTI/2}}{\milli\second}~\cite{vangelderen2016}. Even at our shortest \TI[1] (\SI{\atr{eta/kspace/TI1}}{\milli\second}), this is \atr{eta/kspace/nexcLate} excitations before the centre of k-space, so a single-pool model sees a reduced inversion. The earlier excitations encode partitions beyond \atr{eta/kspace/kfrac}\,\% of $k_\mathrm{max}$ (partial Fourier) and shape the point-spread function, not the contrast. If the free pool is inverted with efficiency $\eta_0$, the bound pool, with fraction $f$, is left with a
normalised longitudinal magnetisation $s$ ($s = 0$: saturated, $s = -1$: inverted), and the pools mix completely,
\begin{equation}\label{eq:etaeff}
  \eta = \eta_0 - f\,(\eta_0 + s).
\end{equation}
We therefore call $\eta$, the parameter of the signal model, the \emph{effective} inversion efficiency: it includes
the MT effect, whereas $\eta_0$ is the inversion efficiency of the free water. $\eta$ is expected to fall in proportion
to the macromolecular content. Because \Rone{} in brain tissue is
close to linear in macromolecular content~\cite{callaghan2015}, we use the first-order approximation
\begin{equation}\label{eq:etalin}
  \eta(\Rone) = a + b\,\Rone ,
\end{equation}
which should reach $\eta_0$ at the \Rone{} of macromolecule-free water (tested in Results). The two equations relate as follows: MT enters
through $f(\eta_0 + s)$ in \cref{eq:etaeff}, and \cref{eq:etalin} replaces the unknown $f$ by \Rone{}, which depends
on the same macromolecular content. $\eta(\Rone)$ is therefore an empirical model of the MT effect on the inversion,
calibrated on the data, not a measurement of MT; \cref{eq:etaeff} is used only for interpretation.

\subsection{Why protocols disagree}
With the look-up sensitivities $s_\eta = \partial\Rone/\partial\eta$ and $s_B = \partial\Rone/\partial\Bone$ at fixed
ATR, and $\eta = \eta(\Rone)$ of slope $b$, an error $\delta\eta$ of the line and a relative error $\delta B$ of the
\Bone{} map shift the self-consistent \Rone{} of protocol $p$ to first order by
\begin{equation}\label{eq:errmodel}
  \Delta R_{1,p} = \frac{s_{\eta,p}\,\delta\eta + s_{B,p}\,\Bone\,\delta B}{1 - b\,s_{\eta,p}} .
\end{equation}
Protocols thus disagree in proportion to the spread of their sensitivities, and because $s_\eta$ and $s_B$ have
different patterns across protocols, an $\eta$ error and a \Bone{} error can be told apart when the protocols span a
wide range of sensitivities.

\section{Methods}

\subsection{Subjects and acquisition}
Three healthy male volunteers, the authors, aged 45, 54 and 60 years, were scanned at \SI{3}{\tesla} (Magnetom Prisma Fit, Siemens Healthineers, Erlangen, Germany) with a
\atr{eta/acq/channels}-channel head coil in two sessions on separate days: a \SI{0.9}{\milli\metre} session with five
MP2RAGE protocols and a repeat of one with a higher inversion-pulse amplitude, and a \SI{0.6}{\milli\metre} session
with three protocols and a repeat of one \SI{0.9}{\milli\metre} protocol. Each session included a Sa2RAGE \Bone{}
map~\cite{eggenschwiler2012} (two, \SI{75}{\minute} apart, in the \SI{0.6}{\milli\metre} session). MP2RAGE was
acquired as a sagittal 3D slab with non-selective excitation, an adiabatic inversion pulse, GRAPPA~\cite{griswold2002}
and partial Fourier, with 3D fat navigators (\SI{\atr{eta/acq/fatnav}}{\milli\metre})~\cite{gallichan2016} for
retrospective motion correction (\cref{tab:protocols}).

\begin{table*}[t]
\centering
\caption{Protocols and acquisition parameters (BIDS sidecars). MP2RAGE: sagittal 3D slab, non-selective excitation,
adiabatic inversion, partition direction left--right; matrix $\atr{eta/acq/matrix/900}$ (\SI{0.9}{\milli\metre}) and
$\atr{eta/acq/matrix/600}$ (\SI{0.6}{\milli\metre}), field of view $\atr{eta/acq/fov/900}$ and
$\atr{eta/acq/fov/600}$\,\si{\milli\metre}; GRAPPA \atr{eta/acq/grappa} (phase), partial Fourier \atr{eta/acq/pf}
(partition); motion correction with 3D fat navigators (\SI{\atr{eta/acq/fatnav}}{\milli\metre}).
\TR: repetition time. \TI[1]/\TI[2]: inversion times. $\alpha_1/\alpha_2$: readout flip angles;
$\alpha_1^2+\alpha_2^2$ is proportional to the RF energy of the readout. $N_\mathrm{exc}$: excitations per readout
train. \TES/\TE: echo spacing and echo time. BW: bandwidth, from the readout dwell time with twofold oversampling.
\TACQ: acquisition duration.
$\partial\Rone/\partial\eta$: change of the GM and WM medians per unit change of a constant $\eta$ (subject 2,
measured \Bone{}, $\eta$ 0.70--1.00; \cref{fig:sweep}).
$^a$As \prot{C}{900} with the inversion pulse at nominal amplitude. $^b$Repeat in the \SI{0.6}{\milli\metre}
session. $^c$\Bone{} map, matrix $\atr{eta/acq/matrix/sa2rage}$, saturation preparation (\TI[1]/\TI[2]: saturation delays);
one per session (two in the \SI{0.6}{\milli\metre} session). Abbreviations: BIDS, Brain Imaging Data Structure; GM, grey
matter; GRAPPA, generalised autocalibrating partially parallel acquisitions; RF, radiofrequency; WM, white matter.}
\label{tab:protocols}
\small
\setlength{\tabcolsep}{3pt}
\begin{tabular}{lcccccccccc}
\toprule
Protocol & Voxel & \TR & \TI[1]/\TI[2] & $\alpha_1/\alpha_2$ & $\alpha_1^2+\alpha_2^2$ & $N_\mathrm{exc}$ & \TES/\TE & BW &
\TACQ & $\partial\Rone/\partial\eta_{\,\mathrm{GM/WM}}$ \\
 & [\si{\milli\metre}] & [\si{\second}] & [\si{\milli\second}] & [$^\circ$] & [deg$^2$] & & [\si{\milli\second}] &
[\si{\hertz}/px] & [min:s] & [\si{\per\second}] \\
\midrule
\prot{A}{900} & 0.9 & 5 & 1080/2470 & 4/2 & 20 & 144 & 7.26/2.42 & 179 & 11:20 & 0.629/0.625 \\
\prot{B}{900} & 0.9 & 5 & 500/1900 & 3/5 & 34 & 144 & 7.26/2.42 & 179 & 11:20 & 0.855/1.091 \\
\prot{C}{900} & 0.9 & 5 & 370/1650 & 4/7 & 65 & 144 & 7.26/2.42 & 179 & 11:20 & 0.897/1.254 \\
\prot{D}{900} & 0.9 & 5 & 565/2400 & 8/4 & 80 & 144 & 7.26/2.42 & 179 & 11:20 & 0.866/0.949 \\
\prot{E}{900} & 0.9 & 5 & 370/3000 & 6/8 & 100 & 144 & 7.26/2.42 & 179 & 11:20 & 1.492/1.525 \\
\prot{C}{900} Normal$^a$ & 0.9 & 5 & 370/1650 & 4/7 & 65 & 144 & 7.26/2.42 & 179 & 11:20 & 0.896/1.255 \\
\prot{C}{900} repeat$^b$ & 0.9 & 5 & 370/1650 & 4/7 & 65 & 144 & 7.26/2.42 & 179 & 11:20 & 0.894/1.254 \\
\midrule
\prot{A}{600} & 0.6 & 6 & 1100/4450 & 6/3 & 45 & 192 & 8.30/2.69 & 181 & 20:05 & 0.534/0.490 \\
\prot{B}{600} & 0.6 & 6 & 552/4450 & 6/4 & 52 & 192 & 8.30/2.69 & 181 & 20:05 & 0.947/0.925 \\
\prot{C}{600} & 0.6 & 6 & 552/2190 & 3/5 & 34 & 192 & 8.30/2.69 & 181 & 20:05 & 0.792/1.001 \\
\midrule
Sa2RAGE$^c$ & 3.6 & 2.4 & 55/1880 & 4/11 & --- & 36 & 2.18/0.74 & 814 & 1:53 & --- \\
\bottomrule
\end{tabular}
\end{table*}

\begin{figure*}[t]
\centering
\includegraphics[width=\textwidth]{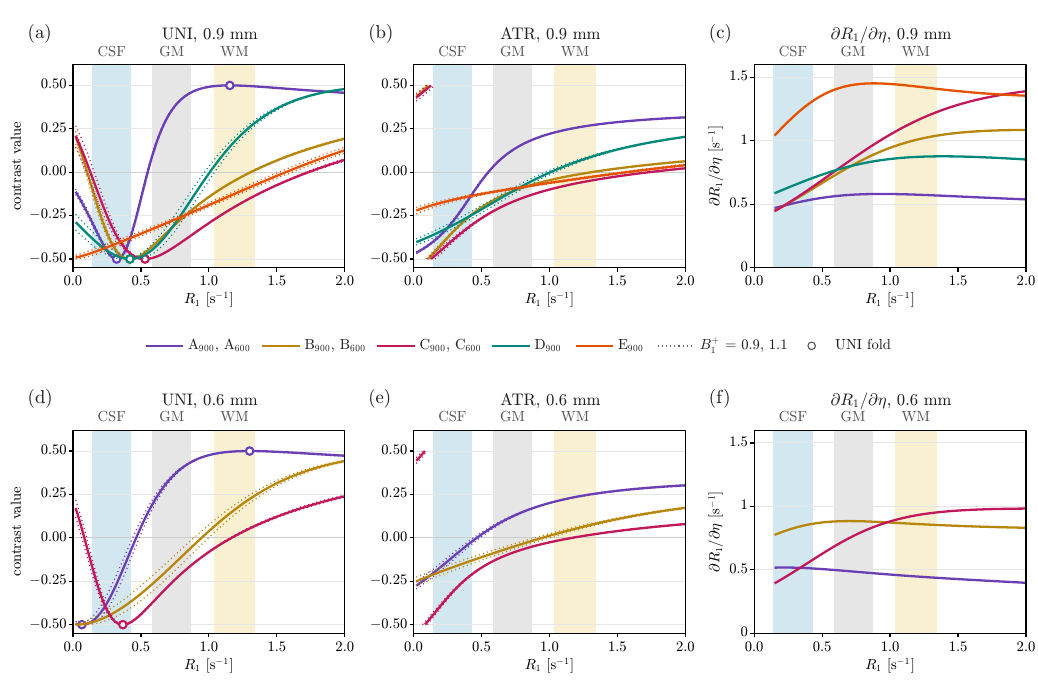}
\caption{The protocols and their sensitivity to the effective inversion efficiency. \textbf{(a, d)} UNI and \textbf{(b, e)} ATR transfer curves of
the five \SI{0.9}{\milli\metre} and three \SI{0.6}{\milli\metre} protocols ($\eta = 0.96$; solid \Bone{} = 1, dotted
\Bone{} = 0.9 and 1.1; circles: UNI folds). Several UNI curves fold inside the tissue range, so these protocols can
only be looked up with ATR, which is monotonic over the tissue range for all of them. \textbf{(c, f)} Sensitivity of the ATR
look-up to the assumed effective inversion efficiency, $\partial\Rone/\partial\eta$, against the true \Rone{} (\Bone{} = 1).
The protocols differ up to \atr{eta/deta/ratio/WM}-fold in WM, which is what allows $\eta$ to be determined from their
disagreement. Shaded: \Rone{} ranges of CSF, GM and WM in this study. Abbreviations: ATR, arctan-ratio; CSF,
cerebrospinal fluid; GM, grey matter; UNI, unified image; WM, white matter.}
\label{fig:protocols}
\end{figure*}

\runin{Protocols.} Protocols are named by a letter and, as a subscript, the nominal resolution in
\si{\micro\metre}: \prot{A}{900}--\prot{E}{900} at \SI{0.9}{\milli\metre} and \prot{A}{600}--\prot{C}{600} at
\SI{0.6}{\milli\metre} (\cref{fig:protocols}). The UNI curves of several protocols fold inside the tissue range
(\cref{fig:protocols}a, d), so these can be evaluated only with ATR (\cref{fig:protocols}b, e). The
\SI{0.9}{\milli\metre} protocols were chosen to differ in their sensitivity to $\eta$ (\cref{fig:protocols}c).
\prot{A}{900}, \prot{B}{900} and \prot{C}{900}, and the \SI{0.6}{\milli\metre} protocols, are those of the companion
paper~\cite{companion}. \prot{D}{900} and \prot{E}{900} were added for this study, with high readout flip angles and,
for \prot{E}{900}, a short \TI[1] and high sensitivity to $\eta$ in all tissues.

\runin{Inversion pulse.} All protocols used the RF pulse type ``Fast'' (a vendor protocol parameter), in which the amplitude of the
adiabatic inversion pulse is limited to about three quarters of its nominal value. \prot{C}{900} was repeated with the ``Normal'' setting
(\prot{C}{900} Normal), in which the inversion pulse is played at its nominal amplitude.

\runin{Excitation.} Non-selective excitation was used because, in an earlier session with slab-selective excitation
(the protocol default), the slab profile lowered the effective flip angle towards the slab edges by up to
\atr{eta/slab/edgeloss/range}\,\%, an error the \Bone{} map does not capture (Supporting Information
Fig.~\ref{fig:slab}).

\subsection{Reconstruction and \texorpdfstring{\Rone{}}{R1} estimation}\label{sec:r1}
Raw data were reconstructed with the retroMoCoBox~\cite{gallichan2016} (GRAPPA, zero-filled partial Fourier, motion
correction) into the complex inversion images $I_1$ and $I_2$, with a complex coil combination with the same weights for
$I_1$ and $I_2$ (computed from a low-resolution $I_2$), so that their relative phase is preserved; the Sa2RAGE data
likewise. \Rone{} was estimated with ATR~\cite{companion},
\begin{equation}
  \mathrm{ATR} = \frac{1}{2\pi}\operatorname{atan2}\!\big(2\,\mathrm{Re}(I_1^{*} I_2),\, |I_2|^2-|I_1|^2\big),
\end{equation}
by a 1D look-up on the monotonic segment of the ATR transfer curve that covers the tissue range, computed with the closed-form signal model~\cite{marques2010} from
the raw-data header.

\Bone{} was mapped with Sa2RAGE~\cite{eggenschwiler2012}, acquired, as in our earlier work~\cite{ruijters2025}, with the
vendor's MP2RAGE sequence with saturation instead of inversion as the magnetisation preparation, so that two
gradient-echo readouts follow a non-selective saturation pulse (parameters in \cref{tab:protocols}). Because this
sequence computes the UNI combination rather than the ratio of the two images used originally~\cite{eggenschwiler2012},
\Bone{} was obtained from UNI: $\mathrm{Re}(I_1^*I_2)/(|I_1|^2+|I_2|^2)$ of the complex images was matched to a curve
from the closed-form signal model with saturation instead of inversion (longitudinal magnetisation $M_0\cos(\Bone\pi/2)$
after the pulse) and flip angles scaled by \Bone{}, on its monotonic part around \Bone{} = 1; the curve depends little
on $T_1$, which was set to \SI{1}{\second}. 
The map was
rigidly coregistered to each series (normalised mutual information between the second-inversion magnitudes), resampled
trilinearly, and the excitation flip angles of the look-up tables were scaled by the local \Bone{}.

We compared \Rone{}-mapping models named by their treatment of the transmit field, \Bnom{} (\Bone{} = 1) or
\Bcorr{} (Sa2RAGE map), and of the effective inversion efficiency: \etaN{96} ($\eta = 0.96$), \etaN{84} (the single
constant that fits GM and WM best together), \etaT{} (one $\eta$ per tissue) or \etaR{}
(\cref{eq:etalin}). Three models recur: the default model \model{\Bnom}{\etaN{96}}, as used for most MP2RAGE \Rone{}
maps; the \model{\Bcorr}{\etaN{96}} model, with the usual \Bone{} correction; and the full model \model{\Bcorr}{\etaR},
with both corrections. With \etaR{}, \Rone{} was computed on an $\eta$ grid (0.70--1.00, step 0.025) and the solution
was the crossing of $\Rone(\eta)$ with $\eta(\Rone)$, which is unique because the first increases and the second
decreases.

\subsection{Segmentation and summary measures}
Each series was segmented with SPM25 (25.01.02)~\cite{ashburner2005} on its own ATR \Rone{} map of the
\model{\Bcorr}{\etaN{96}} model, as in the companion paper~\cite{companion}. The segmentation gives per voxel the posterior probabilities $c_1$, $c_2$ and $c_3$ of GM, WM and cerebrospinal fluid (CSF). The brain mask was $c_1 + c_2 + c_3 > 0.5$, and the tissues were $c_i > 0.9$; for calibrating $\eta$, CSF was $c_3 > 0.95$ with \Rone{} below \SI{0.4}{\per\second}. Agreement was measured as the
standard deviation (SD) across the protocols of a session of the tissue medians. The \Rone{} ranges of CSF, GM and WM
shaded in the figures are those of the companion paper (\atr{range/lowerpct} to \atr{range/upperpct} percentile of
the \model{\Bnom}{\etaN{96}} ATR \Rone{}); with the full model, the WM median lies near the lower end of the WM range.

\subsection{Determination and validation of \texorpdfstring{$\eta$}{eta}}
\runin{Tissue $\eta$.} For each subject and each of CSF, GM and WM, the five ``Fast''-pulse \SI{0.9}{\milli\metre} protocols were looked
up with \Bcorr{} and a common constant $\eta$ on a grid of 0.70--1.00 (step 0.025), in a random sample of that
tissue's voxels. The tissue's effective inversion efficiency,
\etaT{}, was the $\eta$ at which the protocols agreed best: the minimum of the variance of their medians, interpolated
to steps of 0.001. This gives nine anchors, one per tissue (CSF, GM, WM) and subject, each with the tissue median
\Rone{} obtained at that $\eta$. The same was done per \Bone{} bin, and the whole brain was also looked up for a sweep of constant $\eta$ values (\cref{fig:sweep}; details in Supporting Information).

\runin{Linear $\eta(\Rone)$.} \Cref{eq:etalin} was fitted by least squares to the anchors ($\eta$ against \Rone{}). To
keep the maps of a subject independent of that subject's anchors, the \SI{0.9}{\milli\metre} \etaR{} maps of each
subject used the line fitted to the six anchors of the other two subjects. The line fitted to all nine anchors
(\cref{eq:etaline}) was used for the \SI{0.6}{\milli\metre} session and is the calibration we report.

\runin{Validation.} Three tests used data that the fit had not seen. (i) Leave one protocol out: \etaT{} was determined from four of the five
\SI{0.9}{\milli\metre} protocols and used to predict the tissue medians of the fifth. (ii) Leave one subject out: the
\SI{0.9}{\milli\metre} maps of each subject used only the anchors of the other two subjects, as above. (iii) Transfer:
the \SI{0.6}{\milli\metre} session, acquired on another day with other protocols, was looked up with the line of all
nine \SI{0.9}{\milli\metre} anchors, not refitted. To test $\eta(\Rone)$ on independent samples, the Neuromorphometrics atlas (SPM25) was warped into the reference
series of each session with the inverse of the nonlinear deformation from its SPM segmentation, and from there into
every other series by rigid registration, so that all protocols were sampled in the same regions; restricted to
parenchyma, the regional $\eta$ that minimised the cross-protocol SD of the regional medians was compared with the
line. As an independent check, the tissue proton density was fitted from the signal magnitude, which
the look-up does not use, separately for each protocol (Supporting Information); a correct model gives the same proton
density in every protocol. 

\runin{Maps.} The \Rone{} maps of all protocols were computed under the five models \model{\Bnom}{\etaN{96}}, \model{\Bcorr}{\etaN{96}}, \model{\Bcorr}{\etaN{84}},
\model{\Bnom}{\etaR} and \model{\Bcorr}{\etaR}, rigidly registered
to a reference series (\prot{C}{900}, \prot{C}{600}), sampled at the equi-volume mid-GM depth of the cortical surface from a
CAT12 segmentation~\cite{gaser2024} of the reference map of the full model \model{\Bcorr}{\etaR}, resampled to the FreeSurfer average surface and smoothed with \SI{6}{\milli\metre}, as
in~\cite{ruijters2025}; the trend with the mid-GM curvature (linear and quadratic) was removed. In the volume, each map
was smoothed with \SI{6}{\milli\metre} within the brain, so that the SD over protocols reflects bias rather than noise.

\section{Results}

\subsection{Cross-protocol disagreement and its tissue dependence}
\begin{figure*}[t]
\centering
\includegraphics[width=\textwidth]{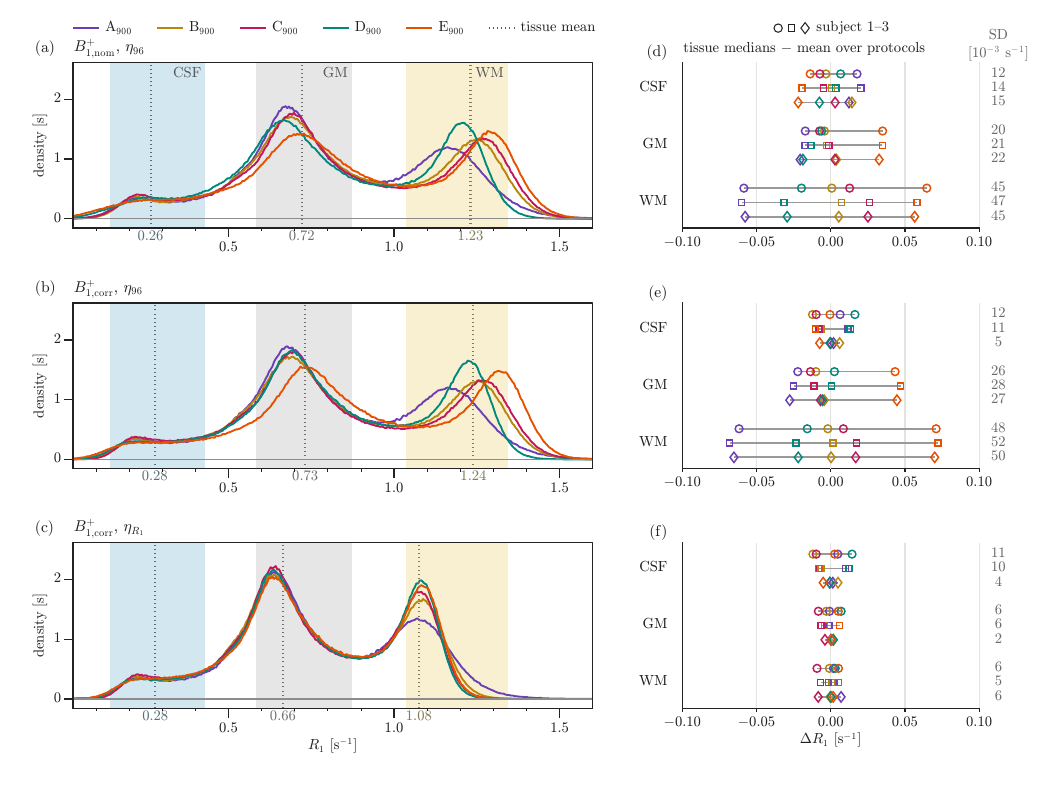}
\caption{Cross-protocol agreement at \SI{0.9}{\milli\metre}. \textbf{(a--c)} ATR \Rone{} histograms of the brain of subject 2
for the five protocols under three models: \textbf{(a)} \model{\Bnom}{\etaN{96}}; \textbf{(b)} \model{\Bcorr}{\etaN{96}};
\textbf{(c)} \model{\Bcorr}{\etaR}, with the line fitted on the other two subjects. \textbf{(d--f)} CSF, GM and WM medians of each
protocol (colour) relative to the mean over protocols, for each subject (symbols; one row per subject); right column:
cross-protocol SD in $10^{-3}$\,\si{\per\second}. \Bone{} correction alone does not reduce the spread; $\eta(\Rone)$ does. The broader WM peak of \prot{A}{900} in \textbf{(c)} is
noise: its low readout flip angles give \atr{eta/noise/A900/range} times the WM noise of \prot{D}{900}. Noise also lowers the WM median
slightly (Discussion). Histograms (probability density per unit \Rone{}, in \si{\second}) shown from \SI{0.03}{\per\second}; shaded: \Rone{} ranges of CSF, GM and WM, as in \cref{fig:protocols}; dotted (tissue mean): mean over the protocols of the subject's CSF, GM and WM medians under each model, value given below the axis. Abbreviations: ATR, arctan-ratio; CSF, cerebrospinal fluid; GM, grey matter; SD, standard deviation; WM, white matter.}
\label{fig:crossprot900}
\end{figure*}

With the default model, \model{\Bnom}{\etaN{96}}, the \SI{0.9}{\milli\metre} protocols disagreed systematically
(\cref{fig:crossprot900}a,d): the WM medians of the lowest (\prot{A}{900}) and highest
(\prot{E}{900}) protocol differed by \atr{eta/span/WM/M0/min}--\SI{\atr{eta/span/WM/M0/max}}{\per\second} in the three subjects (cross-protocol SD \atr{eta/sd/ses1_0p9/WM/M0/min}--\SI{\atr{eta/sd/ses1_0p9/WM/M0/max}}{\per\second} in WM,
\atr{eta/sd/ses1_0p9/GM/M0/min}--\SI{\atr{eta/sd/ses1_0p9/GM/M0/max}}{\per\second} in GM). \Bone{} correction did not reduce the spread (WM
\atr{eta/sd/ses1_0p9/WM/MB/range}, GM \atr{eta/sd/ses1_0p9/GM/MB/min}--\SI{\atr{eta/sd/ses1_0p9/GM/MB/max}}{\per\second}; \cref{fig:crossprot900}b,e). With the \model{\Bcorr}{\etaT} model the SD fell to
\atr{eta/sd/ses1_0p9/WM/MT/range} (WM) and \atr{eta/sd/ses1_0p9/GM/MT/min}--\SI{\atr{eta/sd/ses1_0p9/GM/MT/max}}{\per\second} (GM), and with the full model \model{\Bcorr}{\etaR} to \atr{eta/sd/ses1_0p9/WM/ME/range} and
\atr{eta/sd/ses1_0p9/GM/ME/range}, a reduction in WM by a factor of \atr{eta/fold/MB_ME/WM/range} relative to \model{\Bcorr}{\etaN{96}} (\cref{fig:crossprot900}c,f; Supporting
Information Tables~\ref{tab:mediansME} and~\ref{tab:sd}). These maps used, for each subject, the line fitted on the other two
subjects, so the reduction is not a fit to the data it is evaluated on. A fixed mask per subject gave nearly the same SDs (Supporting Information).

The tissue $\eta$ (\etaT{}) was almost identical across subjects: CSF \atr{eta/tissue/CSF/s1}, \atr{eta/tissue/CSF/s2} and
\atr{eta/tissue/CSF/s3}; GM \atr{eta/tissue/GM/s1}, \atr{eta/tissue/GM/s2} and \atr{eta/tissue/GM/s3}; WM \atr{eta/tissue/WM/s1},
\atr{eta/tissue/WM/s2} and \atr{eta/tissue/WM/s3} (subjects 1--3). The CSF value was the least certain:
only \prot{E}{900} is strongly sensitive to $\eta$ in CSF (\cref{fig:protocols}c), so the CSF value rests mainly on this
one protocol; determined without it, the CSF $\eta$ of subject 1 was \atr{eta/loo/s1/E900/CSF/eta}.

\begin{figure*}[t]
\centering
\includegraphics[width=\textwidth]{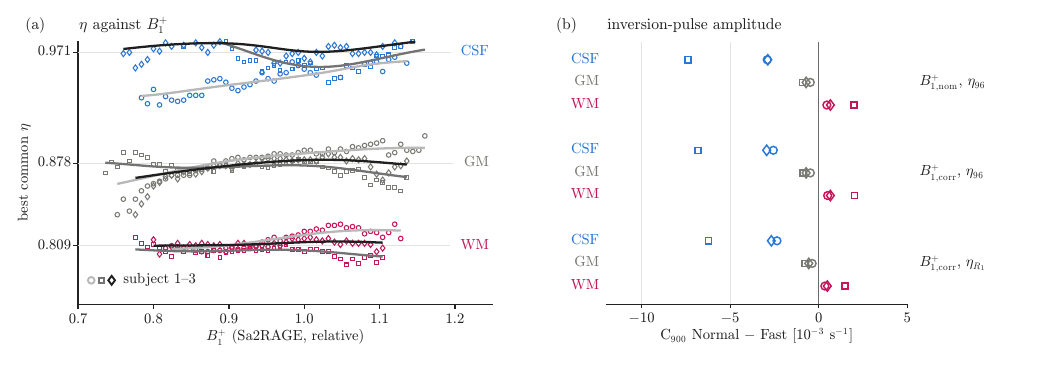}
\caption{The effective inversion efficiency does not depend on the transmit field or the pulse amplitude. \textbf{(a)}
Common $\eta$ of the five \SI{0.9}{\milli\metre} protocols determined separately in each \Bone{} bin (width 0.008;
bins with at least 2000 voxels in every protocol), smoothed over \Bone{} with a Gaussian (SD 0.05) weighted by the
voxel count of each bin, for CSF, GM and WM in each subject (grey shades); the curves are interrupted where no bin
lies within 0.05. Ordinate ticks: the voxel-weighted median of the bin $\eta$ of each tissue. \textbf{(b)} Difference between
\prot{C}{900} with the nominal (``Normal'') inversion pulse and with the amplitude-limited (``Fast'') pulse, for
CSF, GM and WM medians under \model{\Bnom}{\etaN{96}}, \model{\Bcorr}{\etaN{96}} and \model{\Bcorr}{\etaR}
(symbols: subjects). Abbreviations: CSF, cerebrospinal fluid; GM, grey matter; SD, standard deviation; WM, white matter.}
\label{fig:b1pulse}
\end{figure*}

Determined per \Bone{} bin, $\eta$ was flat in WM (\atr{eta/vsb1/WM/eta/range} for \Bone{} \atr{eta/vsb1/WM/b1/range}) and in GM
(\atr{eta/vsb1/GM/eta/range} for \Bone{} \atr{eta/vsb1/GM/b1/range}; \cref{fig:b1pulse}a). With the inversion pulse at nominal amplitude,
\prot{C}{900} Normal differed from \prot{C}{900} Fast by $\atr{eta/pulse/diff/min}$ to $\SI{\atr{eta/pulse/diff/max}}{\per\second}$ in GM and WM
(\cref{fig:b1pulse}b). The reduction of $\eta$ in tissue is therefore not an incomplete inversion of the free water.

\begin{figure*}[t]
\centering
\includegraphics[width=\textwidth]{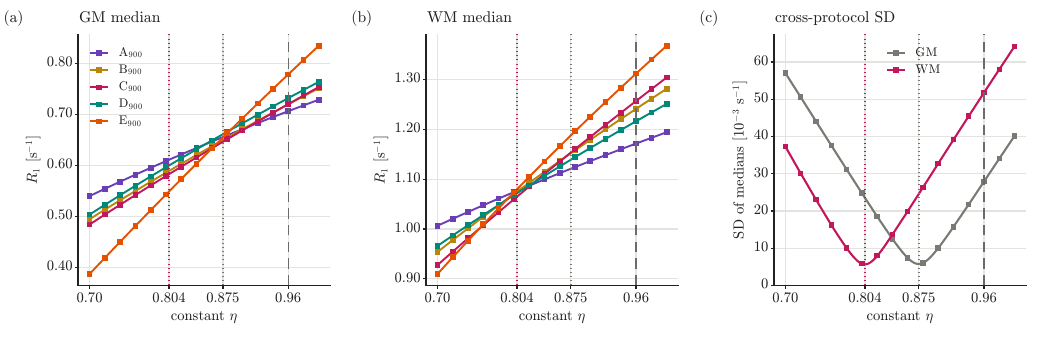}
\caption{Constant-$\eta$ sweep, subject 2, measured \Bone{}. \textbf{(a)} GM and \textbf{(b)} WM medians of the five protocols as a
function of one $\eta$ applied to the whole brain; the slopes are the sensitivities $\partial\Rone/\partial\eta$. The
protocols agree where the lines cross, at a different $\eta$ in GM and WM. \textbf{(c)} Cross-protocol SD of the medians.
Around each minimum, the curve is a parabola fitted to SD$^2$ over the minimum of the grid and two
points on each side (SD$^2$ is quadratic in $\eta$ because the medians are linear in $\eta$); dotted lines and abscissa ticks:
its minimum, the $\eta$ of minimal SD in GM and WM. Dashed:
$\eta = 0.96$; the slopes (\cref{tab:protocols}) are fitted over the whole sweep. Abbreviations: GM, grey matter; SD,
standard deviation; WM, white matter.}
\label{fig:sweep}
\end{figure*}

No constant $\eta$ fitted GM and WM together (\cref{fig:sweep}): in subject 2, the cross-protocol SD was minimal at $\eta =
\atr{eta/sweep/GM/etafit}$ in GM (\SI{\atr{eta/sweep/GM/sdfit}}{\per\second}) and \atr{eta/sweep/WM/etafit} in WM
(\SI{\atr{eta/sweep/WM/sdfit}}{\per\second}); at the compromise, $\eta \approx \atr{eta/sweep/cross/eta}$, both SDs were about
\SI{\atr{eta/sweep/cross/sd}}{\per\second}, \atr{eta/sweep/cross/fold/range} times their minima. In all three subjects, the minima were at
$\eta$ = \atr{eta/sweep/all/GM/etafit/range} in GM and \atr{eta/sweep/all/WM/etafit/range} in WM.

\subsection{A linear \texorpdfstring{$\eta(\Rone)$}{eta(R1)}, common to all subjects}
\begin{figure}[t]
\centering
\includegraphics[width=\columnwidth]{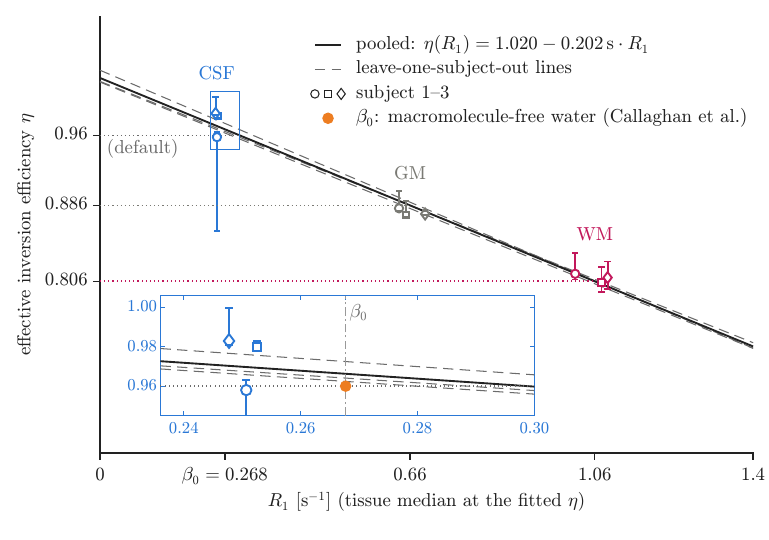}
\caption{Effective inversion efficiency against \Rone{}. Symbols: tissue $\eta$ of each subject (CSF, GM, WM) at
the tissue median \Rone{} obtained with it; bars: range of $\eta$ over the five leave-one-protocol-out fits. Solid: line fitted
to all nine anchors; dashed: lines fitted with one subject left out (used for the \SI{0.9}{\milli\metre} maps of
that subject). Dotted: the default \etaN{96} and the $\eta$ of the pooled line at the mean GM and WM \Rone{} (axis
ticks). Inset: the CSF anchors magnified (blue box), with the \Rone{} of macromolecule-free water, $\beta_0$
(dash-dotted), from Callaghan et al.~\cite{callaghan2015}; filled circle: $\beta_0$ at the default \etaN{96}.
Abbreviations: CSF, cerebrospinal fluid; GM, grey matter; WM, white matter.}
\label{fig:etar1}
\end{figure}

The nine anchors lay close to one line (\cref{fig:etar1}),
\begin{equation}\label{eq:etaline}
  \eta(\Rone) = \atr{eta/line/a} - \SI{\atr{eta/line/negb}}{\second}\,\Rone,
\end{equation}
with a residual root-mean-square (RMS) deviation in $\eta$ of \atr{eta/line/rms}. Although the tissue \Rone{} differed between subjects, the anchors were displaced
along the line rather than off it, and leaving one subject out changed the line by at most \atr{eta/line/loso/da} in intercept
and \atr{eta/line/loso/db}\,\si{\second} in slope. It reaches $\eta = \atr{eta/line/atb0}$ at $\Rone = \SI{\atr{lit/callaghan2015/beta0}}{\per\second}$,
the \Rone{} of macromolecule-free water~\cite{callaghan2015}, close to the CSF anchors. A voxel-wise $\eta$ map showed the
same dependence within GM, where $\eta$ rose with the CSF fraction (Supporting Information Fig.~\ref{fig:etamap}).

Fitted on four protocols, the tissue $\eta$ predicted the fifth with an RMS error of \atr{eta/loo/rms/GM/m2} (GM) and
\SI{\atr{eta/loo/rms/WM/m2}}{\per\second} (WM), against \atr{eta/loo/rms/GM/m0} and \SI{\atr{eta/loo/rms/WM/m0}}{\per\second} with \etaN{96}
and \atr{eta/loo/rms/GM/m1} and \SI{\atr{eta/loo/rms/WM/m1}}{\per\second} with one fitted constant $\eta$, which also failed in CSF
(Supporting Information Fig.~\ref{fig:loo}). Using the $\eta$ of the other two subjects increased the cross-protocol SD
by at most \SI{\atr{eta/loso/GMWM/increase/max}}{\per\second} in GM and WM.

\subsection{Transfer to \SI{0.6}{\milli\metre}}
\begin{figure*}[t]
\centering
\includegraphics[width=\textwidth]{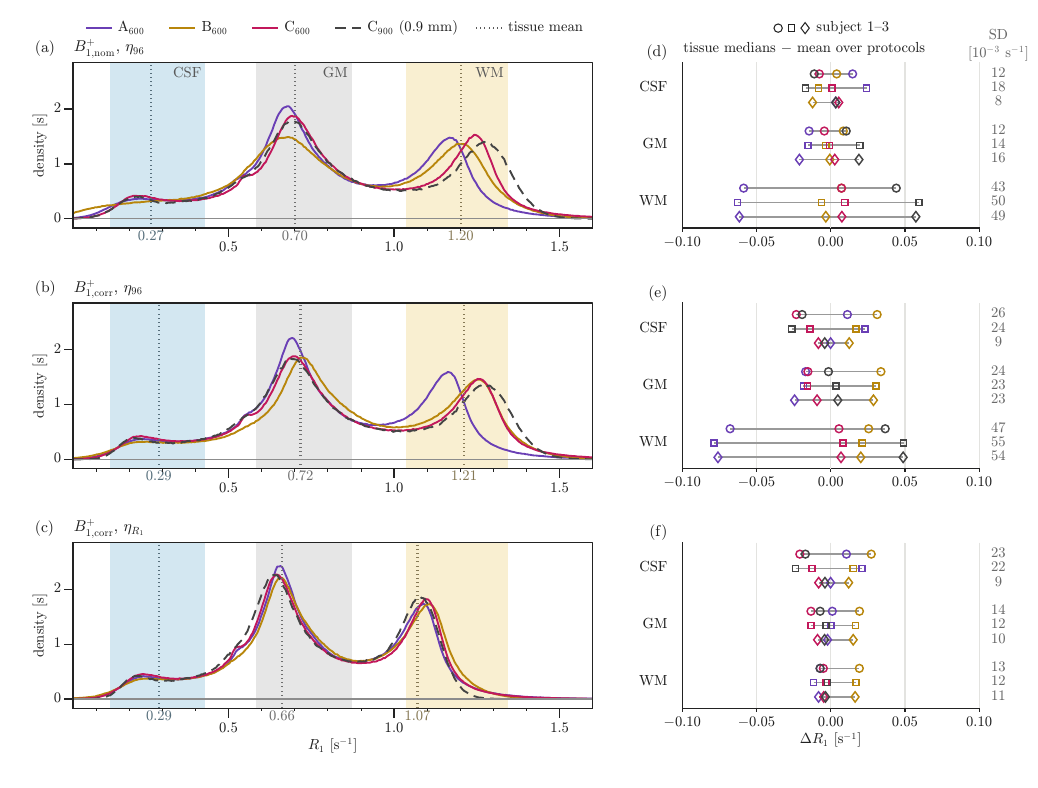}
\caption{Transfer to \SI{0.6}{\milli\metre}, as \cref{fig:crossprot900}, subject 2: \prot{C}{600}, \prot{A}{600}, \prot{B}{600} and the
\SI{0.9}{\milli\metre} \prot{C}{900} acquired in the same session (dashed; dark grey). \textbf{(c, f)} The $\eta(\Rone)$ line of the
\SI{0.9}{\milli\metre} session, applied without refitting. Histograms \textbf{(a--c)} of the \SI{0.6}{\milli\metre} protocols after noise-matched
non-local-means (NLM) filtering, as in the companion paper~\cite{companion} (strength set per series so that the noise in
WM equals that of the subject's \SI{0.9}{\milli\metre} protocols); without it, the higher noise at
\SI{0.6}{\milli\metre} broadens the WM peak. NLM changes the noise statistics; the filtered histograms are a
noise-matched comparison. Medians and SDs in \textbf{(d--f)} are from the unfiltered maps, over the three
\SI{0.6}{\milli\metre} protocols and \prot{C}{900}. Abbreviations: GM, grey matter; NLM, non-local means; SD, standard
deviation; WM, white matter.}
\label{fig:crossprot600}
\end{figure*}

At \SI{0.6}{\milli\metre}, the WM medians had an SD of \atr{eta/sd/ses2_0p6/WM/M0/min}--\SI{\atr{eta/sd/ses2_0p6/WM/M0/max}}{\per\second}
with \model{\Bnom}{\etaN{96}}, and \Bone{} correction again increased the spread (WM \atr{eta/sd/ses2_0p6/WM/MB/range};
\cref{fig:crossprot600}). The $\eta(\Rone)$ line fitted to the \SI{0.9}{\milli\metre} data of all subjects reduced the WM SD to
\atr{eta/sd/ses2_0p6/WM/ME/min}--\SI{\atr{eta/sd/ses2_0p6/WM/ME/max}}{\per\second}; \prot{C}{600} and \prot{A}{600} then agreed within
\SI{\atr{eta/ses2/CA/WM/max}}{\per\second} in WM, and the \prot{C}{900} of the same session agreed with their mean within
\SI{\atr{eta/ses2/C900vsCA/max}}{\per\second}. The remaining SD came from \prot{B}{600}, \atr{eta/ses2/B600offset/min}--\SI{\atr{eta/ses2/B600offset/max}}{\per\second}
higher than the other two \SI{0.6}{\milli\metre} protocols in GM and WM in all subjects. This offset came with the \Bone{} correction: with \model{\Bnom}{\etaR}, \prot{B}{600} lay within
\SI{\atr{eta/ses2/B600offset/M0E/max}}{\per\second} of the other two \SI{0.6}{\milli\metre} protocols (\cref{fig:cortex}; Supporting
Information Figs.~\ref{fig:cortexsi} and \ref{fig:volume600s1}--\ref{fig:volume600s3}), and the offset was constant across \Bone{} bins (Supporting Information
Fig.~\ref{fig:b1res}).

\subsection{Cortical and volumetric \texorpdfstring{\Rone{}}{R1} maps}
\begin{figure*}[p]
\centering
\includegraphics[width=\textwidth]{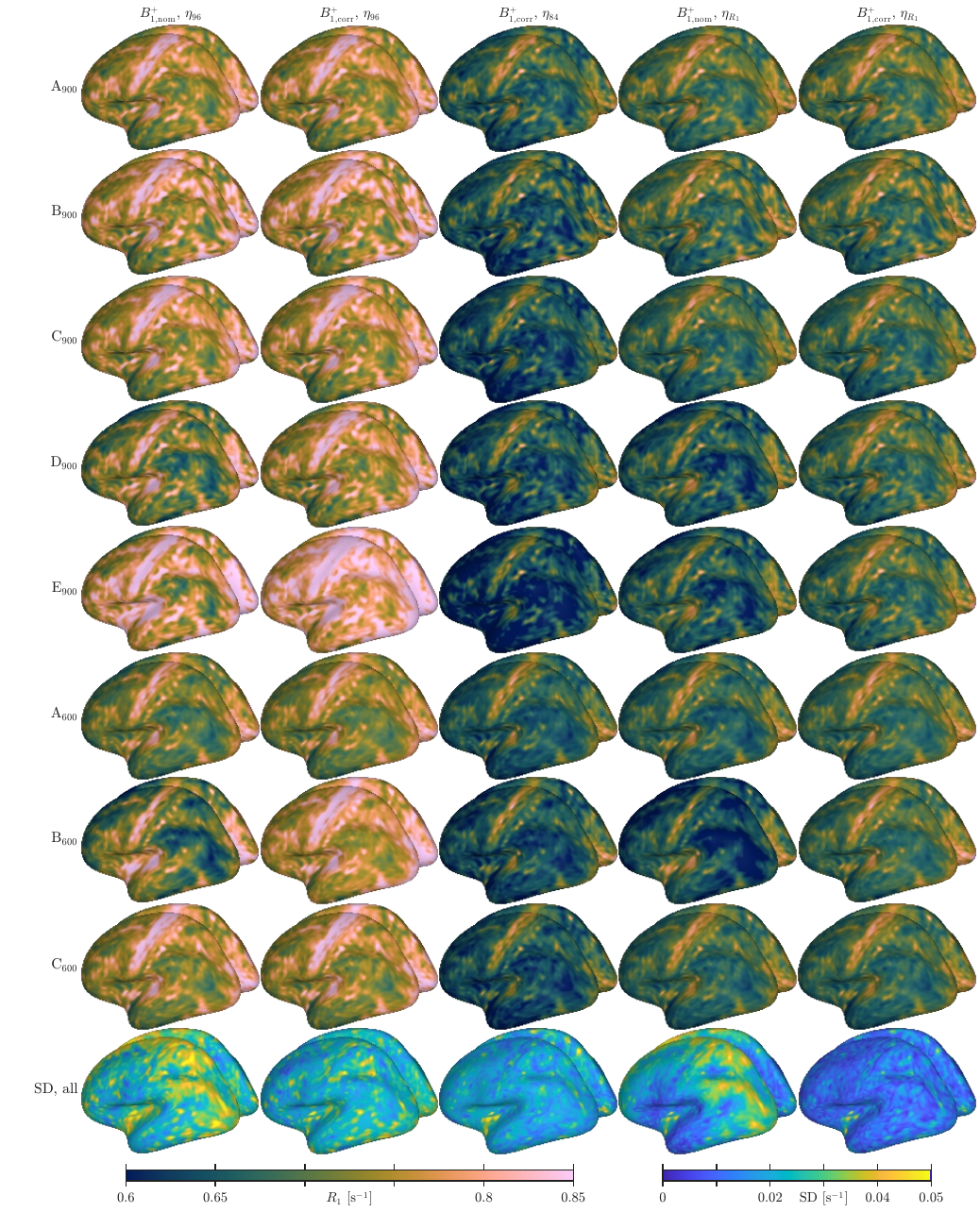}
\caption{Cortical \Rone{} of subject 2 at the equi-volume mid-GM depth on the inflated average surface (both
hemispheres, seen from the left; \SI{6}{\milli\metre} on the surface, curvature trend removed). Rows: the five
\SI{0.9}{\milli\metre} and three \SI{0.6}{\milli\metre} protocols, each on the surface of its session's reference series, and
the vertex-wise SD over all eight. Columns: models with increasing correction, from \model{\Bnom}{\etaN{96}} to
the full model \model{\Bcorr}{\etaR} (\Bnom: \Bone{} = 1; \Bcorr: Sa2RAGE \Bone{}; \etaN{84}: the best constant
$\eta$ for GM and WM together). Only the last column makes the protocols agree. Abbreviations: GM, grey matter; SD,
standard deviation; WM, white matter.}
\label{fig:cortex}
\end{figure*}

\begin{figure*}[p]
\centering
\includegraphics[width=\textwidth]{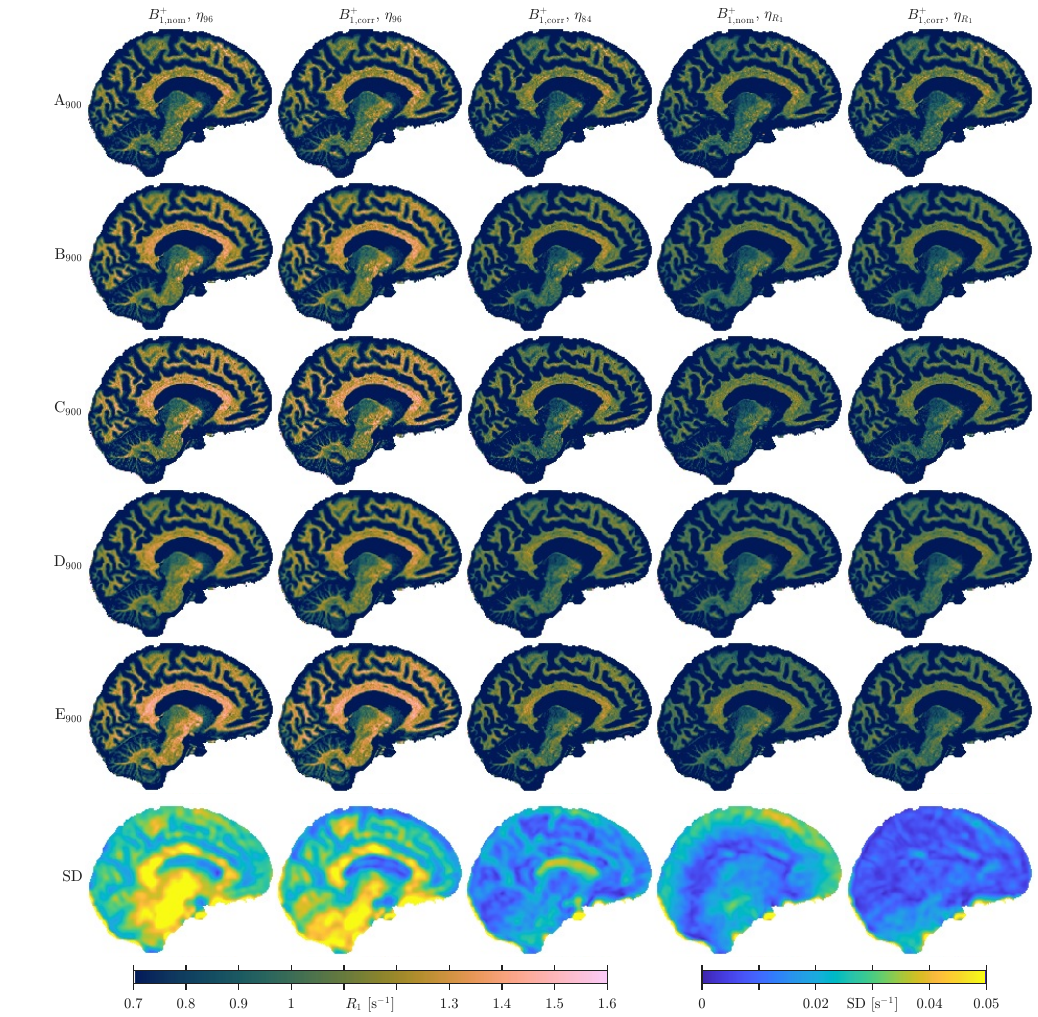}
\caption{\Rone{} of the five \SI{0.9}{\milli\metre} protocols of subject 2 in one sagittal slice
(\SI{9}{\milli\metre} left of the midsagittal plane, unsmoothed; window chosen for WM and deep grey matter, GM is shown in \cref{fig:cortex}),
under the five models of \cref{fig:cortex}, and the voxel-wise SD over the protocols (bottom row, each map smoothed
\SI{6}{\milli\metre} within the brain). With the full model \model{\Bcorr}{\etaR} the SD is low throughout the slice except at the inferior edge of the
cerebellum and brainstem. Abbreviations: GM, grey matter; SD, standard deviation; WM, white matter.}
\label{fig:volume}
\end{figure*}

Only the full model \model{\Bcorr}{\etaR} made the eight protocols give the same cortical pattern (\cref{fig:cortex}). With \etaN{96},
\prot{E}{900} was brighter than the other protocols over the whole cortex, and \Bcorr{} made \prot{B}{600} brighter too; with
\etaR{} but \Bnom{}, \prot{B}{600} was darker. The median vertex-wise SD over the eight protocols fell from
\atr{eta/cortex/sd/M0/min}--\SI{\atr{eta/cortex/sd/M0/max}}{\per\second} \model{\Bnom}{\etaN{96}} through \atr{eta/cortex/sd/MB/min}--\SI{\atr{eta/cortex/sd/MB/max}}{\per\second} \model{\Bcorr}{\etaN{96}} and
\atr{eta/cortex/sd/MBcM0E/min}--\SI{\atr{eta/cortex/sd/MBcM0E/max}}{\per\second} (\etaN{84} or \etaR{} alone) to \atr{eta/cortex/sd/ME/min}--\SI{\atr{eta/cortex/sd/ME/max}}{\per\second} \model{\Bcorr}{\etaR} in the three
subjects (Supporting Information Fig.~\ref{fig:cortexsi}). In the volume (\cref{fig:volume}; Supporting Information Figs.~\ref{fig:volume900s1} and \ref{fig:volume900s3}), the median SD fell from
\atr{eta/volume/sd/M0/min}--\SI{\atr{eta/volume/sd/M0/max}}{\per\second} to \SI{\atr{eta/volume/sd/ME/range}}{\per\second}; with \etaN{96} it was highest in WM, thalamus and brainstem, with the full
model low throughout except at the inferior edge of the cerebellum and brainstem.

\subsection{Atlas regions and iron-rich nuclei}
\begin{figure*}[t]
\centering
\includegraphics[width=\textwidth]{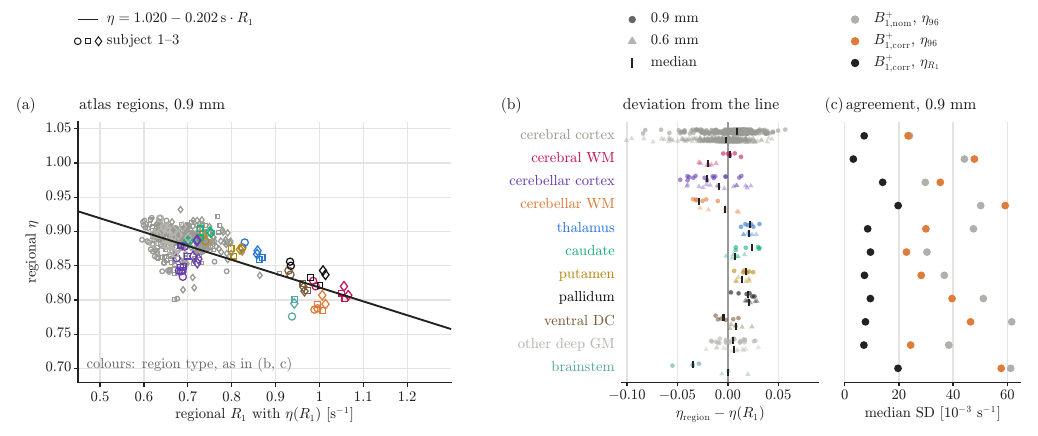}
\caption{Regional test of $\eta(\Rone)$. \textbf{(a)} Effective inversion efficiency fitted separately in each atlas region
(minimum of the cross-protocol SD of the regional medians, five \SI{0.9}{\milli\metre} protocols, measured \Bone{})
against the regional \Rone{} of the $\eta(\Rone)$ maps; colours: region type, named in \textbf{b}; symbols: subjects
1--3; line: the tissue line of \cref{fig:etar1}. \textbf{(b)} Deviation of the regional $\eta$ from the line, one row
per region type, at \SI{0.9}{\milli\metre} (circles, upper half of the row) and \SI{0.6}{\milli\metre} (triangles, lower
half; vertical jitter only for visibility); vertical bars: medians. \textbf{(c)} Median cross-protocol SD of the regional
medians per region type (rows as in \textbf{b}) at \SI{0.9}{\milli\metre} under three models. Abbreviation: SD,
standard deviation.}
\label{fig:regions}
\end{figure*}

Fitted region by region, $\eta$ followed the line (\cref{fig:regions}a): a regression over \atr{eta/regions/ses1/n}
regional fits at \SI{0.9}{\milli\metre} gave $\eta(\Rone) = \atr{eta/regions/ses1/a} - \SI{\atr{eta/regions/ses1/negb}}{\second}\,\Rone$
($r = \atr{eta/regions/ses1/r}$), and $\eta(\Rone) = \atr{eta/regions/ses1/noBG/a} - \SI{\atr{eta/regions/ses1/noBG/negb}}{\second}\,\Rone$
without the basal ganglia, both close to the tissue line (\cref{eq:etaline}); at \SI{0.6}{\milli\metre} the slope was
similar, and the regional $\eta$ lay on average $\atr{eta/regions/ses2/offset}$ from the line (a shift in $\eta$, not in
\Rone{}), consistent with the \Bone{} calibration of that session. The deep grey nuclei were the exception: thalamus, caudate, putamen and pallidum lay
\atr{eta/regions/ses1/nuclei/resid/range} above the line (\atr{eta/regions/ses2/nuclei/resid/range} at \SI{0.6}{\milli\metre}), so $\eta(\Rone)$
underestimated their \Rone{} by up to \atr{eta/regions/ses1/nuclei/dR1pct/range}\,\%. The deviation was the same in the
iron-rich pallidum ($\atr{eta/regions/ses1/pallidum/resid}$) as in the thalamus ($\atr{eta/regions/ses1/thalamus/resid}$), and the
ventral diencephalon was on the line ($\atr{eta/regions/ses1/ventralDC/resid}$). The cerebellum and brainstem agreed poorly
under any $\eta$ (SD \atr{eta/regions/ses1/cerebellum/sdmin/min}--\SI{\atr{eta/regions/ses1/cerebellum/sdmin/max}}{\per\second} at the regional optimum).

\subsection{Where the protocols still disagree}\label{sec:still}
With the full model, the cross-protocol SD was low throughout WM and GM (\cref{fig:volume}; Supporting Information
Figs.~\ref{fig:volume900s1}--\ref{fig:volume600s3}). Small, regionally confined deviations remained in orbitofrontal
cortex, inferior temporal cortex, the parahippocampal and fusiform gyri, and the cerebellum and brainstem, all
bordering the air spaces and bone of the skull base.
These deviations were dominated by the \Bone{}-non-robust protocol: in the \atr{eta/b1src/top}\,\% of voxels with the
highest SD at \SI{0.6}{\milli\metre}, \prot{B}{600} accounted for \atr{eta/b1src/shareB/sa2/range}\,\% of the variance over
protocols and lay \atr{eta/b1src/BA/sa2/min}--\SI{\atr{eta/b1src/BA/sa2/max}}{\per\second} above \prot{A}{600}. With a
\Bone{} map derived from the MP2RAGE images of session~1 (\Bone{} fitted per voxel to minimise the disagreement of the
five \SI{0.9}{\milli\metre} protocols, coregistered to session~2), this offset fell to
\atr{eta/b1src/BA/mp2/min}--\SI{\atr{eta/b1src/BA/mp2/max}}{\per\second}, and the highest SD values in the cerebellum
and brainstem disappeared (Supporting Information Fig.~\ref{fig:b1source}). A smaller offset of \prot{C}{600} below
\prot{A}{600}, which is not a \Bone{} effect (the \Bone{} sensitivity of \prot{C}{600} has the sign of that of
\prot{B}{600}), remained with either map.

\section{Discussion}

Once \Bone{} is corrected, the remaining differences between MP2RAGE protocols are explained by one tissue parameter:
an effective inversion efficiency that is the same in three subjects, independent of \Bone{} and pulse amplitude, and
linear in \Rone{}. With $\eta = 0.96$ and \Bcorr{}, \Rone{} was overestimated by \atr{eta/bias/WM/min}--\SI{\atr{eta/bias/WM/max}}{\per\second}
(\atr{eta/bias/WM/pct/range}\,\%) in WM and \atr{eta/bias/GM/min}--\SI{\atr{eta/bias/GM/max}}{\per\second} (\atr{eta/bias/GM/pct/range}\,\%) in GM,
depending on the protocol, whereas CSF agreed within \atr{eta/bias/CSF/pctmax}\,\%.

\subsection{Why \texorpdfstring{\Bone}{B1+} correction alone did not help}
\Bone{} correction is usually the first and often the only correction applied to MP2RAGE \Rone{} estimates. Here it increased the
cross-protocol SD in both sessions. This is not mainly a failure of the \Bone{} map: with \etaT{}, \Bcorr{} gave the lowest SD.
Rather, the median \Bone{} was below 1, and correcting it raised \Rone{} most in the protocols that $\eta = 0.96$ already
overestimated most (\prot{E}{900}, \prot{B}{600}). Correcting one of two errors can thus make agreement worse; \Bone{} and $\eta$ should therefore be corrected together
and tested on protocols that differ in their sensitivity to each.

\subsection{Interpretation: magnetisation transfer during the inversion}
Three observations point to the macromolecular pool: $\eta$ did not change with \Bone{} over a \atr{eta/vsb1/b1span}\,\% range
or with a third higher pulse amplitude, so the free water is fully inverted; it decreased in the order
CSF $>$ GM $>$ WM, the order of macromolecular content; and it was linear in \Rone{} with the same slope in all
subjects. Saturation of the bound pool followed by exchange gives a biexponential inversion recovery whose fast
component, with $T_1$ of \SIrange{\atr{lit/fastT1/1}}{\atr{lit/fastT1/2}}{\milli\second} at \SI{3}{\tesla}~\cite{rioux2016,vangelderen2016,reynolds2023}, is complete long before the
centre of k-space, so a single-pool model sees a reduced, tissue-dependent $\eta$ (\cref{eq:etaeff}). Published two-pool measurements in WM at \SI{3}{\tesla} agree quantitatively with this picture (derivations in Supporting Information Table~\ref{tab:twopool}). The weight of the short component found by Rioux et al.~\cite{rioux2016} and the amplitude of the long component found by Reynolds et al.~\cite{reynolds2023} correspond to an effective $\eta$ of \atr{lit/rioux2016/eta/range} and \atr{lit/reynolds2023/eta}, against our WM value of \atr{eta/tissue/WM/mean}, and our $\eta(\Rone)$-corrected WM $T_1$ of \SIrange{\atr{eta/wmT1/ME/min}}{\atr{eta/wmT1/ME/max}}{\milli\second} matches their long component of \SI{\atr{lit/rioux2016/longT1}}{\milli\second}, which MP2RAGE with a fixed $\eta$ underestimated by at least \SI{\atr{lit/rioux2016/mp2rageUnder}}{\milli\second}~\cite{rioux2016}. $\eta(\Rone)$ thus recovers the long $T_1$ component. $T_{1,\mathrm{L}}$ includes the exchange with the bound pool, but after an adiabatic pulse it agreed with the $T_1$ of saturation recovery (\SI{\atr{lit/reynolds2023/T1L}}{\second} against \SI{\atr{lit/reynolds2023/T1sat}}{\second})~\cite{reynolds2023}, in contrast to mono-exponential $T_1$, which depends on the method~\cite{asslander2025}. With the macromolecular proton fractions measured with quantitative MT~\cite{yarnykh2012,yarnykh2016}, \cref{eq:etaeff} gives a bound-pool magnetisation after the inversion of $s \approx \atr{eta/pool/sMT/WM}$ in WM and \atr{eta/pool/sMT/GM} in GM, a partial saturation of the same order in both tissues, and the ratio of $\eta_0 - \eta$ between WM and GM (\atr{eta/pool/deta/ratio}) is close to that of the macromolecular proton fraction (\atr{eta/pool/mpf/ratio}), as a linear $\eta(\Rone)$ requires. As we did not measure MT, these comparisons with literature values from other subjects and methods are a consistency check.

The linearity follows if \Rone{} is linear in macromolecular content. In the model of Callaghan et
al.~\cite{callaghan2015}, $\Rone = \beta_0 + \beta_1\,\mathrm{MT}_\mathrm{sat} + \beta_2\,R_2^{*}$ with global coefficients and $\beta_0 =
\SI{\atr{lit/callaghan2015/beta0}}{\per\second}$ for water without macromolecules; our line reaches the CSF value of $\eta$ at almost exactly this
\Rone{} (\cref{fig:etar1}, inset), so $\eta_0 - \eta$ is proportional to the macromolecular contribution to \Rone{}. The global character of the
coefficients also explains why $\eta(\Rone)$ transfers between subjects, and the transfer to a different resolution,
matrix, \TR{} and echo spacing suggests a property of tissue and inversion pulse rather than of the readout. Taken
together, a two-parameter line, calibrated only on the agreement between protocols, reproduces three independent
quantities from the literature: the \Rone{} of macromolecule-free water~\cite{callaghan2015}, the long $T_1$ and the
weight of the short component of WM~\cite{rioux2016}, and the ratio of the macromolecular proton fraction between WM and
GM~\cite{yarnykh2016}.

Olsson et al.~\cite{olsson2025} reached the same form at \SI{\atr{lit/olsson2025/field}}{\tesla} by mapping the apparent inversion efficiency directly
with a reference sequence: $\eta = \atr{lit/olsson2025/HS/a} - \atr{lit/olsson2025/HS/negb}\,\mathrm{s}\cdot\Rone$ for a hyperbolic-secant and
$\atr{lit/olsson2025/TRFOCI/a} - \atr{lit/olsson2025/TRFOCI/negb}\,\mathrm{s}\cdot\Rone$ for a TR-FOCI pulse, against our
$\atr{eta/line/a} - \atr{eta/line/negb}\,\mathrm{s}\cdot\Rone$ at \SI{3}{\tesla}. The intercepts agree. The steeper slope at
\SI{\atr{lit/olsson2025/field}}{\tesla} fits their observation that $\eta$ falls with the duration of the pulse and rises with its power, whereas at
\SI{3}{\tesla} we found no dependence on \Bone{} or on the pulse amplitude (\cref{fig:b1pulse}). Their three protocols in one subject gave WM
medians within \atr{lit/olsson2025/multiprot/spread}\,\%, as did our five in each of three subjects (\atr{eta/wmspread/900/range}\,\%), and their calibration, transferred to a scanner of another vendor, overestimated $T_1$ in frontal
WM by about \atr{lit/olsson2025/vendorOver}\,\%: the calibration belongs to the inversion pulse and the system. Calibrating from the agreement of
the protocols themselves, as here, needs no reference sequence and can be repeated on each system.

\subsection{Deep grey matter and iron}
Iron contributes to \Rone{} through the $R_2^{*}$ term, $\beta_2 R_2^{*}$, without contributing macromolecules~\cite{callaghan2015}, so
$\eta(\Rone)$ should assign too low an $\eta$ in iron-rich nuclei. In the pallidum, $R_2^{*}$ exceeds that of cortex by
about \SIrange{\atr{lit/pallidumR2star/excess/1}}{\atr{lit/pallidumR2star/excess/2}}{\per\second} at \SI{3}{\tesla}~\cite{weiskopf2013,barbosa2015}, so we expect its regional $\eta$ to lie \atr{eta/iron/deta/range} above the line. The nuclei lay about \atr{eta/regions/ses1/nuclei/resid/approx} above the line, but equally in the
thalamus and not in the ventral diencephalon, so the deviation is better described as a property of deep grey matter
than of iron. A \Bone{} error is unlikely, as cortical regions with the same \Bone{} lay on the line. A different relation between \Rone{} and
macromolecular content in nuclei with mixed cell bodies and fibres is more likely, as Mezer et al.\ found for the thalamus,
whose \Rone{} differed from that of cortical GM with a similar macromolecular tissue volume~\cite{mezer2013}; macromolecular tissue volume from
the signal magnitude did not predict the regional $\eta$ better than \Rone{} ($r = \atr{eta/mtv/MTV/r}$ against
$\atr{eta/mtv/R1/r}$).

\subsection{Residual effects and the \texorpdfstring{\Bone}{B1+} map}
The remaining disagreement is limited mainly by the \Bone{} map. Globally, given the \Bone{} sensitivities of the three
protocols, the \prot{B}{600} offset corresponds to a Sa2RAGE map about \atr{eta/ses2/B600offset/b1err/range}\,\% too low;
a second Sa2RAGE \SI{75}{\minute} later read \atr{eta/sa2rage/lower/range}\,\% lower, so the level of the map varies by a
few per cent between acquisitions. A \Bone{} map derived from the five \SI{0.9}{\milli\metre} protocols of session~1,
and thus independent of the \SI{0.6}{\milli\metre} protocols, reduced the offset in two of the three subjects, so the
offset likely reflects the \Bone{} map rather than $\eta(\Rone)$. Locally, the same map removed most of the deviation of
\prot{B}{600} near the skull base (\Cref{sec:still}). This does not
show that such a map is more accurate: it was fitted to make the protocols agree and so also absorbs protocol-dependent
model errors, as its imprint of the corpus callosum shows, and it raised the median SD in one subject (Supporting
Information Fig.~\ref{fig:b1source}). It does suggest that the Sa2RAGE map is least reliable where the SD was highest.
There, the Sa2RAGE map, smoothed \SI{6}{\milli\metre}, fell by more than \atr{eta/b1src/dip/pct}\,\% within
\SI{\atr{eta/b1src/dip/radius}}{\milli\metre} in \atr{eta/b1src/dip/sa2s6/fracTop/range}\,\% of voxels, against
\atr{eta/b1src/dip/sa2s6/fracRest/range}\,\% elsewhere in the brain, whereas the transmit field at \SI{3}{\tesla}, with a
wavelength of \SIrange{25}{30}{\centi\metre} in grey and white matter~\cite{gabriel1996}, varies over centimetres; these regions border
the air spaces of the skull base, where off-resonance can bias Sa2RAGE. The tissue medians that calibrate
$\eta(\Rone)$ are dominated by voxels away from these regions.

Two smaller effects remained (Supporting Information, Calibration and validation details): left out, \prot{E}{900} was
predicted \atr{eta/loo/E900/WM/m2abs/min}--\SI{\atr{eta/loo/E900/WM/m2abs/max}}{\per\second} too low in WM, against \SI{\atr{eta/loo/E900/WM/m0abs}}{\per\second}
with $\eta = 0.96$, and noise lowered WM medians by up to \SI{\atr{eta/nlm09/rise/max}}{\per\second}.

\subsection{Practical use}
The calibration needs a few protocols that differ in their $\eta$ sensitivity, in a few subjects, once per sequence,
inversion pulse and field strength; with ATR, protocols such as \prot{A}{900} (UNI fold in WM) and \prot{E}{900} can be used. Thereafter,
$\eta(\Rone)$ is applied to any single protocol of that sequence, at no extra scan time. Applying it to a new data set needs only the images that the vendor sequence stores by default and the header: ATR follows from UNI and the two magnitude images, and \Rone{} is the crossing of the look-up $\Rone(\mathrm{ATR};\eta)$ with \cref{eq:etaline}, which is unique and needs no iteration. For a \Bone{}-robust protocol, the tables can be computed with \Bone{} = 1 (see below); for a non-robust protocol, a \Bone{} map such as Sa2RAGE is
coregistered to the series and the flip angles of the tables are scaled by the local \Bone{}, as in Methods. Because $\eta$ affects every protocol
whereas \Bone{} affects some much more
than others, we recommend a \Bone{}-robust protocol: in the cortex, \Bcorr{} changed the median \Rone{} of \prot{A}{900},
\prot{B}{900}, \prot{C}{900} and \prot{C}{600} by at most \SI{\atr{eta/cortex/dB1/robust/max}}{\per\second}, against
\atr{eta/cortex/dB1/DE900/min}--\SI{\atr{eta/cortex/dB1/DE900/max}}{\per\second} for \prot{D}{900} and \prot{E}{900},
\atr{eta/cortex/dB1/A600/min}--\SI{\atr{eta/cortex/dB1/A600/max}}{\per\second} for \prot{A}{600} and
\atr{eta/cortex/dB1/B600/min}--\SI{\atr{eta/cortex/dB1/B600/max}}{\per\second} for \prot{B}{600}, so that, with a suitably chosen protocol, errors of the \Bone{} map cost little. Among the \Bone{}-robust protocols, \prot{B}{900}~\cite{ruijters2025} and
\prot{C}{900} have lower noise than \prot{A}{900}. Other \Rone{} methods lack this property: in variable-flip-angle mapping, the
apparent $T_1$ scales with the square of the ratio of local to nominal flip angle, so a relative error of the \Bone{} map
enters \Rone{} twice~\cite{helms2008}. A \Bone{} map remains advisable for large
\Bone{} deviations, and the difference between a non-robust and a \Bone{}-robust protocol could itself be used to
correct the map where Sa2RAGE fails, as the MP2RAGE-derived map near the skull base suggests (Supporting Information
Fig.~\ref{fig:b1source}). CAT12 cortical thickness changed by only \atr{eta/thickness/d096_080/min}--\SI{\atr{eta/thickness/d096_080/max}}{\milli\metre} between $\eta = 0.96$ and 0.80, so morphometry does not need $\eta(\Rone)$, but \Rone{} in \si{\per\second}, for example as a myelin marker, does. The coefficients found here apply to the Siemens MP2RAGE sequence with its adiabatic inversion pulse at \SI{3}{\tesla} and should be recalibrated for another pulse shape or duration or another field strength, which change the saturation of the macromolecular pool; within the range tested, the inversion-pulse amplitude (``Fast'' or ``Normal'') did not change $\eta$.

\subsection{Limitations}
We studied three healthy subjects at one field strength with one inversion pulse. The CSF value of $\eta$
depends mainly on \prot{E}{900}. $\eta$ was modelled as a function of \Rone{} alone; iron and
other sources of \Rone{} without macromolecules, and lesions with altered exchange, may not follow the healthy-tissue
line. The Sa2RAGE look-up assumed $T_1 = \SI{1}{\second}$, which biases \Bone{} by at most \atr{eta/sa2rage/t1bias/CSF/max}\,\% (CSF).
A measurement of the macromolecular proton fraction in the same subjects would test the MT interpretation.

\section{Conclusion}
After \Bone{} correction, the differences between MP2RAGE protocols are governed by an effective inversion efficiency
that decreases linearly with \Rone{}, from about \atr{eta/tissue/CSF/mean} in CSF to \atr{eta/tissue/WM/mean} in WM. Calibrated once from the agreement between protocols,
$\eta(\Rone) = \atr{eta/line/a} - \SI{\atr{eta/line/negb}}{\second}\,\Rone$ reduced the cross-protocol SD of WM \Rone{}
\atr{eta/fold/M0_ME/WM/min}- to \atr{eta/fold/M0_ME/WM/max}-fold relative to the default model \model{\Bnom}{\etaN{96}}, predicted left-out protocols and subjects, and transferred to
\SI{0.6}{\milli\metre} without refitting. The line agrees with published biexponential relaxation and macromolecular proton fractions, consistent with MT to the bound pool during the
inversion. \Rone{} that is consistent across protocols is most easily obtained with a \Bone{}-robust protocol, looked up
with ATR and corrected with $\eta(\Rone)$.

\paragraph{Acknowledgements.} Under Danish law, method-development studies in healthy volunteers do not constitute health
research requiring approval by a research ethics committee; all volunteers (the authors) gave informed consent.

Claude Code with Claude Opus 5.5 (Anthropic) was used for assistance with implementing the analysis and figure code,
tests and documentation, with translating the authors' text and instructions in Danish into English, and with
language editing, following the principles of the Frame--Explore--Refine--Commit (FERC)
framework~\cite{sherson2026ferc}. The authors designed the experiments and the analysis, reviewed all code and text,
verified all results, and take full responsibility for the content. All figures and numbers were computed from the
authors' own measurements with the published code; no generative AI was used to generate or enhance images or data.

\paragraph{Funding.} MSV was funded by the Lundbeck Foundation.

\paragraph{Data and code availability.} The reconstructed complex MP2RAGE and Sa2RAGE images of the three participants (BIDS format), with the derived \Rone{}, \Bone{} and segmentation maps of all models, are available on OpenNeuro under a CC0 licence (ds009211, version 1.1.0, doi:\href{https://doi.org/10.18112/openneuro.ds009211.v1.1.0}{\nolinkurl{10.18112/openneuro.ds009211.v1.1.0}}); the participants consented to sharing the images without defacing. The code that reproduces all numbers, tables and figures of this paper from these data is available at \url{https://github.com/torbenelund/eta-r1-code} (MIT licence; archived version used here: doi:\href{https://doi.org/10.5281/zenodo.25384008}{\nolinkurl{10.5281/zenodo.25384008}}). The \Rone{} look-up with the calibrated $\eta(\Rone)$ and, optionally, a \Bone{} map is part of a toolbox for MP2RAGE data (\url{https://github.com/torbenelund/atr-toolbox}, version 2.0.0, doi:\href{https://doi.org/10.5281/zenodo.25383848}{\nolinkurl{10.5281/zenodo.25383848}}).

\section*{Abbreviations, constants and symbols}
\small
\begingroup\setlength{\parindent}{0pt}\setlength{\parskip}{0pt}
\newcommand\abbreviationrow[2]{\hangindent=0.28\columnwidth\hangafter=1\sbox0{#1}%
\ifdim\wd0>0.26\columnwidth\usebox0\quad\else\makebox[0.28\columnwidth][l]{\usebox0}\fi#2\par}
\textbf{Abbreviations}\par\nopagebreak
\abbreviationrow{ATR}{arctan-ratio}
\abbreviationrow{CAT12}{Computational Anatomy Toolbox}
\abbreviationrow{CSF}{cerebrospinal fluid}
\abbreviationrow{FatNav}{3D fat navigator}
\abbreviationrow{GM}{grey matter}
\abbreviationrow{GRAPPA}{generalised autocalibrating partially parallel acquisitions}
\abbreviationrow{IR}{inversion recovery}
\abbreviationrow{MP2RAGE}{magnetisation-prepared two rapid gradient echoes}
\abbreviationrow{MPF}{macromolecular proton fraction}
\abbreviationrow{MT}{magnetisation transfer}
\abbreviationrow{MTV}{macromolecular tissue volume}
\abbreviationrow{NLM}{non-local means}
\abbreviationrow{PD}{proton density}
\abbreviationrow{RF}{radiofrequency}
\abbreviationrow{RMS}{root mean square}
\abbreviationrow{Sa2RAGE}{saturation-prepared with two rapid gradient echoes}
\abbreviationrow{SD}{standard deviation}
\abbreviationrow{SPM}{Statistical Parametric Mapping}
\abbreviationrow{UNI}{unified image}
\abbreviationrow{WM}{white matter}
\vspace{6pt}
\textbf{Models}\par\nopagebreak
\abbreviationrow{\Bnom, \Bcorr}{\Bone{} = 1 (nominal) or the Sa2RAGE \Bone{} map (corrected)}
\abbreviationrow{\etaN{96}, \etaN{84}}{constant $\eta$ of 0.96 (vendor default) or 0.84 (best single value for GM and WM)}
\abbreviationrow{\etaT}{one $\eta$ per tissue, fitted to the agreement between protocols}
\abbreviationrow{\etaR}{$\eta(\Rone)$, \cref{eq:etalin}}
\abbreviationrow{\model{\Bnom}{\etaN{96}}}{default model}
\abbreviationrow{\model{\Bcorr}{\etaR}}{full model}
\vspace{6pt}
\textbf{Sequence parameters}\par\nopagebreak
\abbreviationrow{$\alpha_1$, $\alpha_2$}{flip angles of the two readout trains}
\abbreviationrow{\TI[1], \TI[2]}{inversion times of the two readout trains}
\abbreviationrow{\TR}{repetition time}
\abbreviationrow{\TE}{echo time}
\abbreviationrow{\TES}{echo spacing}
\abbreviationrow{\TACQ}{acquisition duration}
\vspace{6pt}
\textbf{Symbols}\par\nopagebreak
\abbreviationrow{\Rone}{longitudinal relaxation rate}
\abbreviationrow{$T_1$}{longitudinal relaxation time}
\abbreviationrow{$T_2^{*}$, $R_2^{*}$}{effective transverse relaxation time and rate}
\abbreviationrow{\Bone}{relative transmit field (actual/nominal flip angle; 1 when nominal)}
\abbreviationrow{$\eta$}{effective inversion efficiency of the single-pool signal model}
\abbreviationrow{$\eta_0$}{inversion efficiency of the free water}
\abbreviationrow{$a$, $b$}{intercept and slope of $\eta(\Rone)$}
\abbreviationrow{$f$}{bound-pool (macromolecular proton) fraction}
\abbreviationrow{$s$}{normalised longitudinal magnetisation of the bound pool after the inversion}
\abbreviationrow{$w$}{weight of the short component of a biexponential recovery}
\abbreviationrow{$T_{1,\mathrm{L}}$, $T_{1,\mathrm{S}}$}{long and short $T_1$ of a biexponential recovery; $R_{1,\mathrm{L}} = 1/T_{1,\mathrm{L}}$}
\abbreviationrow{$a_\mathrm{L}$, $a_\mathrm{S}$}{amplitudes of the long and short components}
\abbreviationrow{$s_\eta$, $s_B$}{look-up sensitivities $\partial\Rone/\partial\eta$ and $\partial\Rone/\partial\Bone$}
\abbreviationrow{$\delta\eta$, $\delta B$}{error of $\eta(\Rone)$ and relative error of the \Bone{} map}
\abbreviationrow{$\Delta R_{1,p}$}{shift of the \Rone{} of protocol $p$}
\abbreviationrow{$\beta_0$, $\beta_1$, $\beta_2$}{coefficients of the \Rone{} model of Callaghan et al.}
\abbreviationrow{$\mathrm{MT}_\mathrm{sat}$}{MT saturation}
\abbreviationrow{$M_0$, $M_z$}{equilibrium and longitudinal magnetisation}
\abbreviationrow{$I_1$, $I_2$}{complex images of the first and second inversion}
\abbreviationrow{$A_\mathrm{rx}$}{receive field}
\abbreviationrow{$c_1$, $c_2$, $c_3$}{posterior probabilities of GM, WM and CSF from the SPM segmentation}
\endgroup
\normalsize

\section*{Supporting Information}
\setcounter{figure}{0}\setcounter{table}{0}
\renewcommand{\thefigure}{S\arabic{figure}}\renewcommand{\thetable}{S\arabic{table}}\renewcommand{\theHfigure}{S\arabic{figure}}\renewcommand{\theHtable}{S\arabic{table}}

\subsection*{Calibration and validation details}
The tissue $\eta$ was also determined per \Bone{} bin (width 0.008, at least 2000 voxels per protocol, $\eta$ step 0.001 over
0.70--1.10); for display, the bin values of each subject and tissue were smoothed over \Bone{} with a
Gaussian (SD 0.05) weighted by the voxel count of each bin. For the sweep, the whole brain of each subject was looked up with one $\eta$ for all tissues
(0.70--1.00, step 0.02). The \Bone{} map was computed from UNI (Methods): UNI and the ratio of the two Sa2RAGE images give the same
\Bone{} within 0.1\,\% for \Bone{} between 0.85 and 1.15, and the UNI formulation lets any site with the MP2RAGE
sequence map \Bone{} from the images it stores.

With one fixed mask per subject (the CAT12
segmentation of the reference map) instead of each series' own segmentation, the SDs were nearly the same (WM 0.044--0.048 and \SIrange{0.005}{0.007}{\per\second}, GM 0.023--0.024 and
\SI{0.004}{\per\second} with \model{\Bcorr}{\etaN{96}} and the full model \model{\Bcorr}{\etaR}), so the reduction
is not an effect of the segmentation either.
Sampling each protocol on its own cortical surface instead of that of the reference series changed the median vertex-wise SDs by at most \SI{0.001}{\per\second}.

\prot{E}{900}, the protocol with the highest readout RF energy and $\eta$ sensitivity, was predicted
\atr{eta/loo/E900/WM/m2abs/min}--\SI{\atr{eta/loo/E900/WM/m2abs/max}}{\per\second} too low in WM when left out, which may be readout MT,
the fast recovery component during the first excitations of the train, or an inaccuracy of the closed-form model at
short \TI[1]; readout MT was not detectable in the \Bone{} dependence of
the residuals. Noise lowers the WM median of a non-linear look-up slightly: noise-matched filtering of the noisier
protocols raised their WM medians by up to \SI{\atr{eta/nlm09/rise/max}}{\per\second}, so a calibration depends weakly on
the noise level. Both effects are a quarter or less of the disagreement that $\eta(\Rone)$ removes.

The MP2RAGE-derived \Bone{} map of \cref{fig:b1source} was fitted in the \SI{0.9}{\milli\metre} session: in each voxel,
the scale $k$ of the Sa2RAGE map ($\Bone{} = k \times$ Sa2RAGE) that minimised the variance of the five protocols'
\Rone{} (full model, $\eta(\Rone)$ fitted without the subject, maps smoothed \SI{6}{\milli\metre} within GM and WM) was
found on a grid of $k$, and $k \times$ Sa2RAGE was smoothed \SI{6}{\milli\metre} within GM and WM. $k$ was carried into
CSF by normalised smoothing (\SI{15}{\milli\metre}), the map was registered rigidly (normalised mutual information) from
the second inversion image of \prot{C}{900} to that of \prot{C}{600}, and the three \SI{0.6}{\milli\metre} maps were
looked up again with it. In the \atr{eta/b1src/top}\,\% of voxels with the highest cross-protocol SD under Sa2RAGE
\Bone{}, the Sa2RAGE \Bone{} was lower than elsewhere (median \atr{eta/b1src/b1Top/range} against
\atr{eta/b1src/b1All/range}). The local drop of a \Bone{} map was the maximum of \Bone{} over brain voxels within
\SI{\atr{eta/b1src/dip/radius}}{\milli\metre} divided by \Bone{}, minus one. With the Sa2RAGE map smoothed
\SI{6}{\milli\metre}, it exceeded \atr{eta/b1src/dip/pct}\,\% in \atr{eta/b1src/dip/sa2s6/fracTop/range}\,\% of the
high-SD voxels and \atr{eta/b1src/dip/sa2s6/fracRest/range}\,\% of the others; with the MP2RAGE-derived map, which
inherits part of the structure of the session-1 Sa2RAGE map, in \atr{eta/b1src/dip/mp2/fracTop/range} and
\atr{eta/b1src/dip/mp2/fracRest/range}\,\%. At \Rone{} = \SI{1}{\per\second} and \Bone{} = 0.85, $\partial\Rone/\partial\ln\Bone$
was $\atr{eta/b1src/sens/B600}$ for \prot{B}{600}, $\atr{eta/b1src/sens/C600}$ for \prot{C}{600} and
$\atr{eta/b1src/sens/A600}$\,\si{\per\second} for \prot{A}{600}, so a \Bone{} error moves \prot{C}{600} the same way
as \prot{B}{600}, but much less. With the MP2RAGE-derived map, the median SD in these voxels fell from
\atr{eta/b1src/sdTop/sa2/min}--\SI{\atr{eta/b1src/sdTop/sa2/max}}{\per\second} to
\atr{eta/b1src/sdTop/mp2/min}--\SI{\atr{eta/b1src/sdTop/mp2/max}}{\per\second}; the median SD over the brain fell in
subjects 1 and 2 and rose in subject 3 (from \atr{eta/b1src/sdAll/sub03/sa2} to
\SI{\atr{eta/b1src/sdAll/sub03/mp2}}{\per\second}).

\begin{table*}[p]
\centering
\caption{Median \Rone{} [\si{\per\second}] in GM and WM for each protocol with \Bone{} = 1 and $\eta = 0.96$, \model{\Bnom}{\etaN{96}}.
Top: \SI{0.9}{\milli\metre} protocols; middle: \SI{0.6}{\milli\metre} protocols; bottom: the three acquisitions of
\prot{C}{900} (\SI{0.9}{\milli\metre} session, its repeat with the nominal inversion-pulse amplitude, and the repeat in
the \SI{0.6}{\milli\metre} session). Italics: cross-protocol SD of the medians. Abbreviations: GM, grey matter; SD,
standard deviation; WM, white matter.}
\label{tab:medians}
\small
\begin{tabular}{lcccccc}
\toprule
 & \multicolumn{2}{c}{Subject 1} & \multicolumn{2}{c}{Subject 2} & \multicolumn{2}{c}{Subject 3} \\
\cmidrule(lr){2-3}\cmidrule(lr){4-5}\cmidrule(lr){6-7}
Protocol & GM & WM & GM & WM & GM & WM \\
\midrule
\prot{A}{900} & 0.687 & 1.110 & 0.704 & 1.171 & 0.744 & 1.181 \\
\prot{B}{900} & 0.700 & 1.169 & 0.718 & 1.238 & 0.768 & 1.245 \\
\prot{C}{900} & 0.696 & 1.181 & 0.720 & 1.257 & 0.767 & 1.264 \\
\prot{D}{900} & 0.698 & 1.148 & 0.708 & 1.199 & 0.746 & 1.210 \\
\prot{E}{900} & 0.739 & 1.233 & 0.756 & 1.289 & 0.797 & 1.296 \\
\addlinespace[2pt] \textit{SD (\prot{A}{900}--\prot{E}{900})} & \textit{0.020} & \textit{0.045} & \textit{0.021} & \textit{0.047} & \textit{0.022} & \textit{0.045} \\
\midrule
\prot{A}{600} & 0.683 & 1.093 & 0.685 & 1.139 & 0.726 & 1.152 \\
\prot{B}{600} & 0.706 & 1.159 & 0.697 & 1.195 & 0.747 & 1.210 \\
\prot{C}{600} & 0.693 & 1.159 & 0.700 & 1.211 & 0.750 & 1.221 \\
\addlinespace[2pt] \textit{SD (\prot{A}{600}--\prot{C}{600})} & \textit{0.012} & \textit{0.038} & \textit{0.008} & \textit{0.038} & \textit{0.013} & \textit{0.037} \\
\midrule
\prot{C}{900}, \SI{0.9}{\milli\metre} session & 0.696 & 1.181 & 0.720 & 1.257 & 0.767 & 1.264 \\
\prot{C}{900} Normal, \SI{0.9}{\milli\metre} session & 0.696 & 1.181 & 0.719 & 1.259 & 0.766 & 1.265 \\
\prot{C}{900}, \SI{0.6}{\milli\metre} session & 0.708 & 1.195 & 0.720 & 1.261 & 0.766 & 1.271 \\
\bottomrule
\end{tabular}

\vspace{8mm}
\caption{As Table~\ref{tab:medians}, for the full model \model{\Bcorr}{\etaR} ($\eta(\Rone)$ fitted as in
Table~\ref{tab:sd}).}
\label{tab:mediansME}
\small
\begin{tabular}{lcccccc}
\toprule
 & \multicolumn{2}{c}{Subject 1} & \multicolumn{2}{c}{Subject 2} & \multicolumn{2}{c}{Subject 3} \\
\cmidrule(lr){2-3}\cmidrule(lr){4-5}\cmidrule(lr){6-7}
Protocol & GM & WM & GM & WM & GM & WM \\
\midrule
\prot{A}{900} & 0.649 & 1.022 & 0.663 & 1.077 & 0.697 & 1.084 \\
\prot{B}{900} & 0.647 & 1.019 & 0.660 & 1.076 & 0.698 & 1.077 \\
\prot{C}{900} & 0.641 & 1.011 & 0.658 & 1.068 & 0.693 & 1.069 \\
\prot{D}{900} & 0.657 & 1.023 & 0.670 & 1.073 & 0.698 & 1.077 \\
\prot{E}{900} & 0.655 & 1.025 & 0.670 & 1.080 & 0.697 & 1.079 \\
\addlinespace[2pt] \textit{SD (\prot{A}{900}--\prot{E}{900})} & \textit{0.006} & \textit{0.006} & \textit{0.006} & \textit{0.005} & \textit{0.002} & \textit{0.006} \\
\midrule
\prot{A}{600} & 0.656 & 1.020 & 0.662 & 1.059 & 0.696 & 1.072 \\
\prot{B}{600} & 0.675 & 1.047 & 0.678 & 1.088 & 0.714 & 1.096 \\
\prot{C}{600} & 0.642 & 1.022 & 0.648 & 1.068 & 0.690 & 1.075 \\
\addlinespace[2pt] \textit{SD (\prot{A}{600}--\prot{C}{600})} & \textit{0.016} & \textit{0.015} & \textit{0.015} & \textit{0.015} & \textit{0.012} & \textit{0.013} \\
\midrule
\prot{C}{900}, \SI{0.9}{\milli\metre} session & 0.641 & 1.011 & 0.658 & 1.068 & 0.693 & 1.069 \\
\prot{C}{900} Normal, \SI{0.9}{\milli\metre} session & 0.641 & 1.011 & 0.657 & 1.070 & 0.692 & 1.069 \\
\prot{C}{900}, \SI{0.6}{\milli\metre} session & 0.648 & 1.020 & 0.659 & 1.069 & 0.694 & 1.076 \\
\bottomrule
\end{tabular}
\end{table*}

\begin{table*}[p]
\centering
\caption{Cross-protocol SD of the tissue medians [$10^{-3}$\,\si{\per\second}], subjects 1/2/3, over the five
\SI{0.9}{\milli\metre} protocols (\prot{A}{900}--\prot{E}{900}) and the three \SI{0.6}{\milli\metre} protocols
(\prot{A}{600}--\prot{C}{600}). \model{\Bnom}{\etaN{96}} and \model{\Bcorr}{\etaN{96}} have no fitted parameters.
\model{\Bcorr}{\etaT}: one $\eta$ per tissue, fitted to the five \SI{0.9}{\milli\metre} protocols of the same subject
(in-sample; not applied at \SI{0.6}{\milli\metre}). \model{\Bcorr}{\etaR} at \SI{0.9}{\milli\metre}: line fitted to the
tissue $\eta$ of the other two subjects, so the subject's own data are not used; at \SI{0.6}{\milli\metre}: line fitted
to the tissue $\eta$ of all three subjects at \SI{0.9}{\milli\metre}, so no \SI{0.6}{\milli\metre} data are used.
Abbreviations: GM, grey matter; SD, standard deviation; WM, white matter.}
\label{tab:sd}
\begin{tabular}{lcccc}
\toprule
 & \multicolumn{2}{c}{\SI{0.9}{\milli\metre}} & \multicolumn{2}{c}{\SI{0.6}{\milli\metre}} \\
\cmidrule(lr){2-3}\cmidrule(lr){4-5}
Model & GM & WM & GM & WM \\
\midrule
\model{\Bnom}{\etaN{96}} & 20.2/20.6/21.6 & 45.2/46.7/44.8 & 11.5/7.6/12.9 & 38.1/37.9/37.2 \\
\model{\Bcorr}{\etaN{96}} & 25.8/27.9/26.7 & 47.9/51.8/49.8 & 28.9/27.5/27.4 & 49.1/54.3/52.1 \\
\model{\Bcorr}{\etaT} & 6.6/5.9/2.7 & 7.2/5.7/5.8 & --- & --- \\
\model{\Bcorr}{\etaR} & 6.2/5.7/2.3 & 5.6/4.5/5.5 & 16.4/15.0/12.4 & 14.7/14.7/13.3 \\
\bottomrule
\end{tabular}
\end{table*}

\begin{figure*}[p]
\centering
\includegraphics[width=\textwidth]{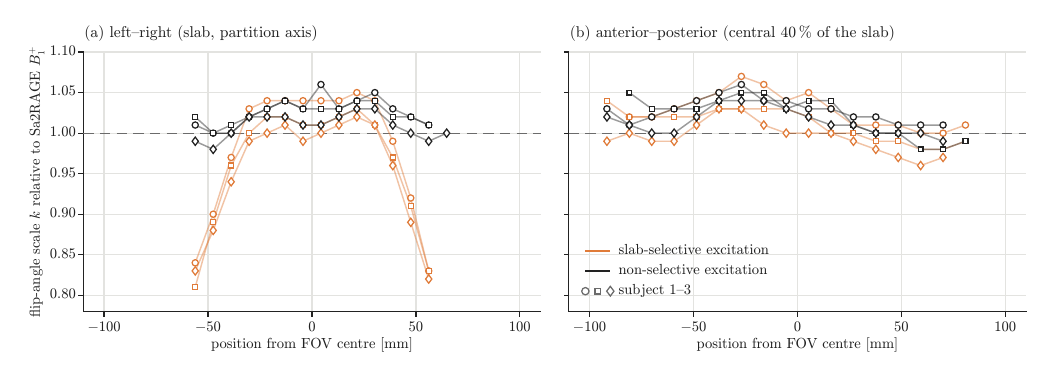}
\caption{Effective flip-angle scale with slab-selective (orange; earlier session) and non-selective excitation
(black; \SI{0.9}{\milli\metre} session of this study), five \SI{0.9}{\milli\metre} protocols
\prot{A}{900}--\prot{E}{900}, three subjects (symbols). In bins of \SI{8.6}{\milli\metre} along \textbf{(a)} the slab (partition) axis and \textbf{(b)} the
anterior--posterior axis (central 40\,\% of the slab), the scale $k$ of the Sa2RAGE \Bone{} map
($\Bone{} = k \times$ Sa2RAGE) that minimised the cross-protocol SD of the GM and WM medians (ATR look-up, tissue
$\eta$ of each subject: GM \atr{eta/tissue/GM/range}, WM \atr{eta/tissue/WM/range}). With slab-selective excitation, $k$ fell from \atr{eta/slab/centre/range} in
the centre to \atr{eta/slab/edge/range} at \SI{\pm 56}{\milli\metre}; with non-selective excitation it was \atr{eta/slab/nonsel/range} across the
slab. The anterior--posterior profile was the same with both excitations. Abbreviations: ATR, arctan-ratio; GM, grey
matter; SD, standard deviation; WM, white matter.}
\label{fig:slab}
\end{figure*}

\begin{figure}[p]
\centering
\includegraphics[width=\columnwidth]{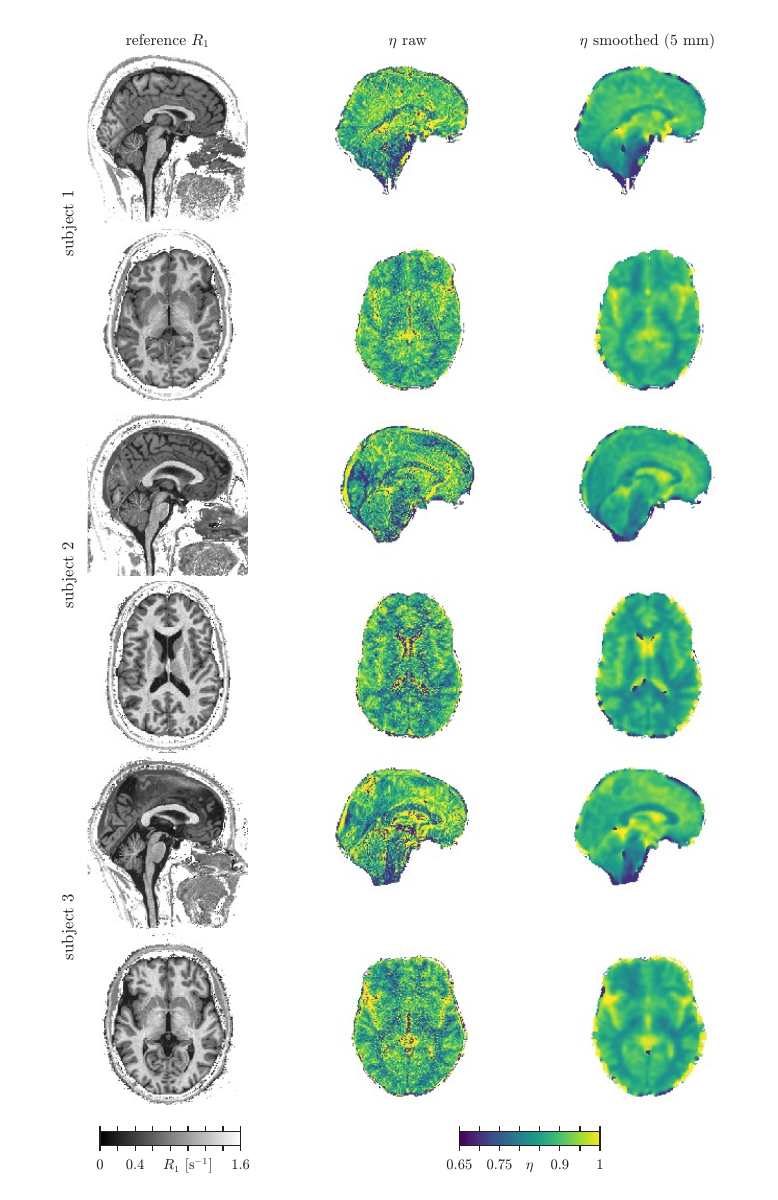}
\caption{Voxel-wise effective inversion efficiency fitted to the five \SI{0.9}{\milli\metre} protocols (measured
\Bone{}), raw and smoothed (\SI{5}{\milli\metre}). Medians of the smoothed map: GM
\atr{eta/map/median/GM/range}, WM \atr{eta/map/median/WM/range}. Abbreviations: GM, grey matter; WM, white matter.}
\label{fig:etamap}
\end{figure}

\begin{figure*}[tp]
\centering
\includegraphics{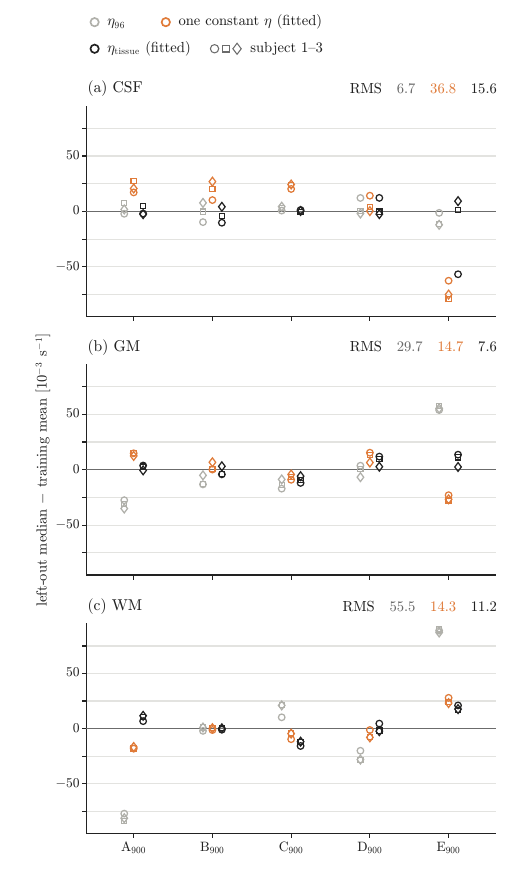}
\caption{Leave-one-protocol-out prediction, \SI{0.9}{\milli\metre}. Error of the left-out protocol's median
(left-out minus mean of the four training protocols) for \textbf{(a)} CSF, \textbf{(b)} GM and \textbf{(c)} WM, with
\etaN{96} (grey, left in each protocol), one constant $\eta$ fitted on the training protocols (orange, middle), and
\etaT{} fitted on the training protocols, equivalent to \etaR{} for pure tissue (black, right); \Bcorr{} throughout.
Symbols: subjects. RMS over subjects and protocols in $10^{-3}$\,\si{\per\second}, in the colours of the models.
Abbreviations: CSF, cerebrospinal fluid; GM, grey matter; RMS, root mean square; WM, white matter.}
\label{fig:loo}
\end{figure*}

\begin{figure*}[p]
\centering
\includegraphics[width=0.49\textwidth]{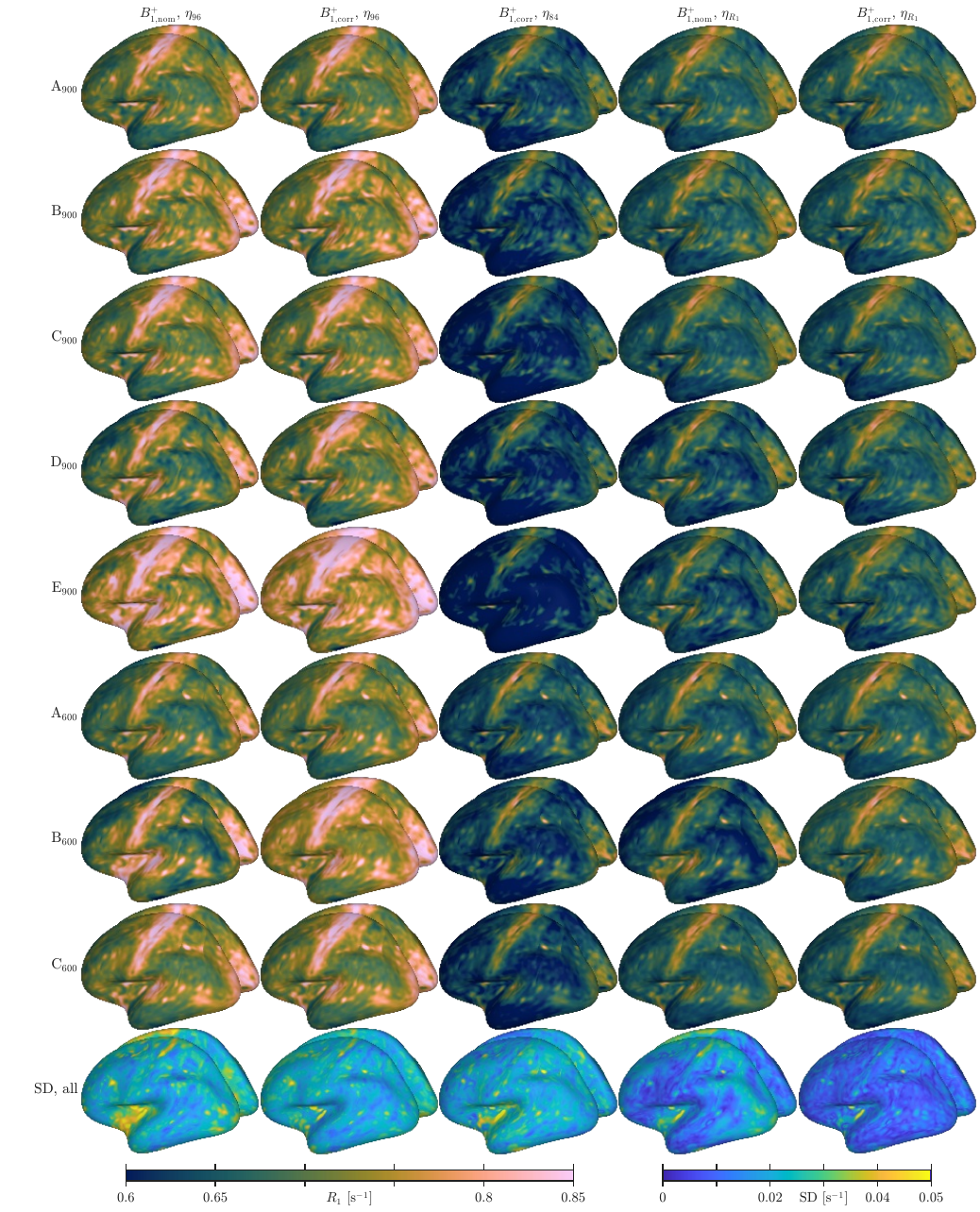}\hfill
\includegraphics[width=0.49\textwidth]{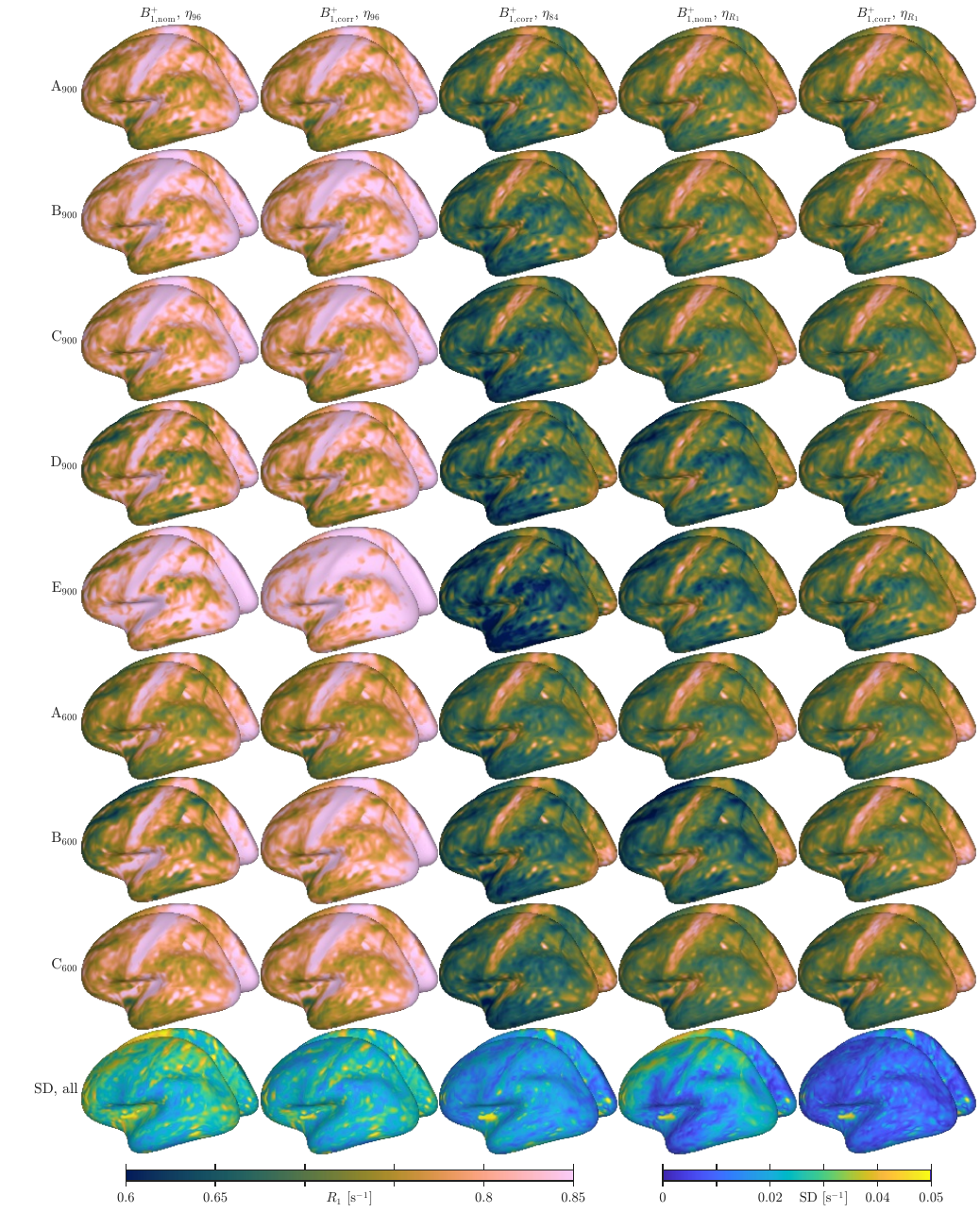}
\caption{As \cref{fig:cortex}, for subjects 1 (left) and 3 (right).}
\label{fig:cortexsi}
\end{figure*}

\begin{figure*}[p]
\centering
\includegraphics[width=\textwidth]{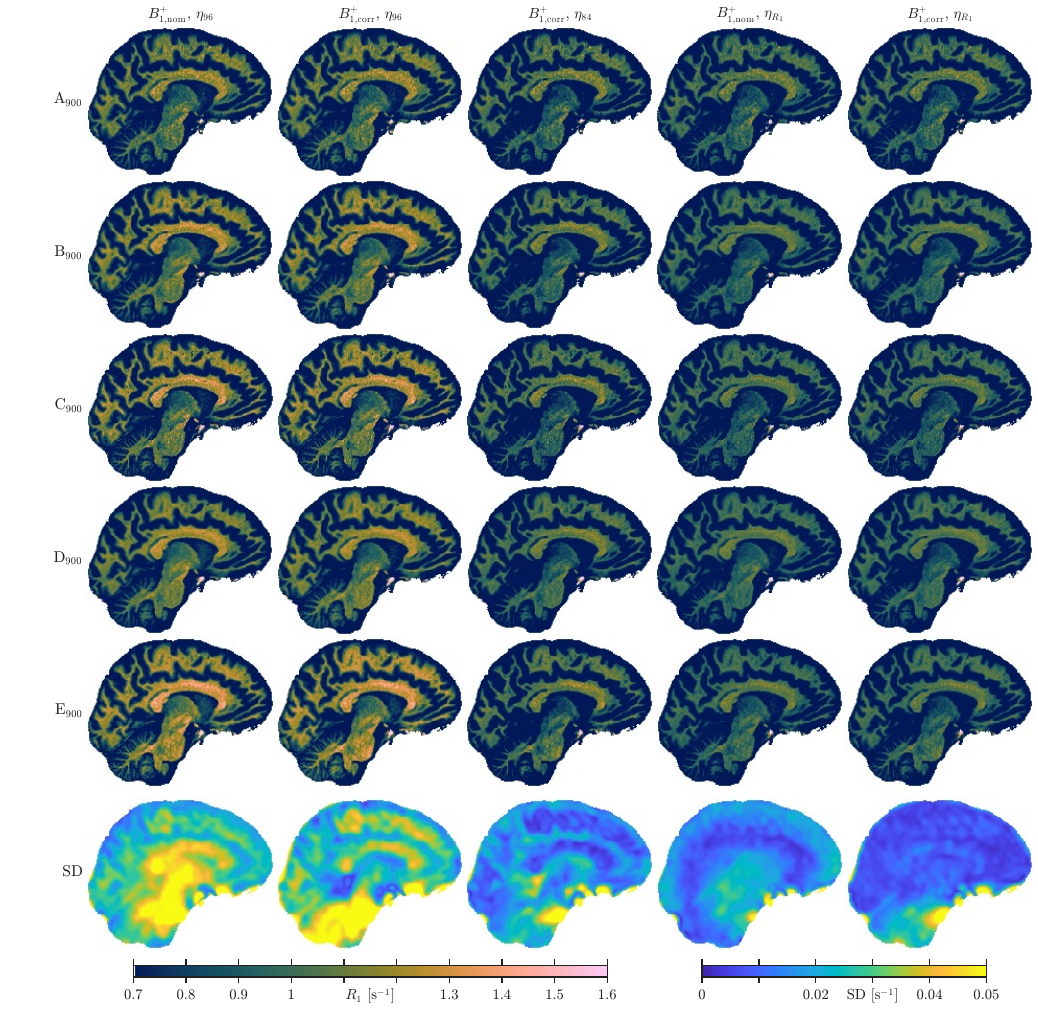}
\caption{As \cref{fig:volume}, for subject 1.}
\label{fig:volume900s1}
\end{figure*}

\begin{figure*}[p]
\centering
\includegraphics[width=\textwidth]{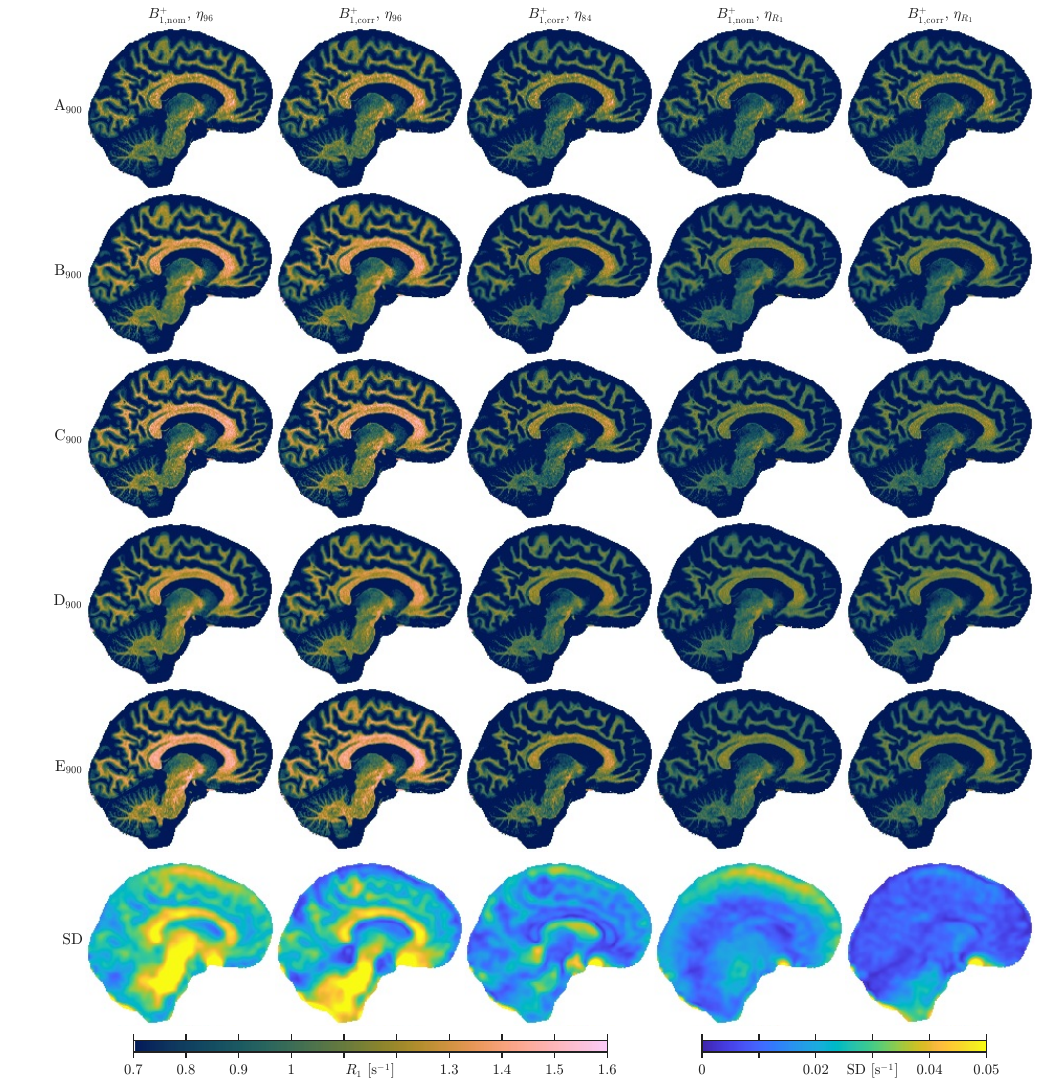}
\caption{As \cref{fig:volume}, for subject 3.}
\label{fig:volume900s3}
\end{figure*}

\begin{figure*}[p]
\centering
\includegraphics[width=\textwidth]{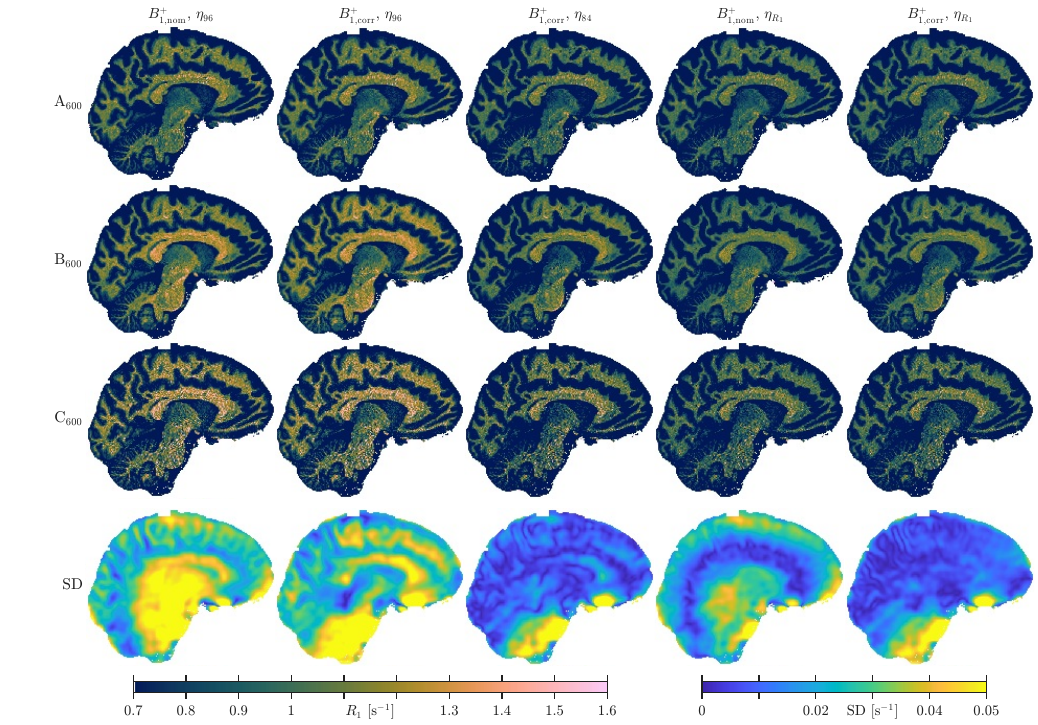}
\caption{As \cref{fig:volume}, for the three \SI{0.6}{\milli\metre} protocols of subject 1 in the grid of \prot{C}{600}
(session 2, not resliced). In all three subjects the slice lies \SI{9}{\milli\metre} left of the midsagittal plane.}
\label{fig:volume600s1}
\end{figure*}

\begin{figure*}[p]
\centering
\includegraphics[width=\textwidth]{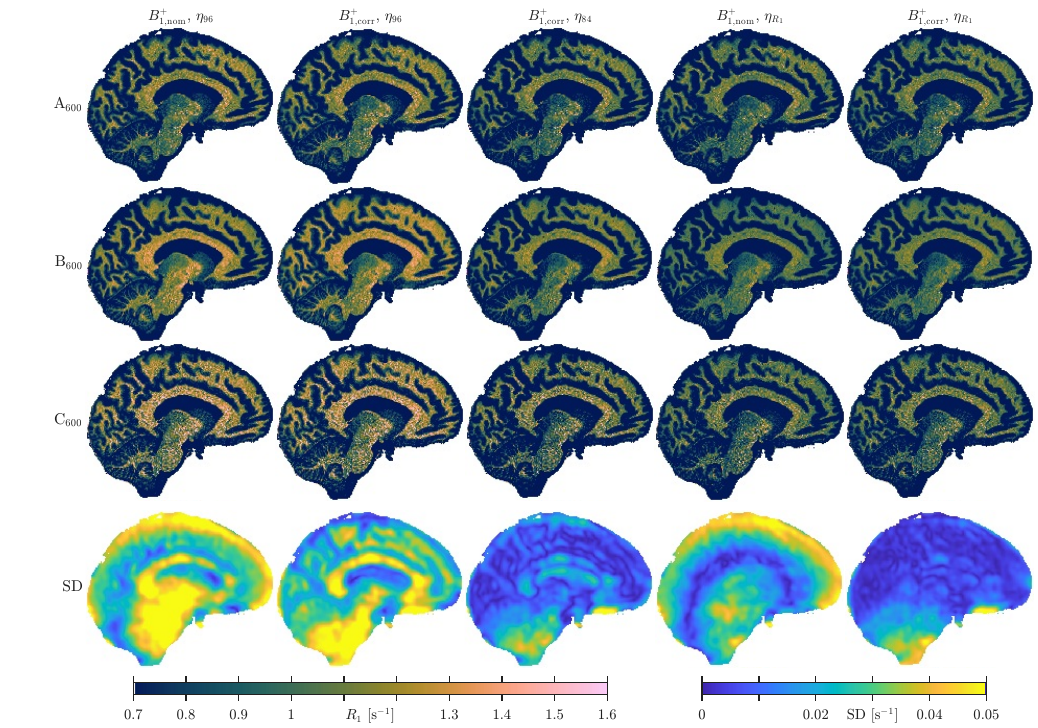}
\caption{As Fig.~\ref{fig:volume600s1}, for subject 2.}
\label{fig:volume600}
\end{figure*}

\begin{figure*}[p]
\centering
\includegraphics[width=\textwidth]{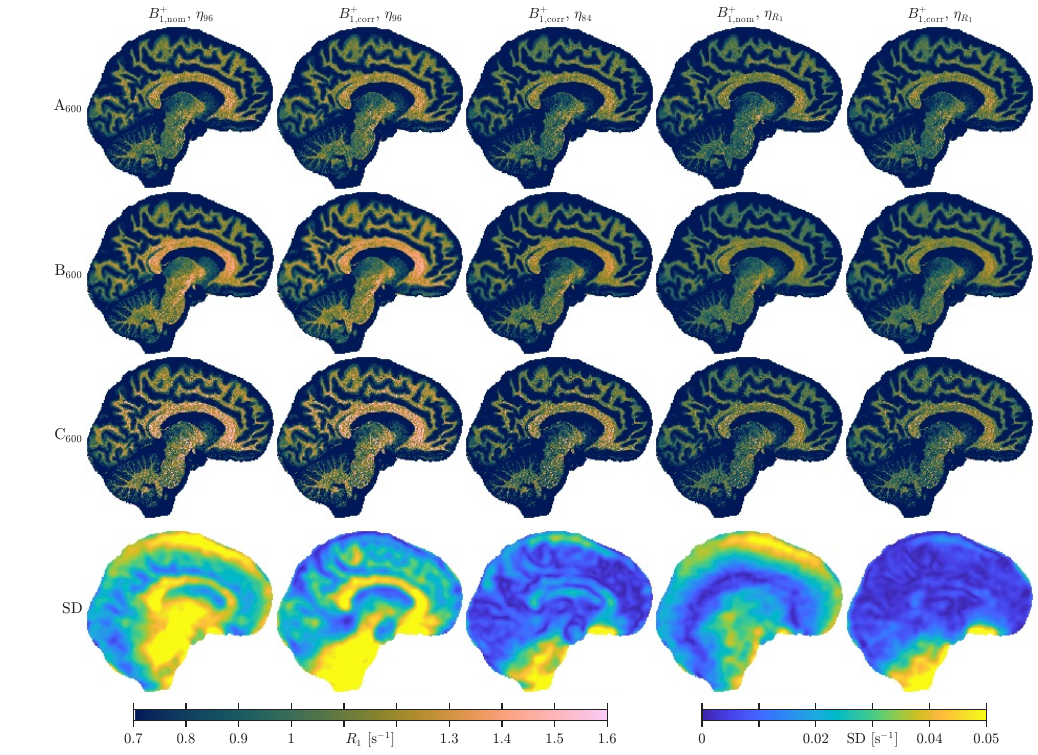}
\caption{As Fig.~\ref{fig:volume600s1}, for subject 3.}
\label{fig:volume600s3}
\end{figure*}

\begin{figure*}[p]
\centering
\includegraphics[width=\textwidth]{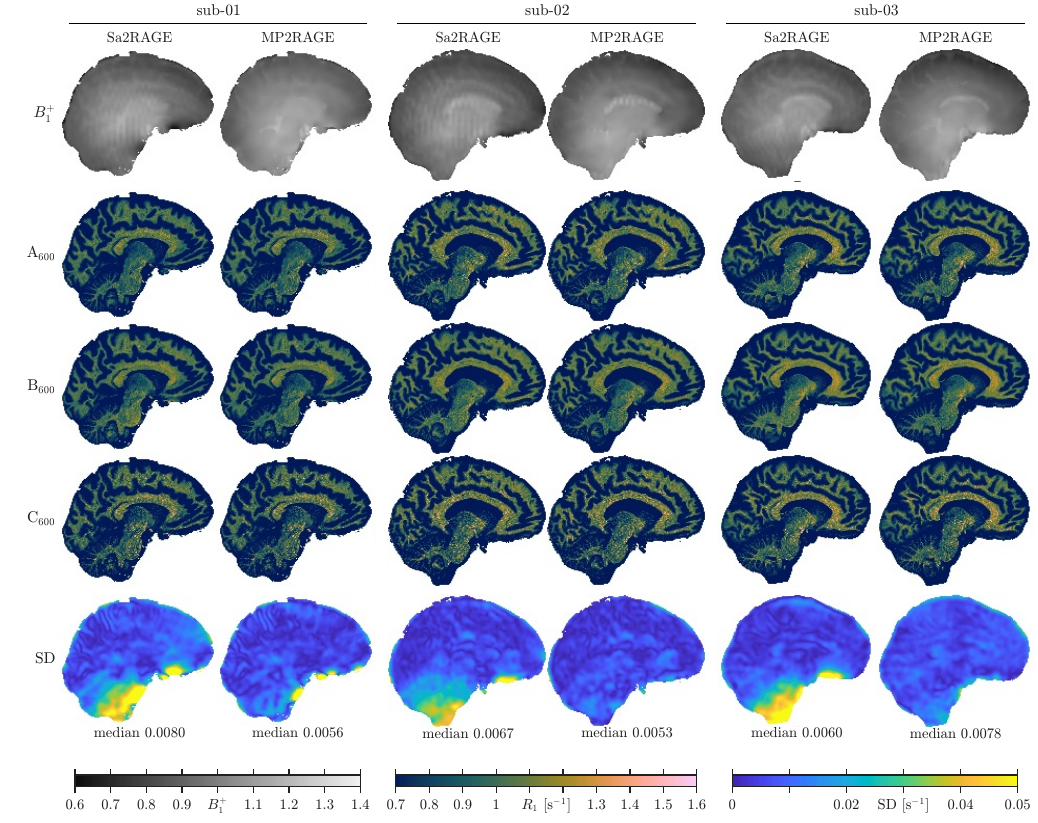}
\caption{Full model \model{\Bcorr}{\etaR} of the three \SI{0.6}{\milli\metre} protocols with two \Bone{} maps, for each
subject (pairs of columns): the Sa2RAGE map of session 2 (left of each pair; as the last column of
Supporting Information Figs.~\ref{fig:volume600s1}--\ref{fig:volume600s3}) and a map derived from the five
\SI{0.9}{\milli\metre} MP2RAGE protocols of session 1 and registered to session 2 (right). Top row: the \Bone{} map
used; middle rows: \Rone{} (unsmoothed); bottom row: SD over the three protocols (each map smoothed
\SI{6}{\milli\metre} within the brain), with its median over the brain [\si{\per\second}] below. Slices as in Supporting
Information Figs.~\ref{fig:volume600s1}--\ref{fig:volume600s3}. Abbreviation: SD, standard deviation.}
\label{fig:b1source}
\end{figure*}

\begin{figure*}[p]
\centering
\includegraphics[width=\textwidth]{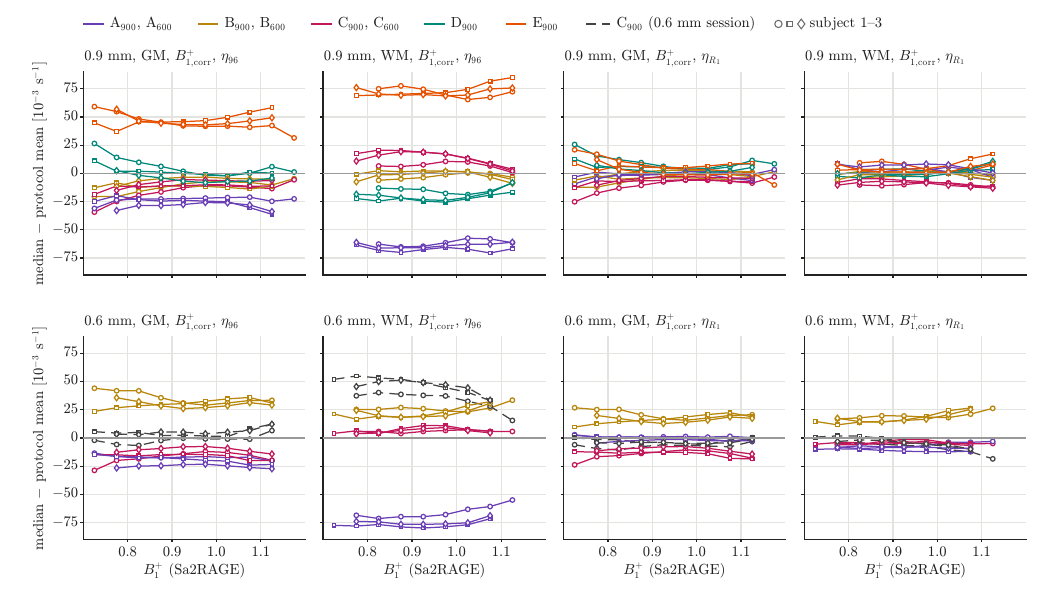}
\caption{Residual of each protocol (median minus the mean of the session's protocols) in bins of local \Bone{}, GM
and WM, \SI{0.9}{\milli\metre} (top) and \SI{0.6}{\milli\metre} (bottom), with measured \Bone{} and $\eta = 0.96$
(left) or $\eta(\Rone)$ (right); bins with at least 2000 voxels in every protocol. With $\eta(\Rone)$ the residuals
are flat in \Bone{}; \prot{B}{600} keeps a constant offset of about $+\SI{0.02}{\per\second}$. Dashed grey: \prot{C}{900} in the
\SI{0.6}{\milli\metre} session. Protocols with the same letter (\prot{A}{900} and \prot{A}{600}, etc.) share a colour.
Abbreviations: GM, grey matter; WM, white matter.}
\label{fig:b1res}
\end{figure*}

\subsection*{Proton density from the signal magnitude}
The look-up uses only the angle of the signal pair $(S_2, S_1)$~\cite{companion}; the magnitude,
\begin{equation*}
  |I| = A_\mathrm{rx}\,\mathrm{PD}\,|S(\Rone;\eta,\Bone)|,
\end{equation*}
is not used and provides an independent check. After removal of the common phase, the ratio $|I|/|S|$ of each voxel, with $S$ evaluated at the estimated
\Rone{}, was modelled as a smooth receive field (Gaussian, $\sigma = \SI{10}{\milli\metre}$) times a tissue proton
density (PD; GM = 1), fitted iteratively (six iterations) separately for each protocol and model. A correct model
returns the same PD in every protocol. The receive field ($B_1^-$) is absorbed in the smooth receive field of this fit and $T_2^*$
decay in the tissue proton density, which does not bias the comparison because the protocols of a session share one
echo time. We also predicted the magnitude of each protocol from the PD fitted on the
others. For the regional analysis (Discussion), the voxel PD of the full model in the five \SI{0.9}{\milli\metre} protocols,
scaled to a CSF median of 1, gave the macromolecular tissue volume MTV = 1 $-$ PD~\cite{mezer2013}; its regional medians,
averaged over the protocols, were compared with \Rone{} as predictors of the regional $\eta$ in the \atr{eta/mtv/n} atlas
regions.

\begin{figure*}[tp]
\centering
\includegraphics[width=\textwidth]{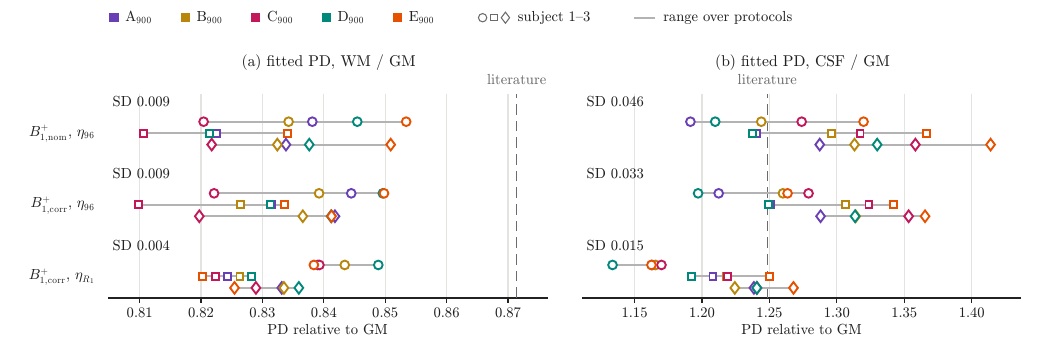}
\caption{Tissue proton density (relative to GM) fitted from the signal magnitude separately for each
\SI{0.9}{\milli\metre} protocol, under three models: \Bone{} = 1 and $\eta = 0.96$; measured \Bone{} and
$\eta = 0.96$; measured \Bone{} and $\eta(\Rone)$. Each bar spans the five protocols of one subject
(symbols: subjects; colours: protocols); numbers: SD across protocols, mean of subjects. A correct model gives the same
PD in every protocol. Dashed: literature values~\cite{sabati2013}. Abbreviations: CSF, cerebrospinal fluid; GM, grey
matter; PD, proton density; SD, standard deviation; WM, white matter.}
\label{fig:pd}
\end{figure*}

The magnitude of the signal pair, which the look-up does not use, gave tissue PD values that depended on the
protocol with \Bone{} = 1 and $\eta = 0.96$ (\cref{fig:pd}): across the five \SI{0.9}{\milli\metre} protocols, the SD
of WM/GM was \atr{eta/pd/ses1/M0/WM/sd} and that of CSF/GM \atr{eta/pd/ses1/M0/CSF/sd} (mean of subjects), and \prot{E}{900} gave the highest CSF/GM in all subjects.
\Bone{} correction with $\eta = 0.96$ left WM/GM unchanged (\atr{eta/pd/ses1/MB/WM/sd}) and reduced CSF/GM to \atr{eta/pd/ses1/MB/CSF/sd}. With $\eta(\Rone)$,
the SDs fell to \atr{eta/pd/ses1/ME/WM/sd} and \atr{eta/pd/ses1/ME/CSF/sd}, and the PD fitted on four protocols predicted the magnitude of the fifth within
\atr{eta/pd/ses1/ME/WM/loo}\,\% in WM and \atr{eta/pd/ses1/ME/CSF/loo}\,\% in CSF (median absolute error; \atr{eta/pd/ses1/M0/WM/loo}\,\% and \atr{eta/pd/ses1/M0/CSF/loo}\,\% with \Bone{} = 1, $\eta = 0.96$). With
$\eta(\Rone)$, the fitted ratios were WM/GM \atr{eta/pd/ses1/ME/WM/ratio/range} and CSF/GM \atr{eta/pd/ses1/ME/CSF/ratio/range}, against about \atr{lit/sabati2013/ratio/WM} and \atr{lit/sabati2013/ratio/CSF} for the water
content of WM (\atr{lit/sabati2013/water/WM}) and GM (\atr{lit/sabati2013/water/GM}) relative to CSF~\cite{sabati2013}. In the \SI{0.6}{\milli\metre} session, $\eta(\Rone)$ also reduced the PD
spread (WM/GM \atr{eta/pd/ses2/M0/WM/sd} to \atr{eta/pd/ses2/ME/WM/sd}, CSF/GM \atr{eta/pd/ses2/M0/CSF/sd} to \atr{eta/pd/ses2/ME/CSF/sd}), whereas \Bone{} correction with $\eta = 0.96$ increased it (CSF/GM \atr{eta/pd/ses2/MB/CSF/sd}), in line with
the \prot{B}{600} offset.

\subsection*{Comparison with published two-pool parameters}
\Cref{tab:twopool} collects the literature values compared in the Discussion and the quantities derived from them.

\runin{Effective $\eta$ from a biexponential recovery.} After an inversion with efficiency $\eta_0$, a biexponential recovery
$M_z/M_0 = 1 - (1+\eta_0)\left[(1-w)\,e^{-t/T_{1,\mathrm{L}}} + w\,e^{-t/T_{1,\mathrm{S}}}\right]$, with weight $w$ of the short
component, becomes, once the short component has decayed, $1 - (1-w)(1+\eta_0)\,e^{-t/T_{1,\mathrm{L}}}$. A single-pool model,
$1 - (1+\eta)\,e^{-t/T_1}$, therefore sees $1 + \eta = (1-w)(1+\eta_0)$. With $w = \atr{lit/rioux2016/shortWeight}\,\%$ in
WM~\cite{rioux2016} and $\eta_0 = \atr{lit/eta0/range}$, $\eta = \atr{lit/rioux2016/eta/range}$. In the parameterisation of Reynolds
et al.~\cite{reynolds2023}, $M_z/M_0 = 1 - a_\mathrm{L}\,e^{-t/T_{1,\mathrm{L}}} - a_\mathrm{S}\,e^{-t/T_{1,\mathrm{S}}}$, the same argument gives
$\eta = a_\mathrm{L} - 1 = \atr{lit/reynolds2023/eta}$. Inverted, our GM value implies a short-component weight
$w = 1 - (1+\eta)/(1+\eta_0) = \atr{eta/pool/wShort/GM/range}\,\%$ in GM.

\runin{Bound-pool magnetisation.} Solving \cref{eq:etaeff} for $s$ gives $s = (\eta_0 - \eta)/f - \eta_0$. With $\eta_0 =
\atr{eta/pool/eta0}$ (our CSF value), $\eta_0 - \eta = \atr{eta/pool/deta/WM}$ in WM and \atr{eta/pool/deta/GM} in GM (unrounded
anchors), and the macromolecular proton fraction $f$ of \atr{lit/yarnykh/mpf/WM}\,\% and \atr{lit/yarnykh/mpf/GM}\,\%~\cite{yarnykh2016},
$s \approx \atr{eta/pool/sMT/WM}$ in WM and \atr{eta/pool/sMT/GM} in GM. Because $f$ is small, $s$ is sensitive to $\eta_0 - \eta$
($\mathrm{d}s = \mathrm{d}(\eta_0 - \eta)/f$), and we give it to one decimal. For adiabatic pulses, simulations and fits put the
remaining bound-pool magnetisation at \atr{lit/boundRemain/range} in WM~\cite{vangelderen2016,rioux2016}; the definitions of the
bound pool differ between these models.

\runin{Ratio between tissues.} If $s$ is the same in both tissues, $\eta_0 - \eta$ is proportional to $f$, so its ratio
between WM and GM (\atr{eta/pool/deta/ratio}) should equal that of the macromolecular proton fraction (\atr{eta/pool/mpf/ratio}).

\begin{table*}[tp]
\centering
\caption{Two-pool parameters of brain tissue from the literature (\SI{3}{\tesla} unless stated), the quantities
derived from them (Supporting Information text) and the corresponding values of this study. Abbreviations: GM, grey
matter; MPF, macromolecular proton fraction; WM, white matter.}
\label{tab:twopool}
\small
\begin{tabular}{p{0.38\textwidth}p{0.27\textwidth}p{0.25\textwidth}}
\toprule
Literature & Derived & This study \\
\midrule
WM short-component weight $w = \atr{lit/rioux2016/shortWeight}\,\%$, $T_{1,\mathrm{S}} = \SI{\atr{lit/rioux2016/shortT1}}{\milli\second}$~\cite{rioux2016}
 & $\eta = \atr{lit/rioux2016/eta/range}$ & $\eta_\mathrm{WM} = \atr{eta/tissue/WM/mean}$ \\
WM long-component amplitude $a_\mathrm{L} = \atr{lit/reynolds2023/aL}$, $T_{1,\mathrm{S}} = \SI{\atr{lit/reynolds2023/T1S}}{\milli\second}$~\cite{reynolds2023}
 & $\eta = \atr{lit/reynolds2023/eta}$ & $\eta_\mathrm{WM} = \atr{eta/tissue/WM/mean}$ \\
WM long $T_1$: \SI{\atr{lit/rioux2016/longT1}}{\milli\second}~\cite{rioux2016}; \SI{\atr{lit/reynolds2023/T1L}}{\second}, saturation recovery \SI{\atr{lit/reynolds2023/T1sat}}{\second}~\cite{reynolds2023}
 & -- & \SIrange{\atr{eta/wmT1/ME/min}}{\atr{eta/wmT1/ME/max}}{\milli\second} \\
Remaining bound-pool magnetisation after an adiabatic pulse, WM~\cite{vangelderen2016,rioux2016}
 & $s = \atr{lit/boundRemain/range}$ & $s \approx \atr{eta/pool/sMT/WM}$ (WM), \atr{eta/pool/sMT/GM} (GM) \\
MPF: WM \atr{lit/yarnykh/mpf/WM}\,\%, GM \atr{lit/yarnykh/mpf/GM}\,\%~\cite{yarnykh2016}
 & WM/GM ratio \atr{eta/pool/mpf/ratio} & WM/GM ratio of $\eta_0 - \eta$: \atr{eta/pool/deta/ratio} \\
-- & GM short-component weight & $w = \atr{eta/pool/wShort/GM/range}\,\%$ \\
Apparent inversion efficiency at \SI{\atr{lit/olsson2025/field}}{\tesla}: WM \atr{lit/olsson2025/finv/WM}, GM \atr{lit/olsson2025/finv/GM}~\cite{olsson2025}
 & -- & WM \atr{eta/tissue/WM/mean}, GM \atr{eta/tissue/GM/mean} \\
\bottomrule
\end{tabular}
\end{table*}

\end{document}